\documentclass[sort&compress,STIX1COL]{WileyNJD-v2}
\usepackage[numbers,sort&compress]{NJDnatbib}
\setcitestyle{square,numbers}
\makeatletter
\def\bstctlcite{\@ifnextchar[{\@bstctlcite}{\@bstctlcite[@auxout]}}
\def\@bstctlcite[#1]#2{\@bsphack
  \@for\@citeb:=#2\do{%
    \edef\@citeb{\expandafter\@firstofone\@citeb}%
    \if@filesw\immediate\write\csname #1\endcsname{\string\citation{\@citeb}}\fi}%
  \@esphack}
\makeatother

\articletype{Preprint}%
\historydates{}
\doiheadtext{}

\usepackage{hyperref}

\usepackage{graphicx}          

\usepackage{color}
\usepackage{tikz}
\usepackage{tikzscale}
\usepackage{extarrows}
\usepackage[dvipsnames]{xcolor}
\usepackage{pgfplots}
\usetikzlibrary{fit,calc,arrows,arrows.meta,bending,automata,shapes}

\newlength{\snapwidth}
\newlength{\snapheight}
\tikzstyle{line}=[draw] 
\pgfplotsset{compat=1.14}
\usepackage{psfrag}
\usepackage{amssymb}
\usepackage{amsmath,amsfonts,amsxtra}
\usepackage{mathrsfs}
\usepackage{todonotes}
\usepackage{mathtools,leftidx}
\usepackage{float}
\usepackage{stackrel}
\usepackage{fontawesome}

\usepackage{environ}
\usepackage{bm} 
\usetikzlibrary{%
fit, 
calc, 
positioning, 
spy, 
decorations,
decorations.markings,
decorations.pathreplacing,
intersections,
petri,
automata,
arrows.meta,
shapes}

\tikzset{
	insn/.style={inner sep=0}, 						
	or/.style ={overlay, remember picture}, 		
	/pgfplots/enlarge x limits=false,				
	/pgfplots/ticklabel style={font=\scriptsize},	
	/pgf/number format/use comma,
	arrow/.style={-{Triangle[scale width=0.75,scale=0.8]}},
}

\makeatletter
	\def\parsenode[#1]#2\pgf@nil{%
	    \tikzset{label node/.style={#1}}
	    \def\nodetext{#2}
	}
	
	\tikzset{
	    add node at x/.style 2 args={
	        name path global=plot line,
	        /pgfplots/execute at end plot visualization/.append={
	                \begingroup
	                \@ifnextchar[{\parsenode}{\parsenode[]}#2\pgf@nil
	            \path [name path global = position line #1-1]
	                ({axis cs:#1,0}|-{rel axis cs:0,0}) --
	                ({axis cs:#1,0}|-{rel axis cs:0,1});
	            \path [xshift=1pt, name path global = position line #1-2]
	                ({axis cs:#1,0}|-{rel axis cs:0,0}) --
	                ({axis cs:#1,0}|-{rel axis cs:0,1});
	            \path [
	                name intersections={
	                    of={plot line and position line #1-1},
	                    name=left intersection
	                },
	                name intersections={
	                    of={plot line and position line #1-2},
	                    name=right intersection
	                },
	                label node/.append style={pos=1}
	            ] (left intersection-1) -- (right intersection-1)
	            node [label node]{\nodetext};
	            \endgroup
	        }
	    },
	    add node at y/.style 2 args={
	        name path global=plot line,
	        /pgfplots/execute at end plot visualization/.append={
	                \begingroup
	                \@ifnextchar[{\parsenode}{\parsenode[]}#2\pgf@nil
	            \path [name path global = position line #1-1]
	                ({axis cs:0,#1}-|{rel axis cs:0,0}) --
	                ({axis cs:0,#1}-|{rel axis cs:1,1});
	            \path [yshift=1pt, name path global = position line #1-2]
	                ({axis cs:0,#1}-|{rel axis cs:0,0}) --
	                ({axis cs:0,#1}-|{rel axis cs:1,1});
	            \path [
	                name intersections={
	                    of={plot line and position line #1-1},
	                    name=left intersection
	                },
	                name intersections={
	                    of={plot line and position line #1-2},
	                    name=right intersection
	                },
	                label node/.append style={pos=1}
	            ] (left intersection-1) -- (right intersection-1)
	            node [label node] {\nodetext};
	            \endgroup
	        }
	    }
	}
\makeatother
\usetikzlibrary{arrows.meta}

\tikzset{%
	>={Triangle[scale width=0.75,scale=0.6]}, 
	shorten >=-0.25pt,	
	shorten <=-0.1pt,
	highlight/.style={rectangle,rounded corners,draw=orange,thin,inner sep=0pt,outer  sep=0pt}, 
	line join = miter, 
	abdist/.style={above=#1, anchor=base}, 
	abdist/.default=1.25mm,
	->-/.style={decoration={
		markings,
		mark=at position #1 with {\arrow{>}}},postaction={decorate}},
	->-/.default={.5},
	-<-/.style={decoration={
			markings,
			mark=at position #1 with {\arrow{<}}},postaction={decorate}},
	-<-/.default={.5},
}

\tikzset{
minus/.cd,
leftright/.style ={
		insert path={  
		node[pos=1, #1= 2pt and 6pt, anchor=center,xshift=0.25pt]{$\pmb{-}$}
		}
	},
updown/.style ={
		insert path={  
		node[pos=1, #1= 3pt and 4.5pt, anchor=center,xshift=0.25pt]{$\pmb{-}$}
		}
	},
leftright/.default={above left},
updown/.default={below left},
}

\tikzset{
	frame/.style={ 
		rectangle,
		minimum size=6mm,
		thick,
		draw 
	},
	sum/.style={ 
		circle,
		minimum size =2mm,
		thick,
		draw=black, 
		inner sep = 0pt
	},
	knot/.style={ 
		circle,
		minimum size =1mm,
		fill=black, 
		inner sep=0pt, 
		line width=0pt,
	},
	skip  loop/.style={ 
		to  path={--  ++(0,#1)  -|  (\tikztotarget)}
	}, 
	nonlin/.style = { 
	 	rectangle,
	 	line join=miter,
	 	thick,
	 	draw,
	 	minimum width=1cm,
	 	minimum height=0.6cm,
	 	#1,
		append after command={
	     \pgfextra{
	     \node[fit=(\tikzlastnode),#1, draw, inner sep=1.8pt] (\tikzlastnode-outer) {};
   		}
	 }
	 }, 
	timespic/.pic={
		\draw($(#1.center)+(-0.2,0.2)$)--($(#1.center)+(0.2,-0.2)$)
		 ($(#1.center)+(-0.2,-0.2)$)--($(#1.center)+(0.2,0.2)$);	
	},
	times/.style = {	
	 	rectangle,
	 	alias=sourcenode,
	 	frame, 
	    append after command={
		    pic{timespic=sourcenode}
	    },
	},
	pics/delaypic/.style 2 args={
		code={
		\begin{scope}[>={Triangle[scale=0.5,scale width=0.25]}]
		\draw[->]($(#1.south west)+(0.075,0.075)$)--($(#1.north west)+(0.075,-0.075)$);
		\draw[->]($(#1.south west)+(0.075,0.075)$)--node[pos=0.25,above=0.075,insn]{\tiny #2}($(#1.south east)+(-0.075,0.075)$); 	
		\end{scope}
		\draw[thick]($(#1.south)+(0,0.075)$) -- (#1.center|-#1.east north east)--($(#1.east north east)+(-0.075,0)$);
		}
		}, 	  
	delay/.style = {alias=sourcenode,frame,minimum size=8mm, 
	     append after command={
	     (sourcenode.center)pic{delaypic={sourcenode}{#1}}
	     }
	},
	delay/.default={$D$},
	satpic/.pic={\draw($(0,0)-(0.35,0.2)$)--($(0,0)-(0.2,0.2)$)
	 --($(0,0)+(0.2,0.2)$)--
	 ($(0,0)+(0.35,0.2)$);}, 	  
	sat/.style = {alias=sourcenode,nonlin={#1}, 
	    append after command={
	    (sourcenode.center)pic{satpic}
	    }
	},
	intpic/.pic={
	\draw(#1.south west)--(#1.north west)--(#1.north east)
		--(#1.south west)--(#1.south east)--(#1.north east)--cycle;
	},
	int/.style = {alias=sourcenode,thick,minimum size=9mm,append after command={
			pic{intpic=sourcenode}
	 }
	},
	diffpic/.pic={
	\draw($(#1.south west)+(0.2,0)$)--($(#1.south west)+(0.2,0.6)$);
	},
	diff/.style = {alias=sourcenode,thick,minimum size=9mm,frame,append after command=
	{
	pic{diffpic=sourcenode}
	 }
	},
	p-glied/.style = {
		alias=sourcenode,
		thick,
		frame,
		minimum size=9mm, 
		append after command=
		{($(sourcenode.west)!0.5!(sourcenode.north west)$)--($(sourcenode.east)!0.5!(sourcenode.north east)$)
			node[yshift=1mm,anchor=south west, insn] at (sourcenode.north west){#1}
		}
	},
	atstart/.style={at start,inner xsep=0pt,anchor=south west}, 
	atend/.style={at end,inner xsep=0pt, anchor=south east},
	nearstart/.style={at start,inner xsep=2.25pt,anchor=south west},
	nearend/.style={at end,inner xsep=2.5pt,anchor=south east}
}

\newcommand{\overlap}[2]{ 
	\usetkzobj{all}
	\path[name intersections={of= #1 and #2, name=punkt, total=\t},/utils/exec={\global\let\t=\t}];
	\ifnum \t>0
	\foreach \s in {1,...,\t}{			
		\path[name path global/.expanded =whitecirc-\s,draw=none,line width=0pt]
		(punkt-\s)circle(5.6705pt);
		
		\path[name intersections={of=#2 and whitecirc-\s,name=wb,total=\numwb},
		/utils/exec={\global\let\numwb=\numwb}]
		;
		\ifnum \numwb>1
		\path[draw=white,fill=white, line width=0.2pt]
		(punkt-\s)circle(5.1705pt); 
		
		\path[name intersections={of=#1 and whitecirc-\s,name=wa}]
		;
		\draw[shorten <=-2pt,shorten >=-2pt](wa-1.center)--(wa-2.center);
		\coordinate (A) at (wb-2);
		\coordinate (B) at (wb-1);
		\tkzInterCC[R](A,2mm)(B,2mm)
		\tkzGetFirstPoint{X}
		\tkzDrawArc[color=white,ultra thick, line cap=butt,shorten <=0.4pt,shorten >=0.4pt](X,B)(A)
		\tkzDrawArc[color=black,thick,line cap=butt](X,B)(A)
		\fi
	}
	\fi
}
\allowdisplaybreaks[1]

\usetikzlibrary{external}
\definecolor{titleBlue}{rgb}{0.5,0.4,0.9}%

\definecolor{agentUnst}{RGB}{214,39,40}    
\definecolor{agentTrans}{RGB}{255,158,44}  
\definecolor{agentStab}{RGB}{31,119,180}   

\definecolor{snapLeader}{rgb}{1,0,0}       
\definecolor{snapVolume}{rgb}{0,1,0}       
\definecolor{snapMesh}{rgb}{0.6,0.6,1}     
\definecolor{snapRef}{rgb}{0.55,0,0.8}     
\definecolor{snapDist}{rgb}{1,0.5,0}       
\definecolor{snapEdgeZero}{rgb}{1,0.5,0}   
\definecolor{snapEdgeOne}{rgb}{0.55,0,0.8} 
\definecolor{snapTrail}{rgb}{0.6,0.6,0.6}  
\DeclareRobustCommand{\legenddot}[1]{\textcolor{#1}{$\bullet$}}
\DeclareRobustCommand{\legendline}[1]{\textcolor{#1}{\rule[0.5ex]{2.5ex}{1.2pt}}}
\DeclareRobustCommand{\legendedge}[1]{\textcolor{#1}{\rule[0.5ex]{2.5ex}{2pt}}}
\DeclareRobustCommand{\legenddashed}[1]{\textcolor{#1}{\rule[0.5ex]{0.7ex}{1.2pt}\hspace{0.35ex}\rule[0.5ex]{0.7ex}{1.2pt}\hspace{0.35ex}\rule[0.5ex]{0.7ex}{1.2pt}}}
\DeclareRobustCommand{\legendmesh}{\textcolor{snapMesh}{\rule[0.3ex]{2.5ex}{0.4pt}\hspace{-2.5ex}\rule[0.8ex]{2.5ex}{0.4pt}}}
\DeclareRobustCommand{\legendcross}{\textcolor{snapRef}{$\boldsymbol\times$}}

\DeclareRobustCommand{\legendquadcolor}[1]{%
	\tikzexternaldisable
	\begin{tikzpicture}[x=1ex,y=1ex,baseline=-0.55ex,line cap=round,color=#1]
		\draw[line width=0.7pt] (0,0) -- (0.42,0.53) (0,0) -- (-0.42,0.53)
		                        (0,0) -- (0.42,-0.53) (0,0) -- (-0.42,-0.53);
		\foreach \x/\y in {0.42/0.53,-0.42/0.53,0.42/-0.53,-0.42/-0.53}{%
			\draw[line width=0.4pt] (\x,\y) circle [radius=0.28];}
	\end{tikzpicture}%
	\tikzexternalenable}
\DeclareRobustCommand{\legendquad}{\legendquadcolor{black}}
\DeclareRobustCommand{\legendquadgray}{\legendquadcolor{snapTrail}}

\newcommand{\TL}[1]{\tilde{#1}}
\newcommand{\OL}[1]{\overline{#1}}

\newcommand{\LA}{\langle}
\newcommand{\RA}{\rangle}
\newcommand{\col}[1]{\operatorname{col}(#1)}

\newcommand{\diag}[1]{\operatorname{diag}(#1)}
\renewcommand{\d}{\mathrm{d}}
\renewcommand{\t}{^{\top}}
\newcommand{\tint}{\textstyle\int}
\newcommand{\rset}{\mathbb{R}}

\newcommand{\en}{\varepsilon}
\newtheorem{rem}{Remark}
\newcommand{\e}{\text{e}}
\newcommand{\proofsection}[3]{\def\proofsectionref{\ref{#2}}\section{Proof of #1~\proofsectionref}\label{#3}}
\makeatletter
\newenvironment{appendixproof}{\par\pushQED{\qed}\normalfont\topsep6\p@\@plus6\p@\relax\trivlist\item\relax\ignorespaces}{\popQED\endtrivlist\@endpefalse}
\makeatother

\begin{document}
\bstctlcite{IEEEtranBSTCTL}

\title{3D-Containment control of heterogeneous multi-agent systems using wave equations with experimental validation}

\author[]{Nick Math}

\author[]{Joachim Deutscher}

\authormark{Math and Deutscher}

\address[]{\orgdiv{Institute of Measurement, Control and Microtechnology}, \orgname{Ulm University}, \orgaddress{\country{Germany}}}

\corres{*Nick Math (Jung), Institute of Measurement, Control and\\ Microtechnology, Ulm University, Ulm,\\ Germany.\\ \email{nick.math@uni-ulm.de}}

\abstract[Summary]{
	This paper is concerned with the 3D-containment control problem for heterogeneous multi-agent systems (MAS) with second-order agent dynamics subject to disturbances. A networked controller is designed, which ensures convergence of all agents into a 3D-containment volume spanned by dynamic leaders. By approximating the MAS with a continuum model in form of a 2D-wave equation with spatially varying coefficients, this task amounts to solving an output regulation problem, in which the design is independent of the number of agents. Formations of the agents in the containment volume are prescribed by Bézier surfaces, so that containment is ensured by the convex hull property. In order to stabilize the tracking error dynamics, a new backstepping design for 2D-wave equations on a rectangular domain is presented, which allows to assign the convergence rate for the agent deployment. The states needed for the controller implementation are estimated by an infinite-dimensional disturbance observer, whereas a 2D-continuum formulation of a cooperative signal observer communicates the leader and disturbance model states to all agents. This leads to a fully distributed networked controller, in which a spatial discretization imposes the desired communication topology after the design. The results of the paper are verified in a numerical simulation for a large-scale MAS with partly unstable agents and are validated in flight experiments on a quadcopter swarm test rig.
}

\keywords{Multi-agent systems, 3D-containment control, continuum models, 2D-wave equations, backstepping.}

\maketitle

\section{Introduction}
\subsection{Background and motivation}
In recent years, the cooperative control of \emph{multi-agent systems} (MAS) has attracted the attention of many researchers in the control community. This continuing interest stems from the broad range of applications, in which a common control goal has to be achieved by many subsystems exchanging information over a communication network. Important examples are the formation flight of UAVs, the platooning of autonomous vehicles and cooperating mobile robots as well as the synchronization in electrical networks including microgrids (see the recent monographs \cite{Lu19,Bu19} for applications). 

Most of the corresponding networked control methods are based on finite-dimensional control theory (see, e.g., \cite{Lu19,Bu19,Ren11} for an overview). In contrast, the utilization of \emph{continuum models} for the networked controller design is a comparatively new research direction, in which the MAS is approximated by a spatial continuum of agents in the limit of an infinite number of agents. Then, the collective dynamics are described by a PDE, so that control theory for distributed-parameter systems becomes applicable (see \cite{ferrari-trecate_analysis_2006} for an early account of this idea). This method has the inherent advantage that the design of the networked controller is independent of the number of agents, so that a fully scalable design is obtained. Moreover, the synchronization dynamics can be assigned freely, whereas ODE-based methods are restricted in this respect by the appearing simultaneous stabilization problem. A further benefit is that a desired communication topology can be imposed after the design by a suitable spatial discretization of the continuum controller. A first line of research makes use of backstepping methods (see, e.g., \cite{krstic_boundary_2008,vazquez_backstepping_2026} for an overview) in order to stabilize prescribed steady states of the continuum model, which represent the desired agent formations. Corresponding results are presented in \cite{frihauf_leader-enabled_2011} for the deployment onto planar curves and in \cite{qi_multi-agent_2015,zhang_multi-agent_2024} for the deployment in 3D on the basis of parabolic continuum models defined on disk-shaped domains. In addition, flatness-based methods allow one to achieve a finite-time agent deployment (see \cite{meurer_finite-time_2011}), while in \cite{freudenthaler_pde-based_2020} a flatness-based feedforward control is combined with a backstepping controller and the resulting networked controller is validated in experiments with mobile robots. A second line of research pursues Lyapunov-based designs for the deployment of the agents on prescribed curves, in which also network imperfections are taken into account (see, e.g., \cite{wei_pde_2019,terushkin_network-based_2021,selivanov_pde-based_2022}). Since MAS with second-order agent dynamics lead to continuum models of wave equation type, the corresponding formation control problem is investigated in \cite{tang_formation_2017,qi_wave_2018}, whereas the deployment of second-order agents over smooth curves is considered in \cite{su_deployment_2022}.

A cooperative control problem of particular interest is \emph{containment control}, in which a networked controller has to ensure the convergence of all agents into a containment volume that is spanned by the convex hull of the leaders. With this, complex tasks like search and rescue missions, cooperative transport or the handling of hazardous material can be accomplished (see \cite[Ch.~5]{Ren11}). For instance, the leaders may be well-equipped agents, whose sensors detect hazardous obstacles in the environment. Hence, they are able to determine a safety area in form of the containment volume, through which the followers are guided securely. First solutions of the containment control problem can be found in \cite{ji_containment_2008} for single-integrator agents, which were extended in \cite{cao_distributed_2012} to double-integrator MAS with multiple stationary or dynamic leaders. For heterogeneous agents, containment can be achieved by feedforward control on the basis of cooperative signal model observers, which amounts to solving a cooperative output regulation problem (see, e.g., \cite{haghshenas2015containment}). Robustness w.r.t. model uncertainties is obtained if the internal model principle is applied instead (see, e.g., \cite{zuo2017output}), while the recent survey \cite{survyContainmentControl} reviews further ODE-based containment control methods. All these solutions share the property that the formation attained by the agents in the containment volume follows from the network topology and the agents initial conditions. Hence, a desired formation cannot be assigned, although this is of interest in many applications. Only recently, PDE methods have been applied to the containment control problem. Containment control for MAS with agents governed by parabolic and hyperbolic PDEs is investigated in \cite{fu_containment_2019} using Lyapunov techniques. In \cite{zhang_pde-based_2023} event-triggered boundary containment protocols are designed for MAS described by a parabolic continuum model with input delays, whereas formation-containment control on the basis of parabolic PDE models is considered in \cite{chen_partial_2024,chen_pde-based_2024} with the focus on compensating leader input delays. Moreover, in \cite{sun_time-varying_2025} the PDE backstepping technique is employed to compensate long input delays in the formation-containment control of ODE agents. In these works, however, the achieved formation of the followers in the containment volume cannot be prescribed and the utilized continuum models are limited to agents with first-order dynamics. The latter problem is solved in \cite{deutscher_pdebased_2025} by tracing the containment control problem back to an output regulation problem for a parabolic continuum model, in which \emph{B\'ezier curves} parameterized by the leaders systematically specify formations lying in the containment area. Since a continuum of first-order agents communicating along a chain topology is considered, only formation curves in a planar containment area can be realized with this approach. Consequently, while the containment control problem for second-order MAS as such has been solved by finite-dimensional methods (see, e.g., \cite{cao_distributed_2012} and the survey \cite{survyContainmentControl}), a solution that allows one to prescribe the formation of second-order agents, as they arise for vehicles or quadcopters, within a 3D containment volume and that retains the scalability of the continuum-based design is not available in the literature. Such a solution requires dealing with an agent continuum defined on a 2D spatial domain, which leads to a 2D-wave equation with spatially varying coefficients as continuum model. This is a challenging problem, because backstepping designs on higher-dimensional spatial domains are so far confined to parabolic PDEs, either on symmetric domains, such as disks, annuli and balls, with constant or radially varying coefficients (see, e.g., \cite{vazquez_stabilization_2019,liu_boundary_2020,zhang_multi-agent_2024}) or on rectangular domains with constant coefficients (see \cite{guan_bilateral_2023}), while \cite{meurer_control_2013} presents flatness-based and backstepping designs for higher-dimensional parabolic PDEs. For wave equations on higher-dimensional domains only the symmetric setting of an annulus is dealt with in \cite{qi_wave_2018}. Hence, a new backstepping design for 2D-wave equations with spatially varying coefficients is needed in order to solve the containment control problem in question using continuum models.

\subsection{Contribution}
This paper presents a solution of the 3D-containment control problem for heterogeneous MAS with second-order agent dynamics subject to disturbances. In order to obtain a fully scalable networked controller design, a continuum formulation of the MAS with a grid-like communication topology is introduced. By making use of a diffusive coupling between the agents, this results in a continuum model in form of a 2D-wave equation with spatially varying coefficients, which is complemented by boundary PDEs and spatially distributed boundary ODEs representing the controlled agents. With this, the containment control problem is traced back to an output regulation problem for the continuum model, which also takes disturbances into account that are described by a finite-dimensional disturbance model. A first main result of the paper is the systematic specification of the desired formation in the containment volume by \emph{B\'ezier surfaces}, which are a fundamental tool in computer-aided geometric design (see \cite{farin_curves_2002}). Their control points are convex combinations of the leader positions, so that the convex hull property of B\'ezier surfaces guarantees that the resulting reference formations always lie in the containment volume spanned by the dynamic leaders. This allows one to consider a rich class of surface formations in 3D, which are guided through space by the leaders, while the corresponding feedforward controller ensures the rejection of the disturbances. The second main result is a new backstepping design for the obtained 2D-wave equation to stabilize the tracking error dynamics. To this end, a spatial semidiscretization w.r.t. the second spatial direction is employed to represent the tracking error dynamics by coupled 1D-wave equations with dynamic boundary conditions. By extending results for the backstepping control of wave equations with in-domain antidamping (see \cite{smyshlyaev_boundary_2010}) to this system class, exponential stability of the tracking error dynamics with an assignable rate of convergence is verified using a Lyapunov approach. In order to implement the resulting state feedback and the feedforward controller, an infinite-dimensional disturbance observer is designed, which estimates the states of the agent continuum and of the disturbance model from absolute and relative position measurements at the boundaries. Moreover, the continuum formulation of the cooperative signal observer introduced in \cite{deutscher_pdebased_2025} (see also \cite{Su12a} for the ODE counterpart) is extended to the 2D setting, which communicates the leader and disturbance model states to all agents. This results in a fully distributed networked controller solving the containment control problem, in which the communication topology is imposed after the design by a spatial discretization. Finally, the results of the paper are validated in a numerical simulation as well as in real flight experiments for a MAS consisting of quadcopters. The latter provides a first experimental validation of continuum-based containment control and confirms the practicability of the new design in the presence of actuator, sensor and communication limitations.

\subsection{Organization}
The next section introduces the considered containment control problem for heterogeneous MAS with second-order agent dynamics. Section \ref{sec:problem2} presents the corresponding continuum formulation leading to the 2D-wave equation model. Then, the feedforward controller design on the basis of B\'ezier surfaces is developed in Section \ref{sec:feedforward}, which is followed by the backstepping design of the tracking controller in Section \ref{sec:trackingController}. The disturbance observer as well as the cooperative signal observer are determined in Section \ref{sec:observer}. The networked controller design is completed in Section \ref{sec:outputFeedbackRegulator} by the output feedback controller and its spatial discretization. Finally, the results of the paper are demonstrated in Section \ref{sec:example} by a numerical example and on a quadcopter swarm.

\subsection{Notation}
Throughout the paper, $\col{x_1,\ldots,x_n} = [x_1\t \; \cdots \; x_n\t]\t$ stacks the elements $x_i$ into a column vector and $\diag{\cdot}$ denotes a (block) diagonal matrix. If convenient, the $(\theta,t)$-dependence is dropped for clarity, i.e., $x(0,\theta_2,t) = x(0,\theta_2)$, $x(\theta,t) = x$, for example.

\section{Problem formulation}\label{sec:problem}
\begin{figure}[t]
	\centering
	\includegraphics[width=0.4\textwidth]{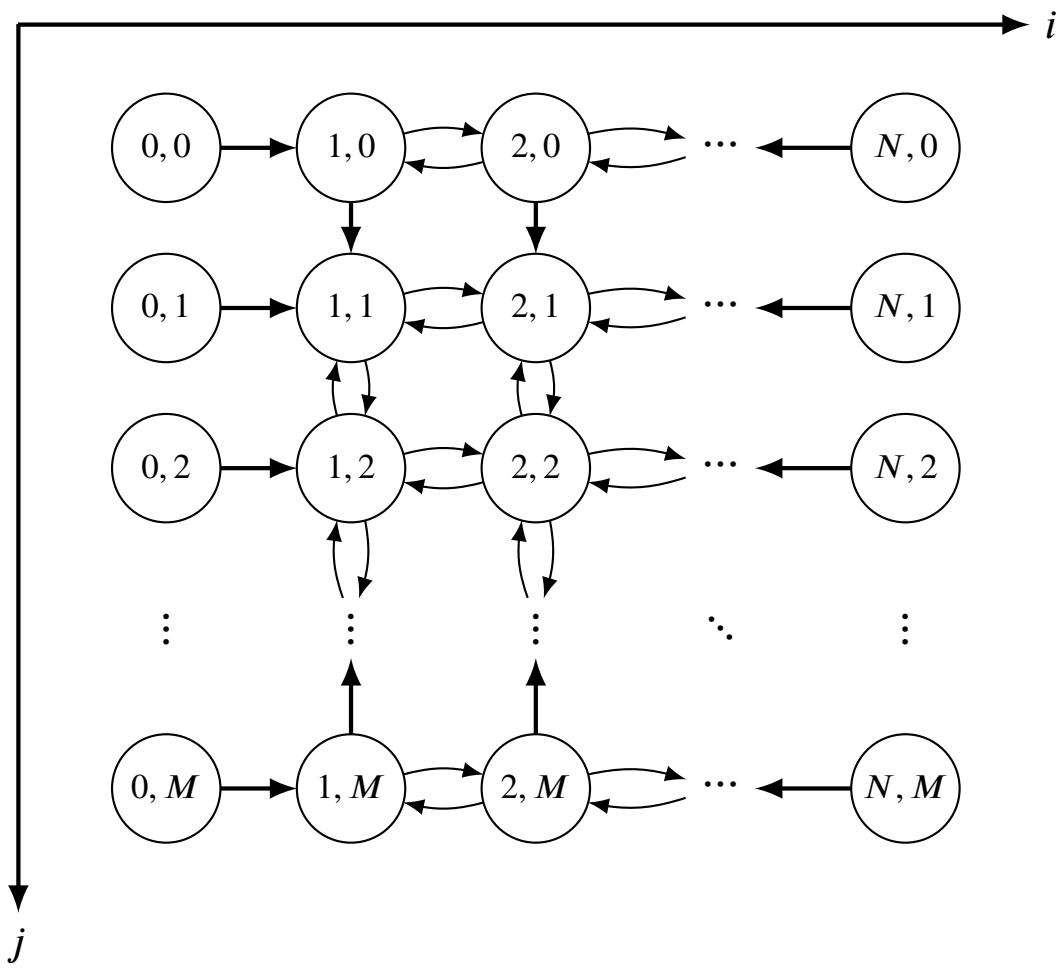}
	\caption{Grid-like communication topology $\mathcal{G}$ of the multi-agent system with the spatial indices $i$ and $j$ increasing orthogonally. The weights $a_{ij}$ of the corresponding edges are omitted for clarity.}
	\label{fig:communication_topology_1}
\end{figure}

Consider the \emph{heterogeneous linear multi-agent system (MAS)}
\begin{equation}\label{MASODE}
	\ddot{x}_{ij}(t) = A_{ij} \dot{x}_{ij}(t) + F_{ij} x_{ij}(t) + B_{ij} u_{ij}(t) + G_{ij} d(t), \quad  t > 0,
\end{equation}
for $i = 0,\ldots,N$, $N > 1$, $j = 0,\ldots,M$, $M > 1$. The state of the $ij$-th agent is its position $x_{ij}(t) \in \mathbb{R}^3$ and its velocity $\dot{x}_{ij}(t) \in \mathbb{R}^3$. Each agent is subject to a control input $u_{ij}(t) \in \mathbb{R}^3$ acting through $B_{ij} = \diag{b_{ij}^1, b_{ij}^2, b_{ij}^3}$, $b_{ij}^k \neq 0$, $k=1,2,3$, with $\det B_{ij} \neq 0$ and an unknown disturbance $d(t) \in \mathbb{R}^{q}$, acting through $G_{ij}$. The matrices $A_{ij} = \diag{a_{ij}^1, a_{ij}^2, a_{ij}^3}, F_{ij} = \diag{f_{ij}^1, f_{ij}^2, f_{ij}^3} \in \mathbb{R}^{3 \times 3}$ model the dynamics of the agents and the initial conditions (ICs) are $x_{ij}(0) = x_{ij,0}\in \mathbb{R}^3$, $\dot{x}_{ij}(0) = \dot{x}_{ij,0}\in \mathbb{R}^3$. The communication topology of the MAS is modelled as a directed graph $\mathcal{G} = (\mathcal{V}, \mathcal{E}, \mathcal{A}_{\mathcal{G}})$, where $\mathcal{V} = \{v_{ij} \mid i = 0,\ldots,N, \; j = 0,\ldots,M\}$ is the set of nodes representing the agents, and $\mathcal{E} \subset \mathcal{V} \times \mathcal{V}$ is the set of edges representing available communication links. The edges and coupling weights are encoded by the adjacency matrix $\mathcal{A}_{\mathcal{G}} \in \mathbb{R}^{(N+1)(M+1) \times (N+1)(M+1)}$. Specifically, a grid-like topology is assumed for $\mathcal{G}$, as illustrated in Fig.~\ref{fig:communication_topology_1}.   

In order to represent disturbances $d(t)$, the \emph{disturbance model}
\begin{subequations}\label{disturbanceModel}
	\begin{align}
		\dot{v}_{d}(t) &= S_{d}v_{d}(t), &&\hspace{-4cm} t > 0, \quad v_{d}(0) = v_{d,0} \in \mathbb{R}^{n_{d}} \label{sigmodss}\\
	       	      d(t) &= P_dv_{d}(t), &&\hspace{-4cm} t \geq 0,\label{sigmoy_rout}
		\end{align}
\end{subequations}
is utilized, where $S_{d} \in \mathbb{R}^{n_{d} \times n_{d}}$, $\sigma(S_{d}) \subset \text{j}\mathbb{R}$ and $P_{d} \in \mathbb{R}^{q \times n_{d}}$. This allows one to represent a wide variety of disturbances, such as constant, polynomial and oscillating signals as well as combinations thereof. The observability of the pair $(P_d, S_d)$ guarantees a minimal disturbance model.

In order to define the \emph{containment volume} to which the agents should converge, $l \geq 2$ dynamic \emph{leaders}, with the positions $L_i(t) \in \mathbb{R}^3$, $i=1,\ldots,l$, are introduced. Let $L = \col{L_1,\ldots,L_l}$ denote the leader positions that are governed by a signal model with the state $v_L = \col{v_{L,1},\ldots,v_{L,l}}$. Then, the dynamics of the \emph{leader system} read
\begin{subequations}\label{leaderModelAggregated}
	\begin{align}
	 \dot{v}_L(t) &= S_Lv_L(t), &&\hspace{-4cm} t > 0, \quad v_L(0) = v_{L,0} \in \mathbb{R}^{n_L}\\
	       L(t) &= P_Lv_L(t), &&\hspace{-4cm} t \geq 0,
	\end{align}	 
\end{subequations}
with $S_L \in \mathbb{R}^{n_L \times n_L}$, where $\sigma(S_L) \subset \text{j}\mathbb{R}$, $P_L \in \mathbb{R}^{3l \times n_L}$, and $(P_L, S_L)$ is observable. The disturbance model \eqref{disturbanceModel} and the leader model \eqref{leaderModelAggregated} can be combined to yield the \emph{signal model}
\begin{subequations}\label{signalModel}
	\begin{align}
		\dot{\omega}(t) &= S_\omega \omega(t), &&\hspace{-4cm} t > 0, \quad \omega(0) = \col{v_{L,0}, v_{d,0}} \in \mathbb{R}^{n_L + n_d}\\
		L(t) &= \begin{bmatrix} P_L & 0 \end{bmatrix} \omega(t), &&\hspace{-4cm} t \geq 0\\
		d(t) &= \begin{bmatrix} 0 & P_d \end{bmatrix} \omega(t), &&\hspace{-4cm} t \geq 0
	\end{align}	 
\end{subequations}  
with $S_\omega = \diag{S_L, S_d}$ and $\omega(t) = \col{v_L(t), v_d(t)}$.

The objective of this work is to solve the \emph{containment control problem} for the multi-agent system \eqref{MASODE}. This requires that each agent $x_{ij}(t)$ asymptotically approaches the convex hull 
\begin{equation}\label{containmentContr}
	\operatorname{Co}(L_k(t), k = 1,\ldots,l) = \{\sum_{k=1}^l c_k L_k(t)\,|\, c_k \in \mathbb{R}, c_k \geq 0, \sum_{k=1}^l c_k=1 \} \,\, \subset \mathbb{R}^3
\end{equation}
spanned by the dynamic leaders $L(t) = \col{L_1(t),\ldots,L_l(t)}$, i.e.,
\begin{equation}\label{containmentControlProblemODE}
	\lim_{t \to \infty} \operatorname{dist}(x_{ij}(t),\operatorname{Co}(L_k(t), k = 1,\ldots,l)) = 0
\end{equation}
for $i = 0,\ldots,N$, $j = 0,\ldots,M$. Therein, $\operatorname{dist}(x,\mathcal{S})$ represents the Euclidean distance between a point $x$ and a set $\mathcal{S}$. The control strategy must achieve containment despite disturbances modelled by \eqref{disturbanceModel}, dynamic leader movement described by \eqref{leaderModelAggregated} and regardless of all ICs. Consequently, the dynamic leaders can guide the entire multi-agent formation along complex reference trajectories while rejecting external disturbances. This ability can be useful in scenarios in which the leaders are well-equipped agents, e.g., quadcopters with GPS and lidar sensors, which detect and track the surroundings in a difficult environment and guide the less-capable followers. The followers are guaranteed to converge to the convex hull and therefore are guaranteed to remain inside the safe zone.

\section{Continuum model using 2D-wave equations}\label{sec:problem2}

In order to obtain a fully scalable design independent of the number of agents $N$ and $M$, a transition from the multi-agent system \eqref{MASODE} with a grid-like communication topology $\mathcal{G}$ (see Fig.~\ref{fig:communication_topology_1}) to a continuous spatial domain is performed. By taking the continuum limit as the number of agents approaches infinity, $N, M \to \infty$, the indices $i,j$ map to a normalized continuous domain $\theta = (\theta_1, \theta_2) \in [0,1]^2$, so that the discrete agent positions $x_{ij}(t)$ converge to the continuous position $x(\theta_1, \theta_2, t) \in \mathbb{R}^3$. This leads to the \emph{continuum representation}
\begin{equation}\label{continuum_MAS}
	x_{tt}(\theta,t) = A(\theta)x_t(\theta,t) + F(\theta)x(\theta,t) + G(\theta)d(t) + B(\theta) u(\theta,t), \qquad \theta \in [0,1]^2,
\end{equation}
of \eqref{MASODE}. It remains to determine $A(\theta), F(\theta), G(\theta)$ and $B(\theta)$ such that $A(\theta_i, \theta_j) = A_{ij}$, $F(\theta_i, \theta_j) = F_{ij}$, $B(\theta_i, \theta_j) = B_{ij}$ and $G(\theta_i, \theta_j) = G_{ij}$ hold. In addition, they must exhibit $C^2([0,1]^2)$ regularity for the subsequent backstepping design. This requirement can be fulfilled by using, for example, a bicubic B-spline interpolant, see \cite[Ch.~15 \& 16]{farin_curves_2002} for details and Section \ref{sec:simSetup} for an application.

After introducing the continuum model \eqref{continuum_MAS}, the discrete containment control problem \eqref{containmentControlProblemODE} can be stated in the corresponding \emph{continuum formulation} as
\begin{equation}\label{containmentControlProblemPDE}
	\lim_{t \to \infty} \operatorname{dist}\big(x(\theta,t), \operatorname{Co}(L_k(t), k=1,\ldots,l)\big) = 0, \quad \theta \in [0,1]^2.
\end{equation}
To solve the latter cooperatively, a continuum formulation of the network protocol has to be introduced. This leads to a diffusive coupling among the agents, which is realized by
\begin{subequations}\label{diffusive_coupling}
	\begin{align}
		B(\theta) u(\theta,t) ={}&  \Delta x(\theta,t) + C x_{\theta_1}(\theta,t) + C x_{\theta_2}(\theta,t) + \check{u}(\theta,t) , \quad &&\theta \in (0,1)^2 \label{diffusive_coupling_PDE}\\
		B(\theta) u(\theta,t) ={}& x_{\theta_1 \theta_1}(\theta,t) + C x_{\theta_1}(\theta,t)+ \check{u}(\theta,t), \quad &&\theta \in (0,1) \times \{0,1\}, \label{diffusive_coupling_BC}
	\end{align}
\end{subequations}
with $\Delta = \partial_{\theta_1}^2 + \partial_{\theta_2}^2$, $C = \diag{c_1, c_2, c_3} \in \mathbb{R}^{3 \times 3}$ and the new input $\check{u}(\theta,t)$. Note that $\det{B(\theta_i, \theta_j)} \neq 0$, so that \eqref{diffusive_coupling} can be solved for $u(\theta_i, \theta_j,t)$ to determine the continuum protocol after a spatial discretization. 

\begin{figure}[t]
	\centering
	\includegraphics[width=\textwidth]{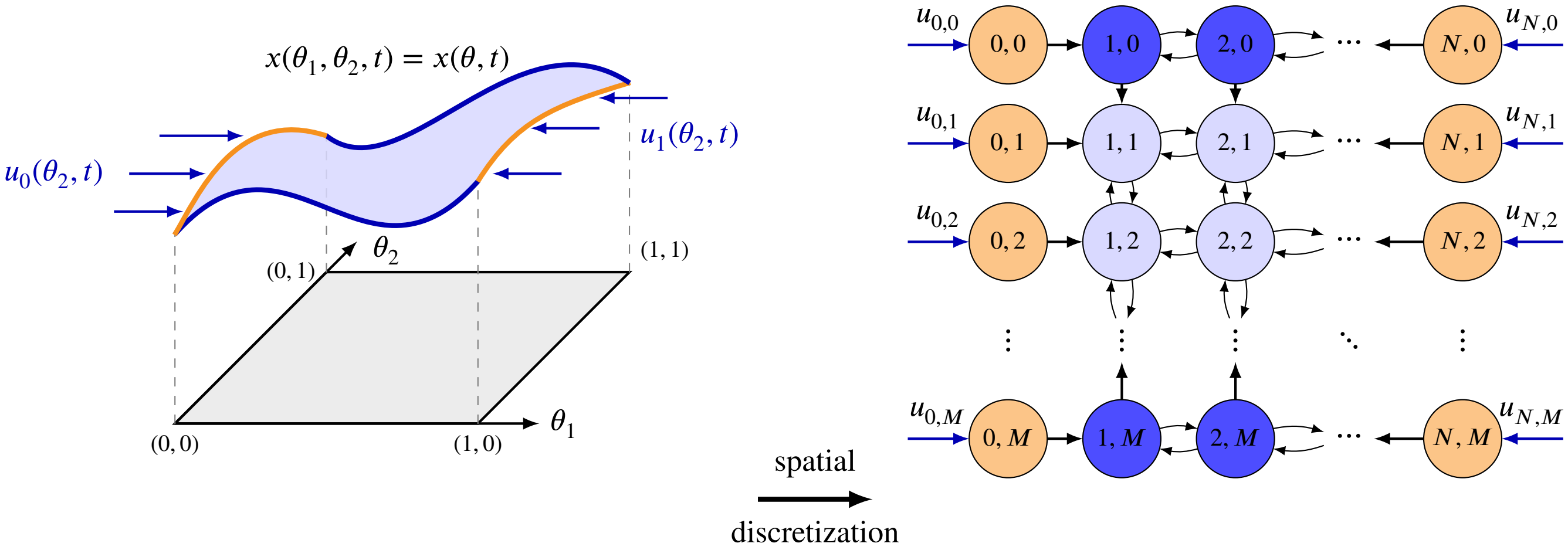}
	\caption{The resulting communication topology after a spatial discretization of the diffusive coupling \eqref{diffusive_coupling}, when using a centred 3-point FDM to approximate the spatial derivatives. The 2D-wave equation (left) transitions into a discrete MAS with grid-like communication topology $\mathcal{G}$ (right).}
	\label{fig:continuum_transition}
\end{figure}

Inserting \eqref{diffusive_coupling} into the continuum model \eqref{continuum_MAS} yields the \emph{2D-wave equation}
\begin{subequations}\label{pdeMAS}
	\begin{equation}\label{pdeMAS_PDE} 
		x_{tt}(\theta,t) = \Delta x(\theta,t) + C x_{\theta_1}(\theta,t) + C x_{\theta_2}(\theta,t) + A(\theta)x_t(\theta,t) + F(\theta)x(\theta,t) + G(\theta)d(t) + \check{u}(\theta,t), \quad \theta \in (0,1)^2 ,
	\end{equation}
	with the \emph{boundary PDEs}
	\begin{equation}\label{pdeMAS_BC_theta2}
		x_{tt}(\theta,t) = x_{\theta_1\theta_1}(\theta,t) + C x_{\theta_1}(\theta,t) + A(\theta)x_t(\theta,t) + F(\theta)x(\theta,t) + G(\theta)d(t) + \check{u}(\theta,t), \quad \theta \in (0,1) \times \{0,1\}, 
	\end{equation}
	and the \emph{spatially distributed boundary ODEs}
	\begin{equation}
		x_{tt}(\theta,t) = A(\theta)x_t(\theta,t) + F(\theta)x(\theta,t) + G(\theta)d(t) + B(\theta)u(\theta,t), \quad \theta \in \{0,1\} \times [0,1]. \label{pdeMAS_BC_theta1}
	\end{equation}
\end{subequations}

\begin{figure}[t]
	\centering
	\includegraphics[width=0.45\textwidth]{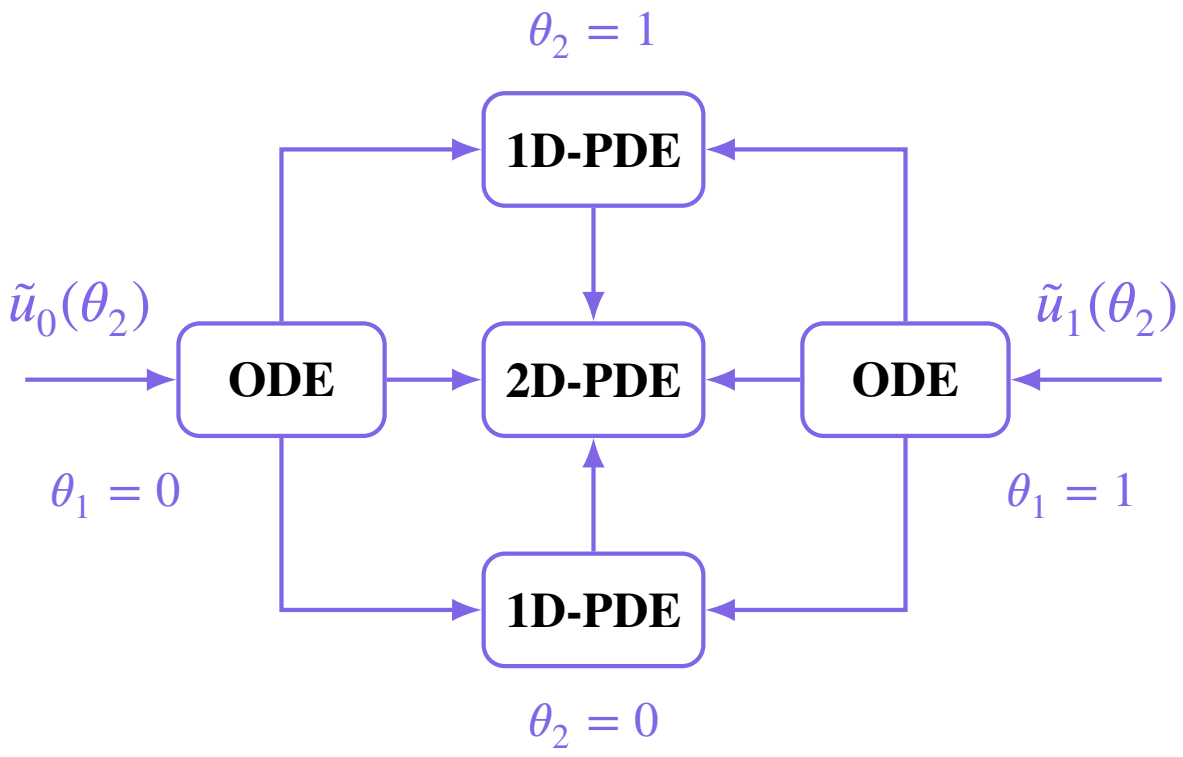}
	\caption{The continuum model represented as flow chart with the 2D-wave equation, 1D-boundary wave equations and spatially distributed ODEs.}
	\label{fig:continuum_approximation}
\end{figure}

Fig.~\ref{fig:continuum_transition} presents the resulting grid-like communication topology after a spatial discretization. This shows that the spatially distributed boundary ODEs \eqref{pdeMAS_BC_theta1} are the continuum version of the so-called \emph{controlled agents}, which do not require a diffusive coupling leading to spatially distributed ODEs. The dynamics of the continuum model \eqref{pdeMAS} are visualized in the flow chart in Fig.~\ref{fig:continuum_approximation}.

The continuum formulation \eqref{continuum_MAS} allows one to trace the containment problem back to the solution of a classical output regulation problem for the 2D-wave equation \eqref{pdeMAS}. For this, \emph{PDE backstepping} can be directly leveraged, ensuring full scalability. In the next step, a feedforward controller must be established to ensure containment asymptotically.

\section{Feedforward controller design}\label{sec:feedforward}
Define the \emph{tracking error}
\begin{equation}\label{tracking_error}
	e(\theta,t) = x(\theta,t) - \Pi(\theta)L(t)
\end{equation}
where $\Pi(\theta) \in \mathbb{R}^{3 \times 3l}$ for $\theta \in [0,1]^2$ remains to be defined. Taking the second time derivative of \eqref{tracking_error} and substituting the continuum model \eqref{pdeMAS} along with the leader dynamics \eqref{leaderModelAggregated} yields the \emph{error system}
\begin{subequations}\label{error_system}
	\begin{align}
		e_{tt}(\theta,t) ={}& \Delta e(\theta,t) + C e_{\theta_1}(\theta,t) + C e_{\theta_2}(\theta,t) + A(\theta)e_t(\theta,t) + F(\theta)e(\theta,t), \quad &&\theta \in (0,1)^2 \\
		e_{tt}(\theta,t) ={}& e_{\theta_1\theta_1}(\theta,t) + C e_{\theta_1}(\theta,t) + A(\theta)e_t(\theta,t) + F(\theta)e(\theta,t), \quad &&\theta \in (0,1) \times \{0,1\} \\
		e_{tt}(\theta,t) ={}& A(\theta)e_t(\theta,t) + F(\theta)e(\theta,t) + B(\theta)\tilde{u}(\theta,t), \quad &&\theta \in \{0,1\} \times [0,1]
	\end{align}
\end{subequations}
if and only if the \emph{feedforward control law}
\begin{subequations}\label{feedforward_controller}
	\begin{align}
		\check{u}(\theta,t) ={}& \Big(\Pi(\theta)P_L S_L^2 - \Delta\Pi(\theta)P_L - C\Pi_{\theta_1}(\theta)P_L - C\Pi_{\theta_2}(\theta)P_L \nonumber\\
		& - A(\theta)\Pi(\theta)P_L S_L - F(\theta)\Pi(\theta)P_L\Big)v_L(t) - G(\theta)P_d v_d(t), \quad &&\theta \in (0,1)^2 \\
		\check{u}(\theta,t) ={}& \Big(\Pi(\theta)P_L S_L^2 - \Pi_{\theta_1\theta_1}(\theta)P_L - C\Pi_{\theta_1}(\theta)P_L \nonumber\\
		& - A(\theta)\Pi(\theta)P_L S_L - F(\theta)\Pi(\theta)P_L\Big)v_L(t) - G(\theta)P_d v_d(t), \quad &&\theta \in (0,1) \times \{0,1\} \\
		B(\theta) u(\theta,t) ={}& \Big( \big(\Pi(\theta)P_L S_L^2 - A(\theta)\Pi(\theta)P_L S_L - F(\theta)\Pi(\theta)P_L\big)v_L(t) \nonumber\\
		& - G(\theta)P_d v_d(t) \Big) + B(\theta) \tilde{u}(\theta,t), \quad &&\theta \in \{0,1\} \times [0,1]
	\end{align}
\end{subequations}
is applied. Here, $\tilde{u}(\theta,t) \in \mathbb{R}^3$ serves as the new input. The proposed control law enables the realization of any predefined desired agent formation $x_{\text{ref}}(\theta,t) = \Pi(\theta)L(t) \in \mathbb{R}^3$ within the three-dimensional space.

\begin{figure}[t]
	\centering
	\includegraphics[width=0.4\textwidth]{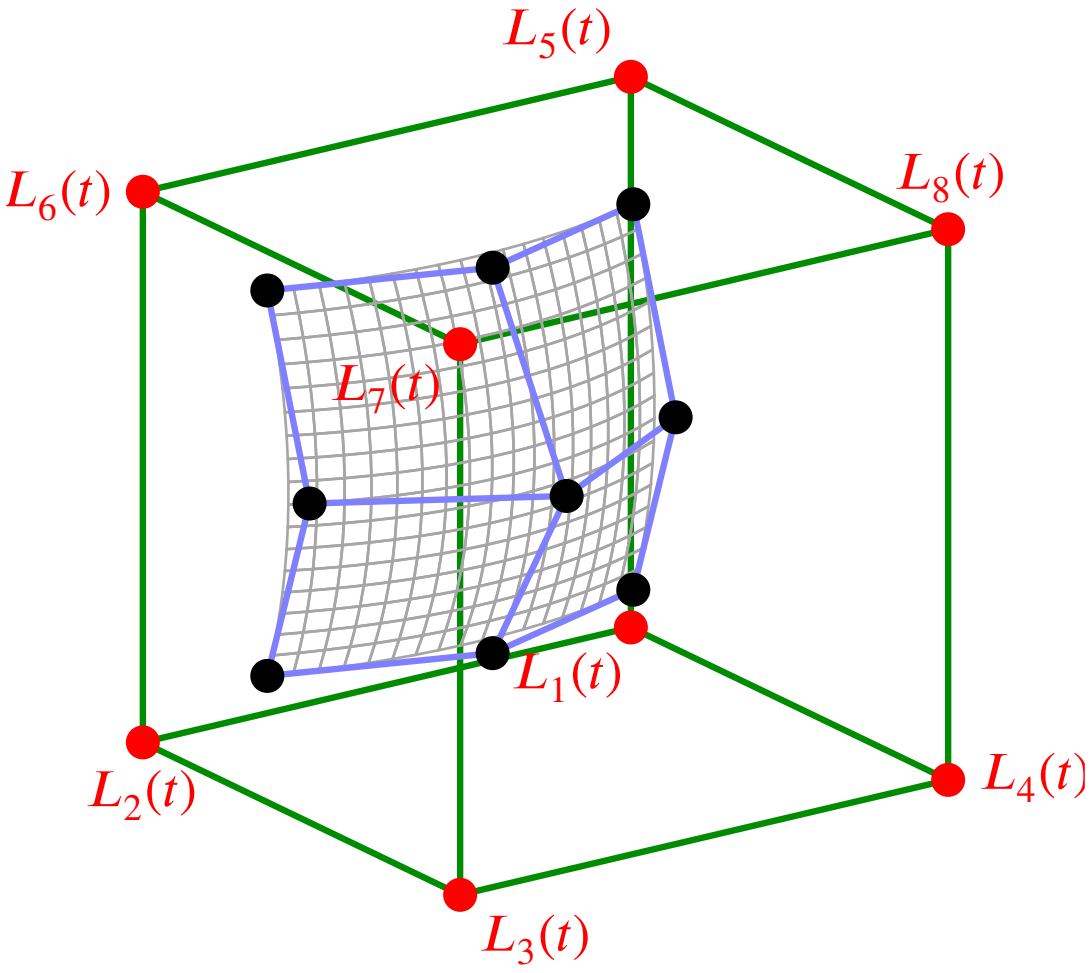}
	\caption{Illustration of the reference formation $x_{\text{ref}}(\theta,t)$ as a Bézier surface (black mesh) embedded in the containment volume (green cuboid) spanned by the dynamic leaders $L_k(t)$, $k=1,\ldots,8$ (red dots). The latter define the control points $B_{pq}L(t)$ (black dots). Due to the convex hull property, the surface is strictly contained within the volume spanned by the leaders.}
	\label{fig:bezier_containment}
\end{figure}

Next, a suitable choice for $\Pi(\theta)$ to guarantee that the target formation stays permanently within the containment volume is established. For this purpose, the \emph{Bézier surface}
\begin{equation}\label{bezier_surface}
	\Pi(\theta)L(t) = \sum_{p=0}^n \sum_{q=0}^m B_{pq}L(t) \, b_p^n(\theta_1) \, b_q^m(\theta_2), \quad \theta \in [0,1]^2,
\end{equation}
is utilized. The coefficient matrices $B_{pq}$ take the form
\begin{equation}\label{bezier_weights}
	B_{pq} = \alpha_{pq}^\top \otimes I_3, \quad p=0,\ldots,n, \quad q=0,\ldots,m,
\end{equation}
where $\otimes$ denotes the Kronecker product. The vectors $\alpha_{pq} = [\alpha_{pq,k}] \in \mathbb{R}^l$ adhere to the constraints $\alpha_{pq,k} \ge 0$ for $k=1,\ldots,l$ and $\sum_{k=1}^l \alpha_{pq,k} = 1$. The parameterizing \emph{control points} of the Bézier surface are thus given by $B_{pq} L (t)$ for $p = 0,\ldots,n$ and $q = 0,\ldots,m$. Moreover, the functions $b_p^n(\theta_1)$ and $b_q^m(\theta_2)$ in \eqref{bezier_surface} represent the \emph{Bernstein polynomials}
\begin{equation}\label{bernstein_poly}
	b_p^n(\theta_1) = \binom{n}{p} \theta_1^p (1-\theta_1)^{n-p}, \quad b_q^m(\theta_2) = \binom{m}{q} \theta_2^q (1-\theta_2)^{m-q}
\end{equation}
of degree $n$ and $m$, respectively. Key characteristics of Bernstein polynomials, which are crucial for the subsequent derivations, include the \emph{partition of unity}
\begin{equation}\label{partitionOfUnity}
	1 = \sum_{p=0}^n b_p^n(\theta_1), \quad \theta_1 \in [0,1], \qquad 1 = \sum_{q=0}^m b_q^m(\theta_2), \quad \theta_2 \in [0,1],
\end{equation}
as well as their \emph{positivity}
\begin{equation}\label{positivityBernstein}
	b_p^n(\theta_1) \ge 0, \quad \theta_1 \in [0,1], \qquad b_q^m(\theta_2) \ge 0, \quad \theta_2 \in [0,1].
\end{equation}
A comprehensive discussion of Bézier surfaces and their inherent properties is available in \cite[Ch.~16]{farin_curves_2002}. An illustration depicting a containment volume spanned by 8 leaders ($L_1,\ldots,L_8$), the corresponding control points, and the generated Bézier surface is provided in Fig.~\ref{fig:bezier_containment}.

The next lemma shows that the agent formation defined by \eqref{bezier_surface} satisfies the containment property \eqref{containmentControlProblemPDE}.

\begin{lemma}[reference formation]\label{lem:containment}
	The reference formation $x_{\text{ref}}(\theta,t) = \Pi(\theta)L(t)$ with $\Pi(\theta)$ defined in \eqref{bezier_surface}--\eqref{bezier_weights} satisfies $x_{\text{ref}}(\theta,t) \in \operatorname{Co}(L_k(t), k=1,\ldots,l)$ for all $\theta \in [0,1]^2$.
\end{lemma}
\begin{proof}
	Because $\sum_{k=1}^l \alpha_{pq,k} = 1$ and $\alpha_{pq,k} \ge 0$, the points $P_{pq}(t) = B_{pq}L(t) = \sum_{k=1}^l \alpha_{pq,k} L_k(t)$ represent convex linear combinations of the dynamic leaders, meaning $P_{pq}(t) \in \operatorname{Co}(L_k(t), k=1,\ldots,l)$. 
	Multiplying both partition of unity properties \eqref{partitionOfUnity} yields $\sum_{p=0}^n \sum_{q=0}^m b_p^n(\theta_1)b_q^m(\theta_2) = 1$. Together with the positivity \eqref{positivityBernstein} of the Bernstein polynomials, \eqref{bezier_surface} can be written as $x_{\text{ref}}(\theta,t) = \sum_{p=0}^n \sum_{q=0}^m P_{pq}(t) b_p^n(\theta_1)b_q^m(\theta_2)$, which is a convex linear combination of the points $P_{pq}(t)$. Thus, $x_{\text{ref}}(\theta,t)$ lies in the convex hull spanned by $P_{pq}(t)$, which itself lies in the convex hull spanned by the leaders $L(t)$ and therefore, $x_{\text{ref}}(\theta,t) \in \operatorname{Co}(L_k(t), k=1,\ldots,l)$ holds for all $\theta \in [0,1]^2$. 
\end{proof}

Consequently, if the feedforward controller \eqref{feedforward_controller} is applied and a tracking controller ensures an exponentially stable error system \eqref{error_system} then the containment control problem \eqref{containmentControlProblemPDE} is solved, since the formation $\Pi(\theta)L(t)$ lies within the containment volume by Lemma \ref{lem:containment}. It therefore remains to determine a tracking controller, which is accomplished by PDE backstepping in the subsequent section.

\section{Stabilization of the tracking error dynamics}\label{sec:trackingController}

\begin{figure}[t]
	\centering
	\includegraphics[width=\textwidth]{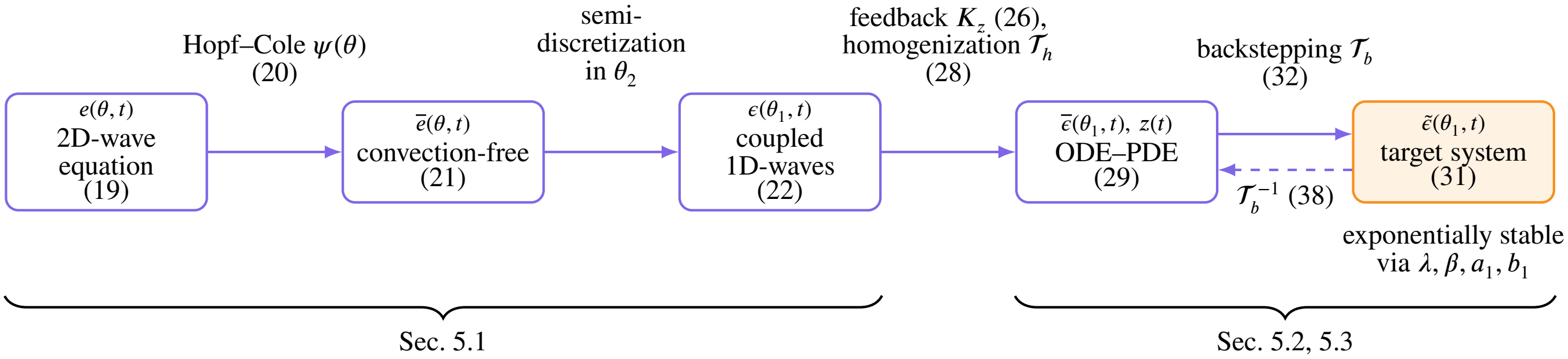}
	\caption{Chain of state transformations in the tracking error stabilization. The scalar error system \eqref{scalar_error} is rendered convection-free by the Hopf--Cole-type transformation \eqref{hopfcole} and subsequently semidiscretized in $\theta_2$, which leads to the coupled 1D-wave equation \eqref{coupled1D}. Therein, the boundary dynamics at $\theta_1 = 0$ are stabilized by the state feedback \eqref{Uzero}, whereas the remaining inhomogeneous BC is removed by the homogenization \eqref{homogenization}. The resulting system \eqref{homogenized} is transformed into the target system \eqref{targetSystem} by the backstepping transformation \eqref{backstepping}, whose inverse \eqref{inv_backstepping} is also provided.}
	\label{fig:chain_feedback}
\end{figure}

In order to stabilize the tracking error dynamics \eqref{error_system}, a state feedback has to be determined such that the resulting closed-loop system is exponentially stable in a suitable norm with a prescribed rate of convergence. To this end, the error system is subjected to the chain of state transformations shown in Fig.~\ref{fig:chain_feedback}, which are described in the following subsections.

\subsection{Hopf--Cole-type transformation and spatial semidiscretization}\label{sec:tc_normalform}

Since $A(\theta)$, $F(\theta)$ and $C$ in \eqref{error_system} are diagonal, the components of $e(\theta,t) = \col{e^1,e^2,e^3}$ are decoupled. It is therefore sufficient to consider for each $k \in \{1,2,3\}$ the \emph{scalar 2D-wave equation}
\begin{subequations}\label{scalar_error}
	\begin{align}
		e_{tt}(\theta,t) ={}& \Delta e(\theta,t) + c e_{\theta_1}(\theta,t) + c e_{\theta_2}(\theta,t) + a(\theta)e_{t}(\theta,t) + f(\theta)e(\theta,t), && \theta \in (0,1)^2 \label{scalar_error_2d_pde}\\
		e_{tt}(\theta,t) ={}& e_{\theta_1\theta_1}(\theta,t) + c e_{\theta_1}(\theta,t) + a(\theta)e_{t}(\theta,t) + f(\theta)e(\theta,t), && \theta \in (0,1)\times\{0,1\} \label{scalar_error_1d_pde}\\
		e_{tt}(\theta,t) ={}& a(\theta)e_{t}(\theta,t) + f(\theta)e(\theta,t) + b(\theta)\TL{u}(\theta,t), && \theta \in \{0,1\}\times[0,1],
	\end{align}
\end{subequations}
where the superscript $k$ is dropped and $a(\theta) = a^k(\theta)$, $f(\theta) = f^k(\theta)$, $b(\theta) = b^k(\theta)$ and $c = c_k$ denote the corresponding diagonal entries of $A(\theta)$, $F(\theta)$, $B(\theta)$ and $C$. The in-domain convection terms $c e_{\theta_1} + c e_{\theta_2}$ are removed by the \emph{Hopf--Cole-type transformation}
\begin{equation}\label{hopfcole}
	\OL{e}(\theta,t) = \underbrace{\e^{\frac{1}{2}c(\theta_1+\theta_2)}}_{\psi(\theta)}e(\theta,t)
\end{equation}
yielding
\begin{subequations}\label{error_hopf_cole}
	\begin{align}
		\OL{e}_{tt}(\theta,t) ={}& \Delta \OL{e}(\theta,t) + a(\theta)\OL{e}_{t}(\theta,t) + p(\theta)\OL{e}(\theta,t), && \theta \in (0,1)^2 \label{error_hopf_cole_2d_pde}\\
		\OL{e}_{tt}(\theta,t) ={}& \OL{e}_{\theta_1\theta_1}(\theta,t) + a(\theta)\OL{e}_{t}(\theta,t) + p_b(\theta)\OL{e}(\theta,t), && \theta \in (0,1)\times\{0,1\} \label{error_hopf_cole_1d_pde}\\
		\OL{e}_{tt}(\theta,t) ={}& a(\theta)\OL{e}_{t}(\theta,t) + f(\theta)\OL{e}(\theta,t) + b(\theta)\bar{u}(\theta,t), && \theta \in \{0,1\}\times[0,1],
	\end{align}
\end{subequations}
with $p(\theta) = f(\theta) - \tfrac{1}{2}c^2$, $p_b(\theta) = f(\theta) - \tfrac{1}{4}c^2$ and the new input $\bar{u}(\theta,t) = \psi(\theta) \TL{u}(\theta,t)$.

In order to apply backstepping in one spatial direction, the dynamics are semidiscretized in $\theta_2$ on the uniform grid $\theta_2^j = j/M$, $j = 0,\ldots,M$. Approximating the second partial derivative in $\theta_2$ by the centred three-point finite difference scheme $\OL{e}_{\theta_2\theta_2}(\theta_1,\theta_2^j) \approx M^2\big(\OL{e}(\theta_1,\theta_2^{j+1}) - 2\OL{e}(\theta_1,\theta_2^j) + \OL{e}(\theta_1,\theta_2^{j-1})\big)$, $j=1,\ldots,M-1$, and collecting the grid values into the state $\epsilon(\theta_1,t) = \col{\OL{e}(\theta_1,\theta_2^0,t),\ldots,\OL{e}(\theta_1,\theta_2^M,t)} \in \rset^{M+1}$ yields the \emph{coupled 1D-wave equation}
\begin{subequations}\label{coupled1D}
	\begin{align}
		\epsilon_{tt}(\theta_1,t) ={}& \epsilon_{\theta_1\theta_1}(\theta_1,t) + A(\theta_1)\epsilon_{t}(\theta_1,t) + F(\theta_1)\epsilon(\theta_1,t), && \theta_1 \in (0,1) \label{coupled1D_pde}\\
		\epsilon_{tt}(0,t) ={}& A_0 \epsilon_{t}(0,t) + F_0\epsilon(0,t) + \bar{\bar{u}}(0,t) \label{coupled1D_bc0}\\
		\epsilon_{tt}(1,t) ={}& A_1 \epsilon_{t}(1,t) + F_1\epsilon(1,t) + \bar{\bar{u}}(1,t) \label{coupled1D_bc1}
	\end{align}
\end{subequations}
with the new inputs $\bar{\bar{u}}(i,t) = \col{ b(i,\theta_2^0) \bar{u}(i,\theta_2^0,t),\ldots, b(i,\theta_2^M)\bar{u}(i,\theta_2^M,t)}$, $i\in\{0,1\}$, absorbing the boundary input gains. Therein, $A(\theta_1) = \diag{a(\theta_1,\theta_2^0),\ldots,a(\theta_1,\theta_2^M)}$ collects the damping terms, $A_i$, $F_i$ are the corresponding constant boundary matrices, and
\begin{equation}\label{F_explicit}
	F(\theta_1) = \begin{bmatrix}
		p_b(\theta_1,0) & 0 & 0 & \cdots & 0 \\
		h & -2h+p(\theta_1,\theta_2^1) & h & \ddots & 0 \\
		0 & h & -2h+p(\theta_1,\theta_2^2) & \ddots & \vdots \\
		\vdots & \ddots & \ddots & \ddots & h \\
		0 & \cdots & 0 & 0 & p_b(\theta_1,1)
	\end{bmatrix} \in \rset^{(M+1)\times (M+1)}, \quad h = M^2.
\end{equation}
The first and last rows absorb the boundary PDEs \eqref{error_hopf_cole_1d_pde} along $\theta_2 \in \{0,1\}$.  

\subsection{Stabilization of the boundary dynamics and homogenization}\label{sec:tc_homogenization}

The next step consists of representing \eqref{coupled1D} as an ODE-PDE system. In order to determine a state space representation of the boundary dynamics \eqref{coupled1D_bc0}, define the state $z(t) = \col{\epsilon(0,t),\epsilon_t(0,t)} \in \rset^{2(M+1)}$ leading to
\begin{equation}\label{Zode}
	\dot{z}(t) = A_z z(t) + B_z \bar{\bar{u}}(0,t), \qquad A_z = \begin{bmatrix} 0 & I \\ F_0 & A_0 \end{bmatrix} \in \rset^{2(M+1)\times 2(M+1)}, \quad B_z = \begin{bmatrix} 0 \\ I \end{bmatrix} \in \rset^{2(M+1)\times(M+1)}.
\end{equation}
The components of $z$ are extracted by
\begin{equation}\label{P_def}
	\epsilon(0,t) = P_1z(t), \qquad \epsilon_t(0,t) = P_2z(t), \qquad P_1 = [I,\,0], \quad P_2 = [0,\,I] \in \rset^{(M+1)\times 2(M+1)}.
\end{equation}
Since $(A_z, B_z)$ is controllable, the system \eqref{Zode} can be stabilized with the state feedback
\begin{equation}\label{Uzero}
	\bar{\bar{u}}(0,t) = -K_z z(t), \qquad K_z \in \rset^{(M+1)\times 2(M+1)},
\end{equation}
such that $\OL{A}_z = A_z - B_zK_z$ is Hurwitz. 
The resulting intermediate ODE-PDE system reads
\begin{subequations}\label{ODE-PDE_Interm}
	\begin{align}
		\epsilon_{tt}(\theta_1,t) ={}& \epsilon_{\theta_1\theta_1}(\theta_1,t) + A(\theta_1)\epsilon_{t}(\theta_1,t) + F(\theta_1)\epsilon(\theta_1,t), && \theta_1 \in (0,1) \label{ODE-PDE_Interm_pde}\\
		\epsilon(0,t) ={}& P_1 z(t) \label{ODE-PDE_Interm_bc0}\\
		\epsilon_{tt}(1,t) ={}& A_1\epsilon_{t}(1,t) + F_1\epsilon(1,t) + \bar{\bar{u}}(1,t) \label{ODE-PDE_Interm_bc1}\\
		\dot{z}(t) ={}& \OL{A}_z z(t). \label{ODE-PDE_Interm_ODE}
	\end{align}
\end{subequations}

In order to simplify the controller design, the boundary condition at $\theta_1 = 0$ is homogenized. To this end, the \emph{homogenization transformation} $\mathcal{T}_h$ defined by
\begin{equation}\label{homogenization}
	\OL{\epsilon}(\theta_1,t) = \epsilon(\theta_1,t) - (1-\theta_1)P_1z(t)
\end{equation}
is introduced, which maps \eqref{ODE-PDE_Interm} into
\begin{subequations}\label{homogenized}
	\begin{align}
		\OL{\epsilon}_{tt}(\theta_1,t) ={}& \OL{\epsilon}_{\theta_1\theta_1}(\theta_1,t) + A(\theta_1)\OL{\epsilon}_{t}(\theta_1,t) + F(\theta_1)\OL{\epsilon}(\theta_1,t) + R(\theta_1)z(t), && \theta_1 \in (0,1) \label{homogenized_pde}\\
		\OL{\epsilon}(0,t) ={}& 0 \label{homogenized_bc0}\\
		\OL{\epsilon}_{tt}(1,t) ={}& A_1\OL{\epsilon}_{t}(1,t) + F_1\OL{\epsilon}(1,t) + \bar{\bar{u}}(1,t) \label{homogenized_bc1}\\
		\dot{z}(t) ={}& \OL{A}_z z(t)
	\end{align}
\end{subequations}
with 
\begin{equation}\label{Rmatrix}
	R(\theta_1) = (1-\theta_1)\big[A(\theta_1)P_2 + F(\theta_1)P_1 - P_2\OL{A}_z\big],
\end{equation}
in which the relation $P_1\OL{A}_z = P_2$ following from \eqref{Zode}, \eqref{Uzero} and \eqref{P_def} has been used.

\subsection{Backstepping transformation and kernel equations}\label{sec:tc_kernel}

The error system \eqref{homogenized} is mapped into the \emph{target system}
\begin{subequations}\label{targetSystem}
	\begin{align}
		\TL{\epsilon}_{tt}(\theta_1,t) ={}& \TL{\epsilon}_{\theta_1\theta_1}(\theta_1,t) - \lambda\TL{\epsilon}_{t}(\theta_1,t) + \big(F(\theta_1) - \beta I\big)\TL{\epsilon}(\theta_1,t) + \TL{R}(\theta_1)z(t), && \theta_1 \in (0,1) \label{targetPDE}\\
		\TL{\epsilon}(0,t) ={}& 0 \label{targetBC0}\\
		\TL{\epsilon}_{tt}(1,t) ={}& -a_1\TL{\epsilon}_{t}(1,t) - b_1\TL{\epsilon}(1,t) \label{targetBC1}\\
		\dot{z}(t) ={}& \OL{A}_z z(t) \label{targetODE}
	\end{align}
\end{subequations}
with the freely assignable design parameters $\lambda,\beta,a_1,b_1 > 0$ by making use of the \emph{backstepping transformation}
\begin{equation}\label{backstepping}
	\TL{\epsilon}(\theta_1,t) = H(\theta_1)\OL{\epsilon}(\theta_1,t) - \int_0^{\theta_1}\!\! K(\theta_1,\zeta_1)\OL{\epsilon}(\zeta_1,t)\,\d\zeta_1 - \int_0^{\theta_1}\!\! S(\theta_1,\zeta_1)\OL{\epsilon}_t(\zeta_1,t)\,\d\zeta_1 = \mathcal{T}_b[\OL{\epsilon}(\cdot,t)](\theta_1)
\end{equation}
with the kernels $K(\theta_1,\zeta_1),\,S(\theta_1,\zeta_1) \in \rset^{(M+1)\times (M+1)}$ and $H(\theta_1) = \diag{h_0(\theta_1),\ldots,h_M(\theta_1)} \in \rset^{(M+1)\times (M+1)}$. Therein, the matrix $\TL{R}(\theta_1)$ in \eqref{targetPDE} is given by
\begin{equation}\label{Rtilde}
	\TL{R}(\theta_1) = H(\theta_1)R(\theta_1) - \int_0^{\theta_1}\!\!\big[K(\theta_1,\zeta_1) + S(\theta_1,\zeta_1)A(\zeta_1)\big]R(\zeta_1)\,\d\zeta_1 - \int_0^{\theta_1}\!\! S(\theta_1,\zeta_1)R(\zeta_1)\,\d\zeta_1\,\big(\OL{A}_z + \lambda I\big).
\end{equation}
The associated \emph{boundary feedback law} is obtained by inserting \eqref{backstepping} into the boundary condition \eqref{homogenized_bc1} and solving for $\bar{\bar{u}}(1,t)$, which yields
\begin{align}\label{feedback}
	\bar{\bar{u}}(1,t) &= -A_1\OL{\epsilon}_t(1,t) - F_1\OL{\epsilon}(1,t) + H^{-1}(1)\bigg[c_{\OL{\epsilon}}\OL{\epsilon}(1,t) + c_{\OL{\epsilon}_t}\OL{\epsilon}_t(1,t) + c_{\OL{\epsilon}_\theta}\OL{\epsilon}_{\theta_1}(1,t) + S(1,1)\OL{\epsilon}_{\theta_1 t}(1,t) + \int_0^1\!\!\Phi_{\OL{\epsilon}}(\zeta_1) \OL{\epsilon}(\zeta_1)\,\d\zeta_1 \nonumber \\
	&\hphantom{{}= -A_1\OL{\epsilon}_t(1,t) - F_1\OL{\epsilon}(1,t) + H^{-1}(1)\bigg[} + \int_0^1 \Phi_{\OL{\epsilon}_t}(\zeta_1) \OL{\epsilon}_t(\zeta_1)\,\d\zeta_1 + \Big(\int_0^1 \Phi_z(\zeta_1)\,\d\zeta_1\Big) z(t)\bigg]\\
	&= \mathcal{K}[\OL{\epsilon}(\cdot,t), \OL{\epsilon}_t(\cdot,t), \OL{\epsilon}_\theta(1,t), \OL{\epsilon}_{\theta t}(1,t), z(t)]\nonumber
\end{align}
with
\begin{subequations}
	\begin{align}\label{coeffs_feedback}
		c_{\OL{\epsilon}} ={}& -\big(b_1H(1) + a_1S_\zeta(1,1) + J_\zeta(1)\big), \quad c_{\OL{\epsilon}_t} = -\big(a_1H(1) + S_\zeta(1,1)\big), \quad c_{\OL{\epsilon}_\theta} = a_1S(1,1) + J(1)\\	
		\Phi_{\OL{\epsilon}}(\zeta_1) ={}& b_1 K(1,\zeta_1) + a_1 \big(S_{\zeta_1 \zeta_1}(1,\zeta_1) + S(1,\zeta_1)F(\zeta_1)\big) + J_{\zeta_1 \zeta_1}(\zeta_1) + J(\zeta_1)F(\zeta_1)\\	
		\Phi_{\OL{\epsilon}_t}(\zeta_1) ={}& b_1 S(1,\zeta_1) + a_1 J(\zeta_1) + J(\zeta_1)A(\zeta_1) + S_{\zeta_1 \zeta_1}(1,\zeta_1) + S(1,\zeta_1)F(\zeta_1)\\
		\Phi_z(\zeta_1) ={}& a_1 S(1,\zeta_1)R(\zeta_1) + S(1,\zeta_1) R(\zeta_1) \OL{A}_z + J(\zeta_1) R(\zeta_1)
	\end{align}
\end{subequations}
and $J(\zeta_1) = K(1,\zeta_1) + S(1,\zeta_1)A(\zeta_1)$. The feedback \eqref{feedback} is realized by the controlled agents at $\theta_1 = 1$. The inverse $H^{-1}(1)$ in \eqref{feedback} is guaranteed to exist as will be shown in the following section. 

The kernel equations ensuring that \eqref{backstepping} maps \eqref{homogenized} into \eqref{targetSystem} are derived in the following. Inserting \eqref{backstepping} into \eqref{targetPDE} and differentiating twice with respect to $\theta_1$ and $t$, using the Leibniz rule, substituting the open-loop dynamics \eqref{homogenized} for $\OL{\epsilon}_{tt}$, integrating by parts and comparing coefficients yields \eqref{Rtilde} and the \emph{kernel equations}
\begin{subequations}\label{kernelEqns}
	\begin{align}
		K_{\theta\theta}(\theta,\zeta) - K_{\zeta\zeta}(\theta,\zeta) ={}& K(\theta,\zeta)F(\zeta) - \big(F(\theta) - \beta I\big)K(\theta,\zeta) + S(\theta,\zeta)\big(A(\zeta) + \lambda I\big)F(\zeta) \nonumber\\
		& + S_{\zeta\zeta}(\theta,\zeta)\big(A(\zeta) + \lambda I\big) + 2S_\zeta(\theta,\zeta)A_\zeta(\zeta) + S(\theta,\zeta)A_{\zeta\zeta}(\zeta) \label{kernelK}\\
		S_{\theta\theta}(\theta,\zeta) - S_{\zeta\zeta}(\theta,\zeta) ={}& K(\theta,\zeta)\big(A( \zeta) + \lambda I\big) + S(\theta,\zeta)F(\zeta) - \big(F(\theta) - \beta I\big)S(\theta,\zeta) + S(\theta,\zeta)A(\zeta)\big(A(\zeta) + \lambda I\big) \label{kernelS}\\
		2\tfrac{\d}{\d\theta}K(\theta,\theta) ={}& \big(F(\theta) - \beta I\big)H(\theta) - H(\theta)F(\theta) + H''(\theta) - S_\zeta(\theta,\theta)\big(A(\theta) + \lambda I\big) - S(\theta,\theta)A'(\theta) \label{kernelKtrace}\\
		2\tfrac{\d}{\d\theta}S(\theta,\theta) ={}& -H(\theta)\big(A(\theta) + \lambda I\big) \label{kernelStrace}\\
		2H'(\theta) ={}& -S(\theta,\theta)\big(A(\theta) + \lambda I\big) \label{kernelH}\\
		K(\theta,0) ={}& 0, \quad S(\theta,0) = 0, \quad H(0) = I \label{kernelBC}.
	\end{align}
\end{subequations}
The kernel equations are defined on the triangular domain $\Omega = \{(\theta,\zeta)\,|\,0 \leq \zeta \leq \theta \leq 1\}$ and $\theta_1 \to \theta,\zeta_1 \to \zeta $ for brevity. 

\begin{rem}\label{rem:decayrate}
	The coupling $F(\theta_1)$ is intentionally retained in \eqref{targetPDE}, as the corresponding successive approximation to solve \eqref{kernelEqns} would otherwise be numerically ill-conditioned. 
\end{rem}

\subsection{Solution of the kernel equations}\label{sec:tc_solution}

The next theorem presents the well-posedness of the kernel equations.

\begin{theorem}[Well-posedness of the kernel equations]\label{thm:kernel}
	The kernel equations \eqref{kernelEqns} have a unique $C^2$-solution $H, K, S \in \rset^{(M+1)\times (M+1)}$ on $\Omega = \{(\theta_1,\zeta_1)\,|\,0 \leq \zeta_1 \leq \theta_1 \leq 1\}$. Therein, the matrix $H(\theta) = \diag{h_0(\theta),\ldots,h_M(\theta)}$ is explicitly given by
	\begin{equation}\label{Hclosed}
		h_i(\theta) = \cosh\Phi_i(\theta), \qquad \Phi_i(\theta) = \tfrac{1}{2}\int_0^\theta\big(a_i(\tau) + \lambda\big)\,\d\tau, \qquad i = 0,\ldots,M.
	\end{equation}
\end{theorem}

The proof of Theorem~\ref{thm:kernel} is given in Appendix~\ref{app:kernel}. It should be noted that the smoothness $A,F \in C^2([0,1]^2)$ is inherited by the kernels, i.e., $H,K,S \in C^2(\Omega)$. Consequently, the boundary feedback \eqref{feedback} is well-defined, since its gains \eqref{coeffs_feedback} depend on the kernels and their first and second derivatives evaluated at $\theta_1 = 1$, all of which exist on $\Omega$. Furthermore, \eqref{Hclosed} implies that $H^{-1}(\theta_1) = \diag{(\cosh\Phi_i(\theta_1))^{-1}}$ exists with $\|H^{-1}(\theta_1)\|_2 \leq 1$, which, in particular, verifies the existence of $H^{-1}(1)$ used in \eqref{feedback}.

For the stability analysis in the next section, also the inverse of the backstepping transformation \eqref{backstepping} is required. To this end, the \emph{inverse backstepping transformation}
\begin{equation}\label{inv_backstepping}
	\OL{\epsilon}(\theta_1,t) = H_I(\theta_1)\TL{\epsilon}(\theta_1,t) - \int_0^{\theta_1}\!\! K_I(\theta_1,\zeta_1)\TL{\epsilon}(\zeta_1,t)\,\d\zeta_1 - \int_0^{\theta_1}\!\! S_I(\theta_1,\zeta_1)\TL{\epsilon}_t(\zeta_1,t)\,\d\zeta_1 = \mathcal{T}^{-1}_b[\TL{\epsilon}(\cdot,t)](\theta_1)
\end{equation}
with the integral kernels $K_I(\theta_1,\zeta_1),\,S_I(\theta_1,\zeta_1) \in \rset^{(M+1)\times(M+1)}$ and the diagonal kernel $H_I(\theta_1) \in \rset^{(M+1)\times(M+1)}$ is introduced, which maps the target system \eqref{targetSystem} back into the error system \eqref{homogenized}. The corresponding kernel equations follow from repeating the derivation of Section~\ref{sec:tc_kernel} with the roles of \eqref{homogenized} and \eqref{targetSystem} interchanged, i.e., inserting \eqref{inv_backstepping} into the PDE of \eqref{homogenized}, differentiating twice with respect to $\theta_1$ and $t$, substituting the target dynamics \eqref{targetPDE} for $\TL{\epsilon}_{tt}$, integrating by parts and comparing coefficients. This yields the \emph{inverse kernel equations}
\begin{subequations}\label{kernelEqnsInv}
	\begin{align}
		K_{I,\theta\theta}(\theta,\zeta) - K_{I,\zeta\zeta}(\theta,\zeta) ={}& K_I(\theta,\zeta)\big(F(\zeta) - \beta I\big) - F(\theta)K_I(\theta,\zeta) \nonumber\\
		& - \big(A(\theta) + \lambda I\big)\big(S_{I,\zeta\zeta}(\theta,\zeta) + S_I(\theta,\zeta)(F(\zeta) - \beta I)\big) \label{kernelKinv}\\
		S_{I,\theta\theta}(\theta,\zeta) - S_{I,\zeta\zeta}(\theta,\zeta) ={}& -\big(A(\theta) + \lambda I\big)K_I(\theta,\zeta) + S_I(\theta,\zeta)\big(F(\zeta) - \beta I\big) - F(\theta)S_I(\theta,\zeta) \nonumber\\
		& + \lambda\big(A(\theta) + \lambda I\big)S_I(\theta,\zeta) \label{kernelSinv}\\
		2\tfrac{\d}{\d\theta}K_I(\theta,\theta) ={}& F(\theta)H_I(\theta) - H_I(\theta)\big(F(\theta) - \beta I\big) + H_I''(\theta) + \big(A(\theta) + \lambda I\big)S_{I,\zeta}(\theta,\theta) \label{kernelKtraceInv}\\
		2\tfrac{\d}{\d\theta}S_I(\theta,\theta) ={}& \big(A(\theta) + \lambda I\big)H_I(\theta) \label{kernelStraceInv}\\
		2H_I'(\theta) ={}& \big(A(\theta) + \lambda I\big)S_I(\theta,\theta) \label{kernelHinv}\\
		K_I(\theta,0) ={}& 0, \quad S_I(\theta,0) = 0, \quad H_I(0) = I \label{kernelBCinv}
	\end{align}
\end{subequations}
on $\Omega$, in which $S_{I,\zeta}(\theta,\theta) = S_{I,\zeta}(\theta,\zeta)|_{\zeta=\theta}$. In contrast to \eqref{kernelEqns}, no derivatives of the damping coefficient occur in \eqref{kernelKinv}, since the damping $-\lambda I$ of the target system \eqref{targetPDE} is constant, and the signs in \eqref{kernelStraceInv}, \eqref{kernelHinv} are reversed, since the roles of the damped and the undamped system are interchanged. The solvability of \eqref{kernelEqnsInv} is clarified in the following corollary of Theorem \ref{thm:kernel}.

\begin{corollary}[Well-posedness of the inverse kernel equations]\label{cor:kernelInv}
	The inverse kernel equations \eqref{kernelEqnsInv} have a unique $C^2$-solution $H_I, K_I, S_I \in \rset^{(M+1)\times(M+1)}$ on $\Omega$. Therein, the diagonal kernels are explicitly given by
	\begin{equation}\label{HIclosed}
		H_I(\theta) = H(\theta) = \diag{\cosh\Phi_i(\theta)}, \qquad S_I(\theta,\theta) = -S(\theta,\theta) = \diag{\sinh\Phi_i(\theta)}
	\end{equation}
	with $\Phi_i$ from \eqref{Hclosed}.
\end{corollary}
\begin{proof}
	The inverse kernel equations \eqref{kernelEqnsInv} exhibit the same structure as the kernel equations \eqref{kernelEqns}, so that the proof of Theorem \ref{thm:kernel} applies with obvious modifications. In particular, evaluating \eqref{kernelStraceInv} and \eqref{kernelBCinv} element-wise shows that $S_I(\theta,\theta)$ is diagonal, and the ODEs \eqref{kernelStraceInv}, \eqref{kernelHinv} with the ICs $h_{I,i}(0) = 1$ and $S_{I,ii}(0,0) = 0$ have the solution $h_{I,i}(\theta) = \cosh\Phi_i(\theta)$, $S_{I,ii}(\theta,\theta) = \sinh\Phi_i(\theta)$, i.e., \eqref{HIclosed}. With the diagonal values known, transforming \eqref{kernelKinv}, \eqref{kernelSinv} into the characteristic coordinates $\xi = \theta+\zeta$, $\eta = \theta-\zeta$ and integrating results in Volterra integral equations of the second kind of the type \eqref{volterra}, whose unique $C^2$-solution follows by the method of successive approximations as in the proof of Theorem \ref{thm:kernel}.
\end{proof}

\subsection{Stability of the closed-loop system}\label{sec:tc_stability}

In order to conclude the exponential stability of the closed-loop system \eqref{coupled1D} with the control laws \eqref{feedback}, \eqref{Uzero}, the target system \eqref{targetSystem} has to be exponentially stable and the state transformation relating both systems has to be boundedly invertible. Then, the closed-loop state can be calculated from the target system state by a bounded transformation, so that the stability of the latter directly transfers to the closed-loop system. This leads to the main result of this section.

\begin{theorem}[Exponential stability of the closed-loop system]\label{thm:stability}	Assume $\lambda,a_1,b_1 > 0$ and
	\begin{equation}\label{C_beta}
		\beta > C_\beta = \lambda_{\max}(F_{\sup}^{\mathrm{sym}}) + \frac{\lambda}{2} + \frac{1+\lambda/2}{\lambda^2}\kappa^2,
	\end{equation}
	where $F_{\sup}^{\mathrm{sym}} = \tfrac{1}{2}(F_{\sup}+F_{\sup}\t)$ denotes the symmetric part of the entry-wise supremum $F_{\sup} = \sup_{\theta_1 \in [0,1]} F(\theta_1)$ and
	\begin{equation}\label{def_kappa}
		\kappa = \sup_{\theta_1 \in [0,1]}\|F(\theta_1) - F_{\sup}^{\mathrm{sym}}\|_2 < \infty.
	\end{equation}
	Then, the error system consisting of \eqref{coupled1D} and the control laws \eqref{feedback}, \eqref{Uzero} with the state $\epsilon_{\text{cl}} = \col{\epsilon, \epsilon_t, \epsilon(0), \epsilon_t(0), \epsilon(1), \epsilon_t(1) + \Theta_1\epsilon_{\theta_1}(1)}$, in which
	\begin{equation}\label{def_Theta1}
		\Theta_1 = \diag{\tanh\Phi_0(1),\ldots,\tanh\Phi_M(1)}
	\end{equation}
	with $\Phi_i$ from \eqref{Hclosed}, is \emph{exponentially stable} in the norm
	\begin{equation}\label{cl_norm}
		\| \epsilon_{\text{cl}}(t) \|_{\text{cl}} = \Big(\|\epsilon_{\theta_1}(\cdot,t)\|_{L_2}^2 + \|\epsilon_t(\cdot,t)\|_{L_2}^2 + \|\epsilon(0,t)\|^2 + \|\epsilon_t(0,t)\|^2 + \|\epsilon(1,t)\|^2 + \|\epsilon_t(1,t) + \Theta_1\epsilon_{\theta_1}(1,t)\|^2\Big)^{1/2},
	\end{equation}
	i.e., there exist constants $M_{\text{cl}} \geq 1$ and $\alpha_{\text{cl}} > 0$ such that for all ICs $\epsilon(\cdot,0) \in (H^2(0,1))^{M+1}$, $\epsilon_t(\cdot,0) \in (H^1(0,1))^{M+1}$ satisfying the boundary conditions \eqref{coupled1D_bc0}, \eqref{coupled1D_bc1}
	\begin{equation}\label{stability_bound}
		\| \epsilon_{\text{cl}}(t) \|_{\text{cl}} \leq M_{\text{cl}}\,\e^{-\alpha_{\text{cl}} t}\,\| \epsilon_{\text{cl}}(0) \|_{\text{cl}}, \quad t \geq 0
	\end{equation}
	holds.
\end{theorem}

The proof of Theorem \ref{thm:stability} is based on the following lemma, which establishes the exponential stability of the target system and is proven in Appendix~\ref{app:targetstability}.

\begin{lemma}[Exponential stability of the target system]\label{lem:targetstability}
	Let the assumptions of Theorem \ref{thm:stability} be satisfied. Then, the target system \eqref{targetSystem} with the state $\TL{x} = \col{\TL{\epsilon}, \TL{\epsilon}_t, z, \TL{\epsilon}(1), \TL{\epsilon}_t(1)}$ is \emph{exponentially stable} in the norm
	\begin{equation}\label{target_norm}
		\| \TL{x}(t) \| = \Big(\|\TL{\epsilon}_{\theta_1}(\cdot,t)\|_{L_2}^2 + \|\TL{\epsilon}_t(\cdot,t)\|_{L_2}^2 + \|z(t)\|^2 + \|\TL{\epsilon}(1,t)\|^2 + \|\TL{\epsilon}_t(1,t)\|^2\Big)^{1/2},
	\end{equation}
	i.e., there exist constants $\TL{M} \geq 1$ and $\alpha_{\text{cl}} > 0$ such that for all ICs $\TL{\epsilon}(\cdot,0) \in (H^2(0,1))^{M+1}$, $\TL{\epsilon}_t(\cdot,0) \in (H^1(0,1))^{M+1}$ satisfying the boundary conditions \eqref{targetBC0}, \eqref{targetBC1} as well as $\TL{\epsilon}_t(0,0) = 0$
	\begin{equation}\label{target_bound}
		\| \TL{x}(t) \| \leq \TL{M}\,\e^{-\alpha_{\text{cl}} t}\,\| \TL{x}(0) \|, \quad t \geq 0
	\end{equation}
	holds.
\end{lemma}

With the exponential stability of the target system available, the proof of Theorem \ref{thm:stability} can be completed by relating the closed-loop system to the target system \eqref{targetSystem} by a boundedly invertible state transformation.

\begin{proof}[Proof of Theorem \ref{thm:stability}]
	The closed-loop state $\epsilon_{\text{cl}}$ from Theorem \ref{thm:stability} and the target system state $\TL{x} = \col{\TL{\epsilon}, \TL{\epsilon}_t, z, \TL{\epsilon}(1), \TL{\epsilon}_t(1)}$ from Lemma \ref{lem:targetstability} are related by the \emph{state transformation}
	\begin{equation}\label{Tchain}
		\TL{x} = \mathcal{T}\epsilon_{\text{cl}}, \qquad \mathcal{T} = \mathcal{T}_b\mathcal{T}_h,
	\end{equation}
	composed of the homogenization $\mathcal{T}_h$ introduced in \eqref{homogenization} and the backstepping transformation $\mathcal{T}_b$ from \eqref{backstepping} with the inverse \eqref{inv_backstepping}. By making use of the usual arguments and estimates for Volterra integral transformations with the $C^2$-kernels from Theorem \ref{thm:kernel} and Corollary \ref{cor:kernelInv} (see \cite[Sec.~3.3]{smyshlyaev_boundary_2010} and \cite{krstic_boundary_2008}), it can be shown that $\mathcal{T}$ is boundedly invertible w.r.t.\ the norms \eqref{cl_norm} and \eqref{target_norm}, i.e., there exist constants $0 < M_1 \leq M_2 < \infty$ such that the \emph{norm equivalence}
	\begin{equation}\label{normequiv}
		M_1\,\|\epsilon_{\text{cl}}\|_{\text{cl}} \leq \|\TL{x}\| \leq M_2\,\|\epsilon_{\text{cl}}\|_{\text{cl}}
	\end{equation}
	holds. Applying \eqref{normequiv} to $\TL{x}(t) = \mathcal{T}\epsilon_{\text{cl}}(t)$ and to $\TL{x}(0) = \mathcal{T}\epsilon_{\text{cl}}(0)$ in the decay estimate \eqref{target_bound} of Lemma \ref{lem:targetstability} results in
	\begin{equation}\label{final_bound}
		\|\epsilon_{\text{cl}}(t)\|_{\text{cl}} \leq \frac{1}{M_1}\|\TL{x}(t)\| \leq \frac{\TL{M}}{M_1}\e^{-\alpha_{\text{cl}} t}\|\TL{x}(0)\| \leq \underbrace{\frac{M_2}{M_1}\TL{M}}_{M_{\text{cl}}}\e^{-\alpha_{\text{cl}} t}\|\epsilon_{\text{cl}}(0)\|_{\text{cl}}, \qquad t \geq 0,
	\end{equation}
	i.e., the assertion \eqref{stability_bound} with the decay rate $\alpha_{\text{cl}} = \min(\alpha_0,\alpha_\eta)$ from \eqref{chi_decay} and $M_{\text{cl}} = \TL{M}M_2/M_1 \geq 1$, since $M_2 \geq M_1$ and $\TL{M} \geq 1$. 
\end{proof}

\begin{rem}\label{rem:trace}
	For the ICs assumed in Theorem \ref{thm:stability}, the solutions of the closed-loop system retain the regularity $\epsilon(\cdot,t) \in (H^2(0,1))^{M+1}$, $t \geq 0$, since the corresponding classical solutions of the abstract Cauchy problem in Step 2 of the proof of Lemma \ref{lem:targetstability} remain in $\mathcal{D}(\mathcal{A}_{\mathrm{ext}})$ (see \cite[Sec.~II.1, Lem.~1.3]{engel_one-parameter_2008}) and the boundedly invertible transformations $\mathcal{T}_v$ defined by \eqref{def_Tv} and $\mathcal{T}$ from \eqref{Tchain} preserve this regularity. Hence, $\epsilon_{\theta_1}(\cdot,t) \in (H^1(0,1))^{M+1} \subset (C([0,1]))^{M+1}$ holds by \cite[Thm.~8.8]{brezis_functional_2011}, so that the boundary value $\epsilon_{\theta_1}(1,t)$ in \eqref{cl_norm} is well defined.
\end{rem}

\begin{rem}\label{rem:kappa}
	In order to show that the threshold $C_\beta$ in \eqref{C_beta} is finite and computable, let $\OL{p} = \sup_{\theta_1,j}p(\theta_1,\theta_2^j)$, $\OL{p}_b = \sup_{\theta_1,j\in\{0,M\}}p_b(\theta_1,\theta_2^j)$ denote the suprema in $F_{\sup}$, $\underline{p}, \underline{p}_b$ the corresponding infima, and $F^{\mathrm{sym}}(\theta_1) = \tfrac{1}{2}(F(\theta_1)+F\t(\theta_1))$. Since $F(\theta_1)$ and $F_{\sup}$ share the same constant off-diagonal entries $h$ and $0$ (see \eqref{F_explicit}), the difference $F(\theta_1) - F_{\sup}^{\mathrm{sym}}$ splits into a diagonal symmetric part and the constant antisymmetric part $F^{\mathrm{asym}} = \tfrac{1}{2}(F(\theta_1) - F\t(\theta_1))$ of $F(\theta_1)$ yielding
	\begin{equation}\label{M_split}
		F(\theta_1) - F_{\sup}^{\mathrm{sym}} = \underbrace{\begin{bmatrix}
			p_b(\theta_1,0)-\OL{p}_b & & & & \\
			& p(\theta_1,\theta_2^1)-\OL{p} & & & \\
			& & \ddots & & \\
			& & & p(\theta_1,\theta_2^{M-1})-\OL{p} & \\
			& & & & p_b(\theta_1,1)-\OL{p}_b
		\end{bmatrix}}_{F^{\mathrm{sym}}(\theta_1) - F_{\sup}^{\mathrm{sym}}} + \underbrace{\frac{h}{2}\begin{bmatrix}
			0 & -1 & & & \\
			1 & 0 & & & \\
			& & \ddots & & \\
			& & & 0 & 1 \\
			& & & -1 & 0
		\end{bmatrix}}_{F^{\mathrm{asym}}} .
	\end{equation}
	The diagonal entries of $F^{\mathrm{sym}}(\theta_1) - F_{\sup}^{\mathrm{sym}}$ are bounded by $\OL{p}-\underline{p}$ and $\OL{p}_b-\underline{p}_b$, whereas $F^{\mathrm{asym}}$ carries the entries $\pm h/2$ and thus $\|F^{\mathrm{asym}}\|_2 = h/2$. The triangle inequality applied to \eqref{M_split} thus gives
	\begin{equation}\label{kappa_bound}
		\kappa \leq \max\big(\OL{p}-\underline{p},\, \OL{p}_b-\underline{p}_b\big) + \tfrac{h}{2} < \infty
	\end{equation}
	allowing one to estimate $C_\beta$ in \eqref{C_beta} by
	\begin{equation}\label{C_beta_bound}
		C_\beta \leq \lambda_{\max}(F_{\sup}^{\mathrm{sym}}) + \frac{\lambda}{2} + \frac{1+\lambda/2}{\lambda^2}\left(\max\big(\OL{p}-\underline{p},\, \OL{p}_b-\underline{p}_b\big) + \frac{h}{2}\right)^{\!2} = R_\beta,
	\end{equation}
	so that the assumption $\beta > C_\beta$ of Theorem~\ref{thm:stability} is satisfied for $\beta > R_\beta$.
\end{rem}

\section{Observer design}\label{sec:observer}

The realization of the feedforward controller \eqref{feedforward_controller} and the state feedback \eqref{feedback} assumes the knowledge of the state of the continuum MAS as well as of the disturbance model state $v_d(t)$, which are not accessible. To this end, an infinite-dimensional disturbance observer is designed for the continuum MAS \eqref{pdeMAS}. The distribution of the signal model state $\omega(t)$ from the controlled agents to the in-domain agents is subsequently addressed by a cooperative signal observer. It is assumed that the leader states $v_L(t)$ are available to the controlled agents.

\subsection{Disturbance observer}\label{sec:disturbanceObserver}

For the disturbance observer design, the continuum MAS \eqref{pdeMAS} is considered component-wise as in \eqref{scalar_error}. The Hopf--Cole-type transformation \eqref{hopfcole} together with the $\theta_2$-semidiscretization of Section \ref{sec:tc_normalform} is applied to the components of the state $x$ of \eqref{pdeMAS}, yielding the \emph{coupled 1D-wave equation}
\begin{subequations}\label{obsvSystem}
	\begin{align}
		\varphi_{tt}(\theta_1,t) ={}& \varphi_{\theta_1\theta_1}(\theta_1,t) + A(\theta_1)\varphi_{t}(\theta_1,t) + F(\theta_1)\varphi(\theta_1,t) + \OL{G}(\theta_1)P_d v_d(t), && \theta_1 \in (0,1) \label{obsvSystem_pde}\\
		\varphi_{tt}(j,t) ={}& A_{j}\varphi_{t}(j,t) + F_{j}\varphi(j,t) + \OL{G}_{j}P_d v_d(t) + \bar{\bar{u}}(j,t), && j \in \{0,1\} \label{obsvSystem_bc}\\
		\dot{v}_d(t) ={}& S_d v_d(t) \label{obsvSystem_dist}
	\end{align}
\end{subequations}
with the semidiscretized state $\varphi(\theta_1,t) = \col{\OL{x}(\theta_1,\theta_2^0,t),\ldots,\OL{x}(\theta_1,\theta_2^M,t)} \in \rset^{M+1}$, $\OL{x}(\theta,t) = \psi(\theta)x(\theta,t)$, which is driven by the disturbance model \eqref{disturbanceModel} through the transformed and semidiscretized disturbance input matrix
\begin{equation}\label{Gtransformed}
	\OL{G}(\theta_1) = \diag{\psi(\theta_1,\theta_2^0),\ldots,\psi(\theta_1,\theta_2^M)}\,\col{G_i(\theta_1,\theta_2^0),\ldots,G_i(\theta_1,\theta_2^M)} \in \rset^{(M+1)\times q}, \qquad \OL{G}_{j} = \OL{G}(j),
\end{equation}
with $i=1,2,3$. Therein, $G_i(\theta_1,\theta_2^k) \in \rset^{1\times q}$, $k \in \{0,\ldots,M\}$, denotes the $i$-th row of $G(\theta)$ in \eqref{pdeMAS} at the grid point $\theta_2^k$ and $\psi(\theta)$ is the Hopf--Cole transformation in \eqref{hopfcole}. The controlled agents at the boundaries $\theta_1 \in \{0,1\}$ are assumed to have access to the \emph{measurements}
\begin{equation}\label{obsvOutput}
	y_m(t) = \col{y_{m,1}(t),\,y_{m,2}(t),\,y_{m,3}(t),\,y_{m,4}(t)} = \col{\varphi(0,t),\,\varphi(1,t),\,\varphi_{\theta_1}(0,t),\,\varphi_{\theta_1 t}(0,t)},
\end{equation}
comprising the absolute boundary positions $y_{m,1},y_{m,2}$ and the relative position and velocity $y_{m,3},y_{m,4}$ of the neighbours at $\theta_1 = 0$. Collecting the boundary dynamics \eqref{obsvSystem_bc} and the disturbance model \eqref{obsvSystem_dist} into the lumped state $\chi(t) = \col{\varphi(0,t),\varphi_t(0,t),\varphi(1,t),\varphi_t(1,t),v_d(t)} \in \rset^{4(M+1)+n_d}$, the system \eqref{obsvSystem} takes the \emph{ODE-PDE form}
\begin{subequations}\label{obsvPlant}
	\begin{align}
		\varphi_{tt}(\theta_1,t) ={}& \varphi_{\theta_1\theta_1}(\theta_1,t) + A(\theta_1)\varphi_{t}(\theta_1,t) + F(\theta_1)\varphi(\theta_1,t) + \OL{G}(\theta_1)P_dC_d\chi(t), && \theta_1 \in (0,1) \label{obsvPlant_pde}\\
		\varphi(j,t) ={}& C_j\chi(t), && j \in \{0,1\} \label{obsvPlant_bc}\\
		\dot{\chi}(t) ={}& A_\chi\chi(t) + B_\chi\bar{\bar{u}}(t) \label{obsvPlant_ode}
	\end{align}
\end{subequations}
with the matrices $C_0 = [I,0,0,0,0]$, $C_1 = [0,0,I,0,0]$ and $C_d = [0,0,0,0,I]$ extracting the boundary positions $\varphi(0,t),\varphi(1,t)$ and the state $v_d = C_d\chi$ of the disturbance model and
\begin{equation}\label{Achi}
	A_\chi = \begin{bmatrix} 0 & I & 0 & 0 & 0 \\ F_0 & A_0 & 0 & 0 & \OL{G}_0P_d \\ 0 & 0 & 0 & I & 0 \\ 0 & 0 & F_1 & A_1 & \OL{G}_1P_d \\ 0 & 0 & 0 & 0 & S_d \end{bmatrix}, \qquad B_\chi = \begin{bmatrix} 0 & 0 \\ I & 0 \\ 0 & 0 \\ 0 & I \\ 0 & 0 \end{bmatrix}, \qquad \bar{\bar{u}}(t) = \col{\bar{\bar{u}}(0,t),\bar{\bar{u}}(1,t)}, \quad C_\chi = \col{C_0,C_1},
\end{equation}
with $\col{y_{m,1},y_{m,2}} = C_\chi\chi = \col{\varphi(0,t),\varphi(1,t)}$. This forms the basis for the design of the \emph{disturbance observer}
\begin{subequations}\label{obsv}
	\begin{align}
		\hat{\varphi}_{tt}(\theta_1,t) ={}& \hat{\varphi}_{\theta_1\theta_1}(\theta_1,t) + A(\theta_1)\hat{\varphi}_{t}(\theta_1,t) + F(\theta_1)\hat{\varphi}(\theta_1,t) + \OL{G}(\theta_1)P_dC_d\hat{\chi}(t) \nonumber\\
		& + L_1(\theta_1)\big(\varphi_{\theta_1}(0,t) - \hat{\varphi}_{\theta_1}(0,t)\big) + L_2(\theta_1)\big(\varphi_{\theta_1 t}(0,t) - \hat{\varphi}_{\theta_1 t}(0,t)\big), && \theta_1 \in (0,1) \label{obsv_pde}\\
		\hat{\varphi}(j,t) ={}& C_j\chi(t), && j \in \{0,1\} \label{obsv_bc}\\
		\dot{\hat{\chi}}(t) ={}& A_\chi\hat{\chi}(t) + B_\chi\bar{\bar{u}}(t) + L_\chi C_\chi\big(\chi(t) - \hat{\chi}(t)\big) \label{obsv_ode}
	\end{align}
\end{subequations}
with the observer gains $L_1(\theta_1),\,L_2(\theta_1) \in \rset^{(M+1)\times(M+1)}$ and ICs $\hat{\varphi}(\cdot,0) = \hat{\varphi}_0$, $\hat{\chi}(0) = \hat{\chi}_0$.

In a first step, the finite-dimensional observer \eqref{obsv_ode} is designed, which requires that the pair $(C_\chi,A_\chi)$ (see \eqref{Achi}) is observable. This is satisfied for $\operatorname{rank}\col{\OL{G}_0 P_d,\OL{G}_1 P_d} = n_d$, which can be shown using Kalman's observability criterion. Consequently, the observer gain $L_\chi$ can be chosen such that $\TL{A}_\chi = A_\chi - L_\chi C_\chi$ is Hurwitz.

With this, the infinite-dimensional observer \eqref{obsv_pde}--\eqref{obsv_bc} can be determined. Introducing the estimation errors $\en(\theta_1,t) = \varphi(\theta_1,t) - \hat{\varphi}(\theta_1,t)$ and $e_\chi(t) = \chi(t) - \hat{\chi}(t)$ and subtracting \eqref{obsv} from \eqref{obsvPlant} yields the \emph{observer error dynamics}
\begin{subequations}\label{obsError}
	\begin{align}
		\en_{tt}(\theta_1,t) ={}& \en_{\theta_1\theta_1}(\theta_1,t) + A(\theta_1)\en_{t}(\theta_1,t) + F(\theta_1)\en(\theta_1,t) + \OL{G}(\theta_1)P_dC_de_\chi(t) \nonumber\\
		& - L_1(\theta_1)\en_{\theta_1}(0,t) - L_2(\theta_1)\en_{\theta_1 t}(0,t), && \theta_1 \in (0,1) \label{obsError_pde}\\
		\en(j,t) ={}& 0, && j \in \{0,1\}\label{obsError_bc}\\
		\dot{e}_\chi(t) ={}& \TL{A}_\chi e_\chi(t), \label{obsError_ode}
	\end{align}
\end{subequations}
where the boundary errors $\en(0,t) = \en(1,t) = 0$ vanish since the boundary positions $\col{y_{m,1},y_{m,2}} = \col{\varphi(0), \varphi(1)}$ are measured. In order to exponentially stabilize \eqref{obsError}, the invertible \emph{backstepping transformation}
\begin{equation}\label{backsteppingObsv}
	\en(\theta_1,t) = \TL{H}(\theta_1)\TL{\en}(\theta_1,t) - \int_0^{\theta_1}\!\! \TL{K}(\theta_1,\zeta_1)\TL{\en}(\zeta_1,t)\,\d\zeta_1 - \int_0^{\theta_1}\!\! \TL{S}(\theta_1,\zeta_1)\TL{\en}_t(\zeta_1,t)\,\d\zeta_1
\end{equation}
with the integral kernels $\TL{K}(\theta_1,\zeta_1),\,\TL{S}(\theta_1,\zeta_1) \in \rset^{(M+1)\times(M+1)}$ and the diagonal kernel $\TL{H}(\theta_1) = \diag{\TL{h}_0(\theta_1),\ldots,\TL{h}_M(\theta_1)}$ is utilized. It maps the \emph{observer error target system}
\begin{subequations}\label{targetObsv}
	\begin{align}
		\TL{\en}_{tt}(\theta_1,t) ={}& \TL{\en}_{\theta_1\theta_1}(\theta_1,t) - \lambda_o\TL{\en}_{t}(\theta_1,t) + \big(F(\theta_1) - \beta_o I\big)\TL{\en}(\theta_1,t) + \Psi(\theta_1)e_\chi(t), && \theta_1 \in (0,1) \label{targetObsvPDE}\\
		\TL{\en}(j,t) ={}& 0, && j \in \{0,1\} \label{targetObsvBC}\\
		\dot{e}_\chi(t) ={}& \TL{A}_\chi e_\chi(t) \label{targetObsvODE}
	\end{align}
\end{subequations}
into the observer error dynamics \eqref{obsError}. Therein, $\lambda_o > 0$ and $\beta_o > C_{\beta,o}$, for some $C_{\beta,o} > 0$, are freely assignable design parameters and the exponentially decaying error $e_\chi$ acts through $\Psi(\theta_1)$. The related kernel equations follow as in Section \ref{sec:tc_kernel} with the roles of \eqref{obsError} and \eqref{targetObsv} interchanged. Inserting \eqref{backsteppingObsv} into the PDE \eqref{obsError_pde}, differentiating twice with respect to $\theta_1$ and $t$, substituting the target dynamics \eqref{targetObsvPDE} for $\TL{\en}_{tt}$, integrating by parts and comparing coefficients yields the \emph{observer kernel equations}
\begin{subequations}\label{kernelObsv}
	\begin{align}
		\TL{K}_{\theta\theta}(\theta,\zeta) - \TL{K}_{\zeta\zeta}(\theta,\zeta) ={}& \TL{K}(\theta,\zeta)\big(F(\zeta) - \beta_o I\big) - F(\theta)\TL{K}(\theta,\zeta) \nonumber\\
		& - \big(A(\theta) + \lambda_o I\big)\TL{S}(\theta,\zeta)\big(F(\zeta) - \beta_o I\big) - \big(A(\theta) + \lambda_o I\big)\TL{S}_{\zeta\zeta}(\theta,\zeta) \label{kernelObsvK}\\
		\TL{S}_{\theta\theta}(\theta,\zeta) - \TL{S}_{\zeta\zeta}(\theta,\zeta) ={}& -\big(A(\theta) + \lambda_o I\big)\TL{K}(\theta,\zeta) + \TL{S}(\theta,\zeta)\big(F(\zeta) - \beta_o I\big) - F(\theta)\TL{S}(\theta,\zeta) \nonumber\\
		& + \lambda_o\big(A(\theta) + \lambda_o I\big)\TL{S}(\theta,\zeta) \label{kernelObsvS}\\
		2\tfrac{\d}{\d\theta}\TL{K}(\theta,\theta) ={}& F(\theta)\TL{H}(\theta) - \TL{H}(\theta)\big(F(\theta) - \beta_o I\big) + \TL{H}''(\theta) + \big(A(\theta) + \lambda_o I\big)\TL{S}_\zeta(\theta,\theta) \label{kernelObsvKtr}\\
		2\tfrac{\d}{\d\theta}\TL{S}(\theta,\theta) ={}& \big(A(\theta) + \lambda_o I\big)\TL{H}(\theta) \label{kernelObsvStr}\\
		2\TL{H}'(\theta) ={}& \big(A(\theta) + \lambda_o I\big)\TL{S}(\theta,\theta) \label{kernelObsvH}\\
		\TL{K}(1,\zeta) ={}& 0, \quad \TL{S}(1,\zeta) = 0, \quad \TL{H}(1) = I \label{kernelObsvBC}
	\end{align}
\end{subequations}
on the triangular domain $\Omega = \{(\theta,\zeta)\,|\,0 \leq \zeta \leq \theta \leq 1\}$, where $\theta_1 \to \theta,\zeta_1 \to \zeta $ for brevity. The observer gains are obtained from the boundary terms at $\zeta_1 = 0$ as
\begin{subequations}\label{gainsObsv}
	\begin{align}
		L_1(\theta_1) ={}& -\big[\TL{K}(\theta_1,0) - \big(A(\theta_1) + \lambda_o I\big)\TL{S}(\theta_1,0)\big]\TL{H}^{-1}(0) \label{gainsObsvL1}\\
		L_2(\theta_1) ={}& -\TL{S}(\theta_1,0)\TL{H}^{-1}(0), \label{gainsObsvL2}
	\end{align}
\end{subequations}
where the inverse $\TL{H}^{-1}(0)$ exists by the next theorem, which establishes the well-posedness of the observer kernel equations.

\begin{theorem}[Well-posedness of the observer kernel equations]\label{thm:kernelObsv}
	The observer kernel equations \eqref{kernelObsv} have a unique $C^2$-solution $\TL{H},\TL{K},\TL{S} \in \rset^{(M+1)\times(M+1)}$ on $\Omega$. Therein, $\TL{H}(\theta) = \diag{\TL{h}_0(\theta),\ldots,\TL{h}_M(\theta)}$ is explicitly given by
	\begin{equation}\label{HclosedObsv}
		\TL{h}_i(\theta) = \cosh\Phi_i^o(\theta), \qquad \Phi_i^o(\theta) = \tfrac{1}{2}\!\int_\theta^1\!\big(a_i(\tau) + \lambda_o\big)\,\d\tau, \qquad i = 0,\ldots,M,
	\end{equation}
	so that $\TL{H}(0) = \diag{\cosh\Phi_i^o(0)}$ is positive definite and hence invertible.
\end{theorem}

Since the observer kernel equations \eqref{kernelObsv} exhibit the same structure as the kernel equations \eqref{kernelEqns} of the state feedback design in Section \ref{sec:tc_kernel}, the proof of Theorem \ref{thm:kernelObsv} follows along the lines of the proof of Theorem \ref{thm:kernel} with obvious modifications and is therefore omitted. Furthermore, the matrix $\Psi(\theta_1) \in \rset^{(M+1)\times(4(M+1)+n_d)}$, introduced in the target system \eqref{targetObsv}, is the solution of the \emph{Volterra integral equation of the second kind}
\begin{equation}\label{PsiVolterra}
	\TL{H}(\theta_1)\Psi(\theta_1) - \int_0^{\theta_1}\!\!\big[\TL{K}(\theta_1,\zeta_1) - \big(A(\theta_1) + \lambda_o I\big)\TL{S}(\theta_1,\zeta_1)\big]\Psi(\zeta_1)\,\d\zeta_1 - \int_0^{\theta_1}\!\! \TL{S}(\theta_1,\zeta_1)\Psi(\zeta_1)\TL{A}_\chi\,\d\zeta_1 = \OL{G}(\theta_1)P_dC_d.
\end{equation}
Since the term $\OL{G}(\theta_1)P_dC_d$ and the kernels $\TL{K},\TL{S}$ are of class $C^2$, it can easily be shown that the method of successive approximations yields a unique solution $\Psi \in C^2([0,1])$ (see \cite[Ch.~3.2]{wazwaz2011linear}). 

The next theorem presents the stability result for the observer error system \eqref{obsError} with the observer gains $L_\chi$ and \eqref{gainsObsv}.

\begin{theorem}[Exponential convergence of the disturbance observer]\label{thm:obsvConv}
	Assume $\lambda_o > 0$ and
	\begin{equation}\label{C_beta_o}
		\beta_o > C_{\beta,o} = \lambda_{\max}(F_{\sup}^{\mathrm{sym}}) + \frac{\lambda_o}{2} + \frac{1+\lambda_o/2}{\lambda_o^2}\kappa^2,
	\end{equation}
	with $F_{\sup}^{\mathrm{sym}}$ and $\kappa$ as in \eqref{C_beta}, \eqref{def_kappa}, i.e., $C_{\beta,o}$ coincides with $C_\beta$ evaluated for $\lambda = \lambda_o$, and let $L_\chi$ be chosen such that $\TL{A}_\chi = A_\chi - L_\chi C_\chi$ is Hurwitz. Then, the observer error dynamics \eqref{obsError} with the gains \eqref{gainsObsv} and the state $\en_o = \col{\en, \en_t, e_\chi}$ in the state space $\mathbb{X}_o = (H^1(0,1))^{M+1} \times (L_2(0,1))^{M+1} \times \mathbb{R}^{4(M+1)+n_d}$ are \emph{exponentially stable} in the norm
	\begin{equation}\label{obsv_norm}
		\|\en_o(t)\|_o = \Big(\|\en_{\theta_1}(\cdot,t)\|_{L_2}^2 + \|\en_t(\cdot,t)\|_{L_2}^2 + \|e_\chi(t)\|^2\Big)^{1/2},
	\end{equation}
	i.e., there exist constants $M_o \geq 1$ and $\alpha_o > 0$ such that for all ICs satisfying the boundary conditions \eqref{obsError_bc}
	\begin{equation}\label{obsv_bound}
		\|\en_o(t)\|_o \leq M_o\,\e^{-\alpha_o t}\,\|\en_o(0)\|_o, \quad t \geq 0.
	\end{equation}
\end{theorem}

The proof of Theorem~\ref{thm:obsvConv} is given in Appendix~\ref{app:obsvConv}.

\subsection{Cooperative signal observer}\label{sec:signalObserver}
The feedforward controller \eqref{feedforward_controller} requires the signal model state $\omega(t) = \col{v_L(t),v_d(t)}$ of \eqref{signalModel} at every point $\theta \in [0,1]^2$ of the agent continuum. The controlled agents at the boundaries $\theta_1 \in \{0,1\}$ (see \eqref{pdeMAS_BC_theta1}) have direct access to $\omega(t)$, since the leader model state $v_L(t)$ is known to them and the disturbance model state $v_d(t)$ is provided by the disturbance observer of Section \ref{sec:disturbanceObserver} (see Theorem \ref{thm:obsvConv}). The in-domain agents $\theta \in (0,1)^2$, however, only exchange information with their neighbours. In order to make $\omega(t)$ available also to the latter, a \emph{cooperative signal observer} is introduced, which propagates $\omega(t)$ from the informed boundaries $\theta_1 \in \{0,1\}$ into the domain by a diffusive coupling between neighbouring agents. In the sequel, a vanishing disturbance observer error is assumed, i.e., the controlled agents know $\omega(t)$ exactly; the general case is treated in Section \ref{sec:outputFeedbackRegulator}.

To this end, consider the \emph{cooperative signal observer}
\begin{subequations}\label{coopSigObs}
	\begin{align}
		\hat{\omega}_t(\theta,t) &= S_{\omega}\hat{\omega}(\theta,t) + \mathcal{A}_s\hat{\omega}(\theta,t), &&\hspace{-2cm} (\theta,t) \in (0,1)^2 \times \rset^+ \label{coopSigObs_pde}\\
		\hat{\omega}(0,\theta_2,t) &= \hat{\omega}(1,\theta_2,t) = \omega(t), &&\hspace{-2cm} \theta_2 \in [0,1] \label{coopSigObs_bc1}\\
		\hat{\omega}_{\theta_2}(\theta_1,0,t) &= \hat{\omega}_{\theta_2}(\theta_1,1,t) = 0, &&\hspace{-2cm} \theta_1 \in [0,1] \label{coopSigObs_bc2}
	\end{align}
\end{subequations}
with the estimate $\hat{\omega}(\theta,t) \in \rset^{n_{\omega}}$, $n_{\omega} = n_L + n_d$, the IC $\hat{\omega}(\theta,0) = \hat{\omega}_0(\theta) \in \rset^{n_{\omega}}$ and the \emph{operator}
\begin{equation}\label{coupOperator}
	\mathcal{A}_s h = a_s \Delta h, \quad \Delta = \partial_{\theta_1}^2 + \partial_{\theta_2}^2,
\end{equation}
defined on the domain
\begin{equation}\label{opDomain}
	\mathcal{D}(\mathcal{A}_s) = \{h \in H^2((0,1)^2) \mid h(0,\theta_2) = h(1,\theta_2) = 0, \; h_{\theta_2}(\theta_1,0) = h_{\theta_2}(\theta_1,1) = 0\}
\end{equation}
in the state space $L_2((0,1)^2)$ with the usual $L_2$-norm. Therein, $a_s > 0$ is a constant diffusion coefficient. The diffusive coupling \eqref{coupOperator} realizes the information exchange between neighbouring agents similar to \eqref{diffusive_coupling}. The Dirichlet conditions \eqref{coopSigObs_bc1} express that the controlled agents at $\theta_1 \in \{0,1\}$ are informed. 
A spatial discretization of \eqref{coopSigObs} yields the local signal observers to be implemented on the agents (see Section \ref{sec:outputFeedbackRegulator}).

In order to analyse the convergence of the observer \eqref{coopSigObs}, introduce the \emph{observer error} $e_{\omega}(\theta,t) = \omega(t) - \hat{\omega}(\theta,t)$. As the signal model state $\omega(t)$ does not depend on $\theta$, it satisfies $\mathcal{A}_s \omega = a_s \Delta \omega = 0$ as well as the boundary conditions \eqref{coopSigObs_bc1}, \eqref{coopSigObs_bc2}. Hence, subtracting \eqref{coopSigObs_pde} from \eqref{signalModel} and using $\mathcal{A}_s\hat{\omega} = \mathcal{A}_s(\omega - e_{\omega}) = -\mathcal{A}_se_{\omega}$ leads to the \emph{error system}
\begin{subequations}\label{coopSigErr}
	\begin{align}
		e_{\omega,t}(\theta,t) &= S_{\omega}e_{\omega}(\theta,t) + \mathcal{A}_se_{\omega}(\theta,t), &&\hspace{-2cm} (\theta,t) \in (0,1)^2 \times \rset^+ \label{coopSigErr_pde}\\
		e_{\omega}(0,\theta_2,t) &= e_{\omega}(1,\theta_2,t) = 0 && \label{coopSigErr_bc1}\\
		(e_{\omega})_{\theta_2}(\theta_1,0,t) &= (e_{\omega})_{\theta_2}(\theta_1,1,t) = 0. && \label{coopSigErr_bc2}
	\end{align}
\end{subequations}
As the coefficient $a_s$ in \eqref{coupOperator} is constant, the spectrum of $\mathcal{A}_s$ can be computed explicitly, which is the content of the next lemma.

\begin{lemma}[Spectrum of the operator $\mathcal{A}_s$]\label{lem:coopSpectrum}
	The eigenvalues and corresponding eigenfunctions of the operator $\mathcal{A}_s$ in \eqref{coupOperator} with the domain \eqref{opDomain} are
	\begin{equation}\label{coopEigen}
		\lambda_{mn} = -a_s(m^2 + n^2)\pi^2, \qquad \phi_{mn}(\theta) = \gamma_n\sin(m\pi\theta_1)\cos(n\pi\theta_2),
	\end{equation}
	$m \geq 1$, $n \geq 0$, with the normalization constants $\gamma_0 = \sqrt{2}$ and $\gamma_n = 2$, $n \geq 1$. The eigenfunctions $\phi_{mn}$ form an orthonormal basis of $L_2((0,1)^2)$. In particular, all eigenvalues are real and the largest one is
	\begin{equation}\label{coopLargestEigen}
		\lambda_s = \max_{m \geq 1, n \geq 0}\lambda_{mn} = \lambda_{10} = -a_s\pi^2 < 0.
	\end{equation}
\end{lemma}
\begin{proof}
	The proof proceeds in three steps. First, the eigenvalue problem for $\mathcal{A}_s$ is decomposed into two one-dimensional eigenvalue problems by separating the variables. Then, solving the latter verifies \eqref{coopEigen} and \eqref{coopLargestEigen}. Finally, the eigenfunctions $\phi_{mn}$ are shown to form an orthonormal basis of $L_2((0,1)^2)$.

	\emph{Step 1 (separation of variables).} Inserting the ansatz $\phi(\theta) = \phi_1(\theta_1)\phi_2(\theta_2)$ into the eigenvalue problem $\mathcal{A}_s\phi = \lambda\phi$ decomposes the latter, in view of \eqref{coupOperator} and \eqref{opDomain}, into the two one-dimensional problems $a_s\phi_1'' = \lambda^{(1)}\phi_1$ with the Dirichlet conditions $\phi_1(0) = \phi_1(1) = 0$ and $a_s\phi_2'' = \lambda^{(2)}\phi_2$ with the Neumann conditions $\phi_2'(0) = \phi_2'(1) = 0$, in which $\lambda = \lambda^{(1)} + \lambda^{(2)}$.

	\emph{Step 2 (solution of the one-dimensional eigenvalue problems).} Both eigenvalue problems are regular Sturm--Liouville problems. Hence, their normalized eigenfunctions $\phi_1(\theta_1) = \sqrt{2}\sin(m\pi\theta_1)$ with the eigenvalues $\lambda^{(1)}_m = -a_sm^2\pi^2$, $m \geq 1$, as well as $\phi_2(\theta_2) = 1$ for $n = 0$ and $\phi_2(\theta_2) = \sqrt{2}\cos(n\pi\theta_2)$, $n \geq 1$, with the eigenvalues $\lambda^{(2)}_n = -a_sn^2\pi^2$ form orthonormal bases of $L_2(0,1)$ (see \cite{delattre_sturm-liouville_nodate}). In view of $\gamma_0 = \sqrt{2}$ and $\gamma_n = 2$, $n \geq 1$, resulting from the normalization, the products $\phi_1\phi_2$ coincide with the eigenfunctions $\phi_{mn}$ and the sums $\lambda^{(1)}_m + \lambda^{(2)}_n$ with the eigenvalues $\lambda_{mn}$, which verifies \eqref{coopEigen}. Since $\lambda_{mn}$ is strictly decreasing in $m$ and $n$, the largest eigenvalue is $\lambda_{10}$, which shows \eqref{coopLargestEigen}.

	\emph{Step 3 (orthonormal basis property).} The products of the elements of two orthonormal bases of $L_2(0,1)$ form an
	orthonormal basis of $L_2((0,1)^2)$ (see \cite[Thm.~3.8]{weidmann_linear_2013}). Consequently, the eigenfunctions $\phi_{mn}$ in \eqref{coopEigen} constitute an orthonormal basis of $L_2((0,1)^2)$.
\end{proof}

The largest eigenvalue \eqref{coopLargestEigen} is negative for any $a_s > 0$.
Furthermore, the operator $\mathcal{A}_s$ is self-adjoint with compact resolvent and the spectrum is bounded by $\lambda_s = -a_s\pi^2 < 0$ (see \cite[Sec.~3]{meurer_flatness-based_2011} for the same class of operators), so that it generates an analytic $C_0$-semigroup (see \cite[Ch.~II, Cor.~4.7]{engel_one-parameter_2008}), for which the growth bound coincides with its spectral bound (see \cite[Cor.~IV.3.12]{engel_one-parameter_2008}), i.e., the \emph{spectrum determined growth assumption} is satisfied.
Hence, the stability of the semigroup generated by $\mathcal{A}_s$ can be assessed by the eigenvalue criteria. In the observer error dynamics \eqref{coopSigErr}, the marginally stable signal model dynamics $S_{\omega}$ merely shift the eigenvalues \eqref{coopEigen} along the imaginary axis. Consequently, the operator $\mathcal{A}_s$ (see \eqref{coupOperator}) with the degree of freedom $a_s$ renders the observer error dynamics \eqref{coopSigErr} exponentially stable with an arbitrarily assignable stability margin for any $S_{\omega}$. This is made precise by the next theorem, which verifies the exponential convergence of the observer by a modal analysis based on Lemma \ref{lem:coopSpectrum}.

\begin{theorem}[Cooperative signal observer]\label{thm:coopConv}
	For any $a_s > 0$, the observer error system \eqref{coopSigErr} is exponentially stable in the $L_2$-norm with the stability margin $\alpha_s = -\lambda_s = a_s\pi^2$, i.e.,
	\begin{equation}\label{coopDecay}
		\|e_{\omega}(t)\|_{L_2} \leq M_{\omega}\e^{-\alpha_{\omega} t}\|e_{\omega}(0)\|_{L_2}, \quad t \geq 0,
	\end{equation}
	holds for every $\alpha_{\omega} < \alpha_s$ and some $M_{\omega} \geq 1$. 
\end{theorem}

The proof of Theorem~\ref{thm:coopConv} is given in Appendix~\ref{app:coopConv}.

\begin{rem}\label{rem:coopNoRestriction}
	The negativity $\lambda_s < 0$ required for the convergence of the signal observer is ensured by \eqref{coopLargestEigen} for any choice of the parameter $a_s > 0$. This is a consequence of informing the two opposite boundary agents $\theta_1 \in \{0,1\}$ and, in contrast to the finite-dimensional setting, imposes no restriction on the design. Moreover, the stability margin $\alpha_s$ can be assigned to any desired value by the diffusion coefficient $a_s$, which determines the convergence rate of the signal observer independently of the number of agents.
\end{rem}

\section{Networked output feedback controller}\label{sec:outputFeedbackRegulator}

In this section, the feedforward controller \eqref{feedforward_controller} and the state feedback controller \eqref{Uzero}, \eqref{feedback} are combined with the disturbance observer \eqref{obsv} and the cooperative signal observer \eqref{coopSigObs} into a \emph{networked output feedback controller} in the continuum formulation, and the exponential stability of the resulting closed-loop system is verified. Subsequently, a spatial discretization of the continuum controller yields the finite-dimensional networked controller for the MAS \eqref{MASODE}, which imposes the communication topology $\mathcal{G}$ a posteriori.

\subsection{Infinite-dimensional output feedback controller}\label{sec:ofb}

\begin{figure}[t]
	\centering
	\includegraphics[width=0.9\textwidth]{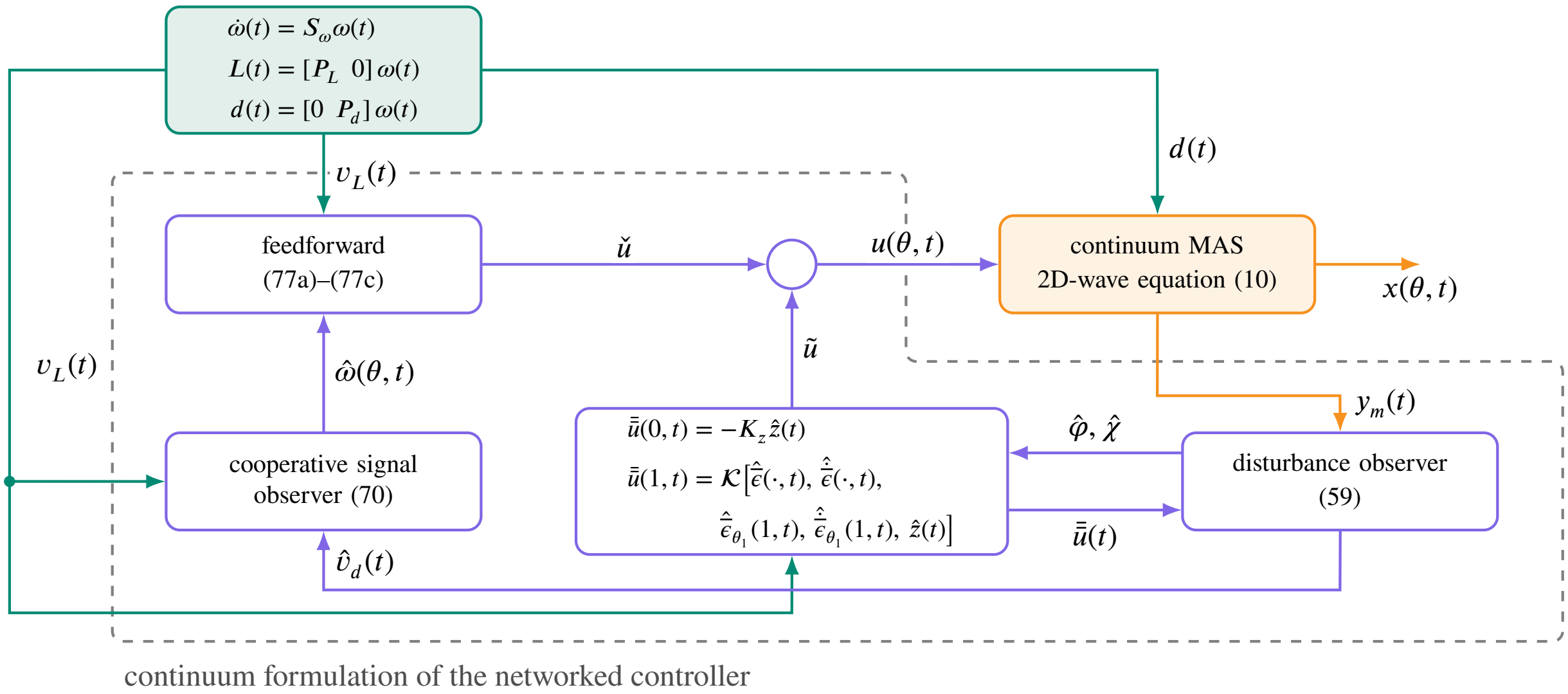}
	\caption{Structure of the continuum formulation of the networked multi-agent system with networked output feedback controller.}
	\label{fig:closed_loop}
\end{figure}

The networked output feedback controller is obtained by replacing the states appearing in \eqref{feedforward_controller}, \eqref{Uzero} and \eqref{feedback} with the estimates provided by the observers of Section \ref{sec:observer}. This results in the \emph{observer-based control laws}
\begin{subequations}\label{ofbController}
	\begin{align}
		\check{u}(\theta,t) ={}& M_\Omega(\theta)\hat{\omega}(\theta,t), && \theta \in (0,1)^2 \label{ofb_dom}\\
		\check{u}(\theta,t) ={}& M_\Gamma(\theta)\hat{\omega}(\theta,t), && \theta \in (0,1)\times\{0,1\} \label{ofb_bnd}\\
		B(\theta)u(\theta,t) ={}& \Sigma_b(\theta)v_L(t) - G(\theta)P_dC_d\hat{\chi}(t) + B(\theta)\TL{u}(\theta,t), && \theta \in \{0,1\}\times[0,1] \label{ofb_ode}\\
		\bar{\bar{u}}(0,t) ={}& -K_z\hat{z}(t) \label{ofb_u0}\\
		\bar{\bar{u}}(1,t) ={}& \mathcal{K}\big[\hat{\OL{\epsilon}}(\cdot,t),\,\hat{\OL{\epsilon}}_t(\cdot,t),\,\hat{\OL{\epsilon}}_{\theta_1}(1,t),\,\hat{\OL{\epsilon}}_{\theta_1 t}(1,t),\,\hat{z}(t)\big] \label{ofb_u1}
	\end{align}
\end{subequations}
with
\begin{subequations}\label{Mdefs}
	\begin{align}
		M_\Omega(\theta) ={}& \big[\,\Pi(\theta)P_LS_L^2 - \Delta\Pi(\theta)P_L - C\Pi_{\theta_1}(\theta)P_L - C\Pi_{\theta_2}(\theta)P_L - A(\theta)\Pi(\theta)P_LS_L - F(\theta)\Pi(\theta)P_L \;\; \; -G(\theta)P_d\,\big]  \label{MOmega}\\
		M_\Gamma(\theta) ={}& \big[\,\Pi(\theta)P_LS_L^2 - \Pi_{\theta_1\theta_1}(\theta)P_L - C\Pi_{\theta_1}(\theta)P_L - A(\theta)\Pi(\theta)P_LS_L - F(\theta)\Pi(\theta)P_L \;\; \; -G(\theta)P_d\,\big] \label{MGamma}\\
		\Sigma_b(\theta) ={}& \Pi(\theta)P_LS_L^2 - A(\theta)\Pi(\theta)P_LS_L - F(\theta)\Pi(\theta)P_L, \label{Sigmab}
	\end{align}
\end{subequations}
where $M_\Omega, M_\Gamma \in \rset^{3\times n_\omega}$ and $\Sigma_b(\theta) \in \rset^{3\times n_L}$ were derived in Section \ref{sec:feedforward} and $\mathcal{K}$ is defined in \eqref{feedback}. Note that the leader state $v_L$ is known to the controlled agents in \eqref{ofb_ode}. The input $\TL{u}$ in \eqref{ofb_ode} follows from \eqref{ofb_u0}, \eqref{ofb_u1} by inverting the transformations from Section \ref{sec:tc_normalform}. The structure of the resulting closed-loop system is depicted in Fig.~\ref{fig:closed_loop}.

In the closed loop, the disturbance model state $v_d$ required in the Dirichlet BCs \eqref{coopSigObs_bc1} of the cooperative signal observer is not available to the controlled agents (see \eqref{ofb_ode}). Hence, these BCs are realized with the estimate $\hat{v}_d = C_d\hat{\chi}$ provided by the disturbance observer \eqref{obsv}, i.e., $\hat{\omega}(j,\theta_2,t) = \col{v_L(t),\hat{v}_d(t)}$, $j \in \{0,1\}$. In view of $\omega = \col{v_L,v_d}$ and $v_d - \hat{v}_d = C_de_\chi$, the signal observer error $e_\omega = \omega - \hat{\omega}$ then satisfies $e_\omega(j,\theta_2,t) = E_dC_de_\chi(t)$ with $E_d = \col{0,I_{n_d}} \in \rset^{n_\omega \times n_d}$ at the informed boundaries, so that the error dynamics \eqref{coopSigErr} take the form
\begin{subequations}\label{coopSigErr_pert}
	\begin{align}
		e_{\omega,t}(\theta,t) &= S_{\omega}e_{\omega}(\theta,t) + \mathcal{A}_se_{\omega}(\theta,t), &&\hspace{-2cm} (\theta,t) \in (0,1)^2 \times \rset^+ \label{coopSigErr_pert_pde}\\
		e_{\omega}(0,\theta_2,t) &= e_{\omega}(1,\theta_2,t) = E_dC_de_\chi(t) && \label{coopSigErr_pert_bc1}\\
		e_{\omega, \theta_2}(\theta_1,0,t) &= e_{\omega,\theta_2}(\theta_1,1,t) = 0. && \label{coopSigErr_pert_bc2}
	\end{align}
\end{subequations}
In contrast to Section \ref{sec:signalObserver}, the signal observer error is thus driven by the disturbance observer error $e_\chi$ through the BCs \eqref{coopSigErr_pert_bc1}. The next theorem shows that the networked output feedback controller \eqref{ofbController} with the observers from Section \ref{sec:observer} solves the containment control problem \eqref{containmentControlProblemPDE}. 

\begin{theorem}[Exponential convergence of the closed-loop system]\label{thm:ofb_stability}
	Let the state feedback controller \eqref{Uzero}, \eqref{feedback}, the disturbance observer \eqref{obsv} and the cooperative signal observer \eqref{coopSigObs} be designed according to Theorems \ref{thm:stability}, \ref{thm:obsvConv} and \ref{thm:coopConv}. Consider the closed-loop system resulting from applying the observer-based control laws \eqref{ofbController} to the continuum MAS \eqref{pdeMAS}, in which the signal observer error is governed by \eqref{coopSigErr_pert}. Let the ICs of the tracking error be as in Theorem \ref{thm:stability}, the ICs of the disturbance observer error be as in Theorem \ref{thm:obsvConv} and let the ICs of the cooperative signal observer satisfy $e_\omega(\cdot,0) \in \mathcal{D}(\mathcal{A}_s)$ (see \eqref{opDomain} for the definition of $\mathcal{D}(\mathcal{A}_s)$). Then, the closed-loop state $x_{\mathrm{oc}} = \col{\epsilon_{\text{cl}},\en_o,e_\omega}$ composed of the tracking error state $\epsilon_{\text{cl}}$ of Theorem \ref{thm:stability}, the disturbance observer error state $\en_o$ of Theorem \ref{thm:obsvConv} and the signal observer error $e_\omega$ of Theorem \ref{thm:coopConv} converges exponentially to zero in the norm $\|x_{\mathrm{oc}}\|_{\mathrm{oc}} = \big(\|\epsilon_{\text{cl}}\|_{\text{cl}}^2 + \|\en_o\|_o^2 + \|e_\omega\|_{L_2}^2\big)^{1/2}$ (see \eqref{cl_norm} and \eqref{obsv_norm} for the definitions of the norms $\|\cdot\|_{\text{cl}}$, $\|\cdot\|_o$), i.e., for any
	\begin{equation}\label{alpha_cl}
		\alpha_{\mathrm{oc}} < \min(\alpha_{\text{cl}},\,\alpha_o,\,\alpha_s)
	\end{equation}
	there exists an $M_{\mathrm{oc}} \geq 1$ depending on the ICs such that
	\begin{equation}\label{ofb_bound}
		\|x_{\mathrm{oc}}(t)\|_{\mathrm{oc}} \leq M_{\mathrm{oc}}\,\e^{-\alpha_{\mathrm{oc}}t}, \quad t \geq 0,
	\end{equation}
	in which $\alpha_{\text{cl}}$, $\alpha_o$ and $\alpha_s = a_s\pi^2$ are the decay rates of Theorems \ref{thm:stability}, \ref{thm:obsvConv} and \ref{thm:coopConv}.
\end{theorem}

The proof of Theorem~\ref{thm:ofb_stability} is given in Appendix~\ref{app:ofb_stability}.

\begin{figure}[t]
	\centering
	\includegraphics[width=0.75\textwidth]{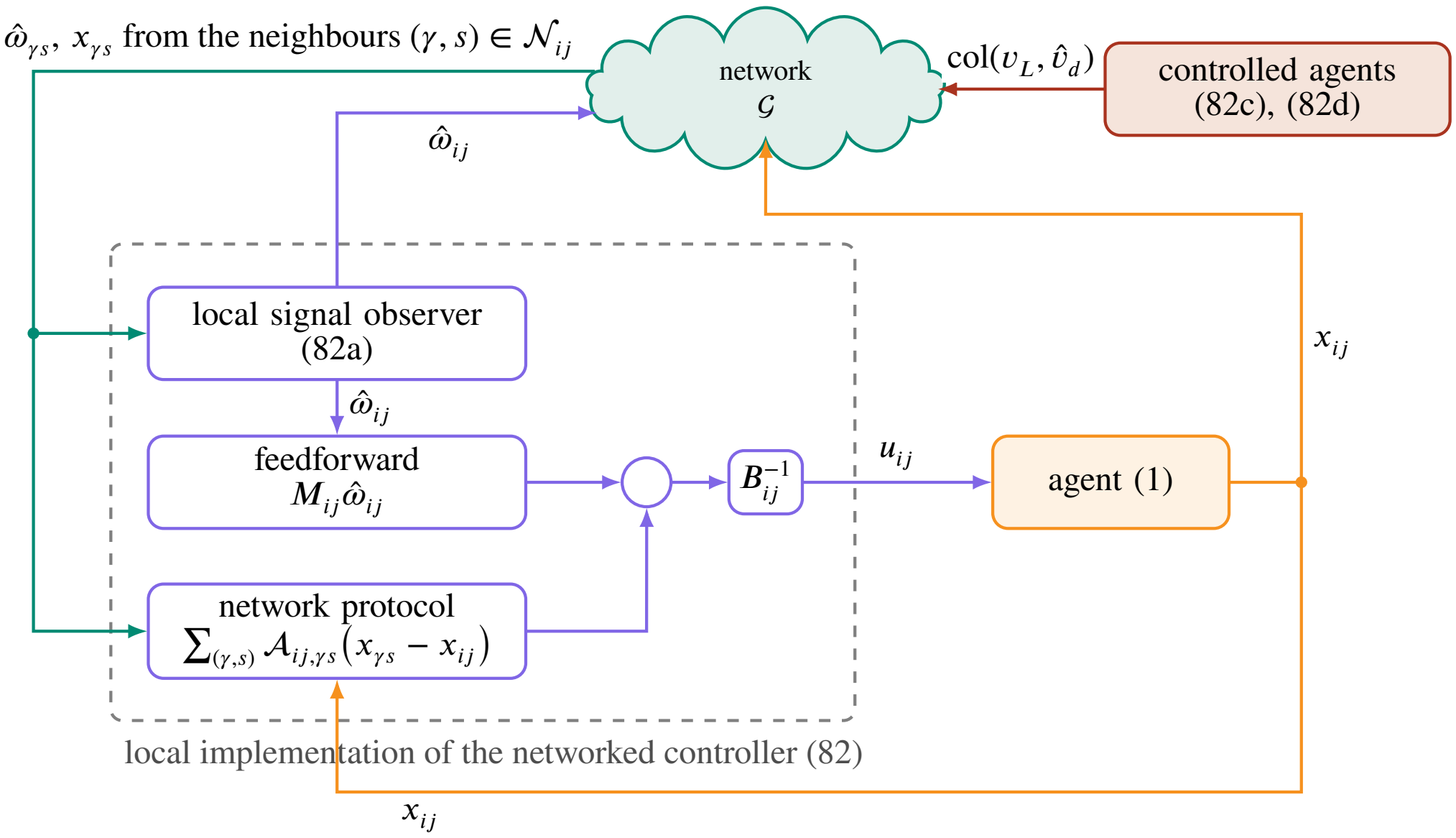}
	\caption{Structure of the finite-dimensional networked controller \eqref{endlichDimNWRegler} for an in-domain agent \eqref{MASODE}.}
	\label{fig:networked_controller_agent}
\end{figure}

\subsection{Finite-dimensional networked output feedback controller}\label{sec:discretization}

The networked output feedback controller \eqref{ofbController} is formulated on the continuum $[0,1]^2$ and is thus independent of the number of agents. In order to implement it on the MAS \eqref{MASODE}, a spatial discretization on the agent grid $\theta^{ij} = (\theta_1^i,\theta_2^j)$, $\theta_1^i = \tfrac{i}{N}$, $\theta_2^j = \tfrac{j}{M}$, $i = 0,\ldots,N$, $j = 0,\ldots,M$, is performed, in which the shorthand notation $x_{ij}(t) = x(\theta^{ij},t)$, $\hat{\omega}_{ij}(t) = \hat{\omega}(\theta^{ij},t)$ etc.\ is used in the sequel. This leads to the \emph{finite-dimensional networked controller}
\begin{subequations}\label{endlichDimNWRegler}
	\begin{align}
		\dot{\hat{\omega}}_{ij} ={}& S_\omega\hat{\omega}_{ij} + a_s\!\!\sum_{(\gamma,\varsigma) \in \mathcal{N}_{ij}}\!\! b_{ij,\gamma\varsigma}\big(\hat{\omega}_{\gamma\varsigma} - \hat{\omega}_{ij}\big), \hspace{2cm} &&i ={} 1,\ldots,N{-}1, \; j = 0,\ldots,M \label{NWRegler_sigobs}\\
		u_{ij} ={}& B_{ij}^{-1}\Big(\!\!\sum_{(\gamma,\varsigma) \in \mathcal{N}_{ij}}\!\! \mathcal{A}_{ij,\gamma\varsigma}\big(x_{\gamma\varsigma} - x_{ij}\big) + M_{ij}\hat{\omega}_{ij}\Big),  &&i ={} 1,\ldots,N{-}1, \; j = 0,\ldots,M \label{NWRegler_indomain}\\
		u_{0j} ={}& B_{0j}^{-1}\big(\Sigma_b(\theta^{0j})v_L - G_{0j}P_d\hat{v}_d\big) + \TL{u}_{0j}\big(y_{m,1},v_L,\hat{\chi}\big), &&j ={} 0,\ldots,M \label{NWRegler_bc0}\\
		u_{Nj} ={}& B_{Nj}^{-1}\big(\Sigma_b(\theta^{Nj})v_L - G_{Nj}P_d\hat{v}_d\big) + \TL{u}_{Nj}\big(\hat{x},\hat{x}_t,v_L,\hat{\chi}\big), &&j ={} 0,\ldots,M \label{NWRegler_bc1}
	\end{align}
\end{subequations}
for the MAS \eqref{MASODE}, in which $\mathcal{N}_{ij}$ denotes the set of neighbours of the agent $ij$. The elements of \eqref{endlichDimNWRegler} are introduced in the following. The \emph{network protocol} \eqref{NWRegler_indomain} of the in-domain agents results from approximating the spatial derivatives in the diffusive coupling \eqref{diffusive_coupling} using a suitable discretization scheme (e.g., an FDM) on the agent grid, which leads to the \emph{edge weight matrices} $\mathcal{A}_{ij,\gamma\varsigma} \in \rset^{3\times3}$. The inverse $B_{ij}^{-1}$ exists by assumption (see Section \ref{sec:problem2}). Evaluating the feedforward \eqref{ofb_dom}, \eqref{ofb_bnd} at the grid points yields $\check{u}_{ij}(t) = M_{ij}\hat{\omega}_{ij}(t)$ with $M_{ij}$ resulting from the discretization of \eqref{MOmega} and \eqref{MGamma}, which is computed offline. Consequently, each agent stores only its own sample of the B\'ezier surface parameterization, i.e., the basic shape of the formation, whereas the actual position of the containment volume is communicated online through $\hat{\omega}_{ij}$. The latter is provided by the \emph{local signal observers} \eqref{NWRegler_sigobs} resulting from a discretization of the cooperative signal observer \eqref{coopSigObs}, in which the weights $b_{ij,\gamma\varsigma} > 0$ are determined by the utilized FDM. The estimates of the controlled agents are set to $\hat{\omega}_{0j} = \hat{\omega}_{Nj} = \col{v_L,\hat{v}_d}$, i.e., they communicate their exactly known leader state and their disturbance estimate to the adjacent in-domain agents. Hence, each agent updates its estimate solely by exchanging estimates with its neighbours. The \emph{controlled agents} at $i \in \{0,N\}$ evaluate \eqref{ofb_ode}--\eqref{ofb_u1} at the grid points, which yields \eqref{NWRegler_bc0}, \eqref{NWRegler_bc1}. The distributed integrals in \eqref{ofb_u1} are discretized by, e.g., the trapezoidal rule and the boundary derivatives $\hat{\OL{\epsilon}}_{\theta_1}(1,t)$, $\hat{\OL{\epsilon}}_{\theta_1 t}(1,t)$ are approximated as well. Consequently, the in-domain agents \eqref{NWRegler_indomain} require neither absolute position measurements nor knowledge of the leader and disturbance states, whereas the controlled agents \eqref{NWRegler_bc0}, \eqref{NWRegler_bc1} implement the disturbance observer \eqref{obsv} based on the measurements \eqref{obsvOutput} and have exact knowledge of $v_L$. The accuracy with which the networked controller \eqref{endlichDimNWRegler} approximates the continuum controller \eqref{ofbController} is determined by the consistency order of the utilized approximations and the given number of agents. In contrast, the grid underlying the disturbance observer and thus also that of the approximation of the feedback \eqref{ofb_u1} may be refined independently of the number of agents, since the observer is implemented on the controlled agents only. The resulting local implementation of the networked controller \eqref{endlichDimNWRegler} on an in-domain agent is illustrated in Fig.~\ref{fig:networked_controller_agent}.

\begin{rem}[Scalability]\label{rem:scalability}
	It is interesting to note that the main advantage of the continuum formulation is the scalable design of the disturbance observer of Section \ref{sec:disturbanceObserver}: it makes all agent positions and velocities available to the controlled agents. A finite-dimensional design would require solving a stabilization problem of dimension growing with the number of agents, i.e., it would not be scalable.
\end{rem}

\section{Examples}\label{sec:example}

The results of the paper are validated in two steps. First, a numerical example for a heterogeneous MAS with partly unstable agents demonstrates the networked output feedback controller resulting from the continuum design. Second, the applicability of the approach is verified experimentally on a drone swarm test rig, in which selected agents of the MAS are tracked by quadcopters.

\subsection{Numerical example}\label{sec:simstudy}

\subsubsection{Multi-agent system}\label{sec:simSetup}
Consider the heterogeneous MAS \eqref{MASODE} with $N = 19$ and $M = 4$, i.e., $20 \cdot 5 = 100$ agents. The agent dynamics are specified by $A_{ij} = a_{ij}I_3$, $F_{ij} = f_{ij}I_3$ with
\begin{equation}\label{exampleHeterogeneity}
	(a_{ij}, f_{ij}) = \begin{cases}
		(1, 1), & i \leq 8\\
		(-0.15, -0.25), & i = 9\\
		(-0.3, -0.5), & i \geq 10,
	\end{cases}
\end{equation}
$j = 0,\ldots,4$, the input matrix $B_{ij} = I_3$ and the disturbance input vector $G_{ij} = \col{0.5, 2, 1.25}$. Hence, for $i \leq 8$, the MAS consists of unstable agents, whereas the remaining agents are stable. 

\begin{figure}[t]
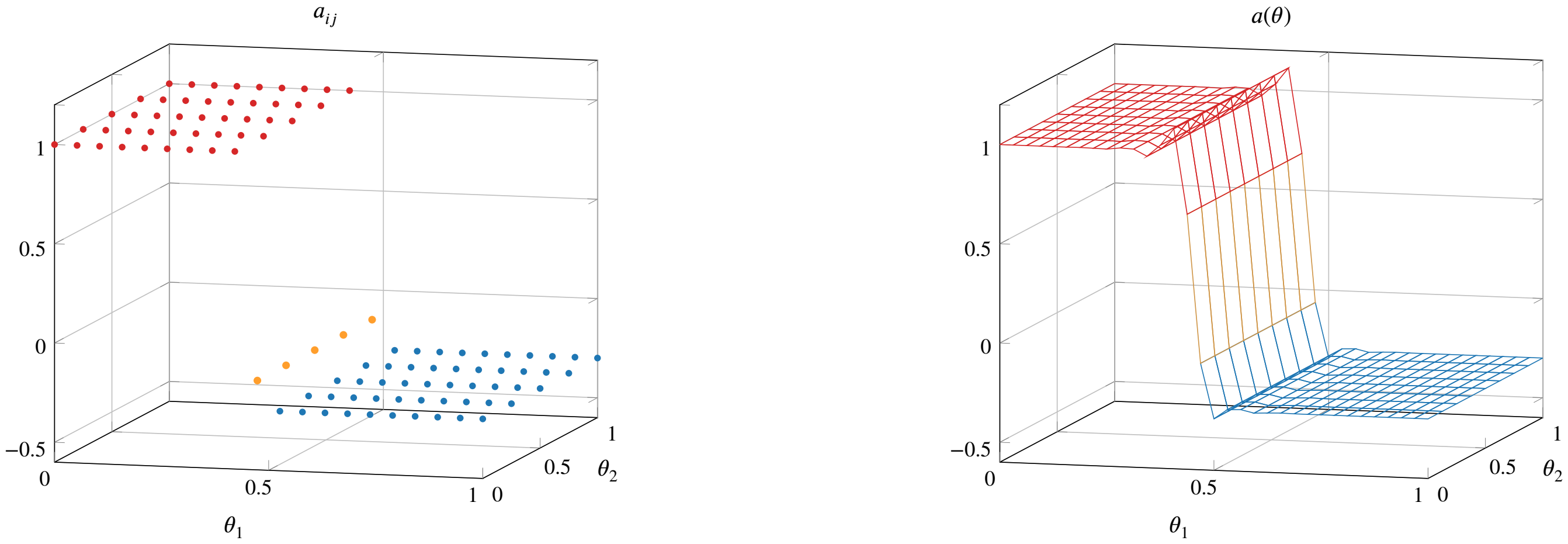

	\centering
	\includegraphics[width=0.4\textwidth]{img/a_discrete.tikz}\hfill
	\includegraphics[width=0.4\textwidth]{img/a_spline.tikz}
	\caption{Illustration of the heterogeneous damping parameter of the MAS. Left: per-agent values $a_{ij}$ from \eqref{exampleHeterogeneity} on the agent grid with the unstable agents (\textcolor{agentUnst}{$\bullet$}, $a_{ij} = 1$) and the stable agents (\textcolor{agentTrans}{$\bullet$}, $a_{ij} = -0.15$) and (\textcolor{agentStab}{$\bullet$}, $a_{ij} = -0.3$). Right: bicubic B-spline interpolant $a(\theta)$, which provides the $C^2([0,1]^2)$-regularity required by the backstepping design, coloured with the same scheme.}
	\label{fig:interpolation}
\end{figure} 

In order to obtain the continuum model \eqref{continuum_MAS}, the agent parameters \eqref{exampleHeterogeneity} have to be interpolated with the $C^2([0,1]^2)$-regularity required by the backstepping design (see Section \ref{sec:problem2}). To this end, the parameters $A(\theta)$ and $F(\theta)$ are represented using bicubic B-spline interpolants with natural boundary conditions, which attain the agent parameters $a_{ij}$, $f_{ij}$ exactly at the grid nodes, lead to minimal oscillations of the interpolant and introduce no additional curvature at the boundary of $[0,1]^2$ (see \cite{de_boor_bicubic_1962} and \cite[Ch.~15 \& 16]{farin_curves_2002} for the construction details). The constant parameters $B(\theta) \equiv I_3$ and $G(\theta) \equiv \col{0.5, 2, 1.25}$ trivially exhibit the required regularity. Fig.~\ref{fig:interpolation} depicts the discrete parameter \eqref{exampleHeterogeneity} together with the resulting interpolant $a(\theta)$, in which the mild overshoot next to the transition is characteristic of interpolation with $C^2$-regularity. The diffusive coupling \eqref{diffusive_coupling} is specified by $C = 2I_3$. All agents are subject to the constant disturbance $d(t) \in \rset$, which is described by the disturbance model \eqref{disturbanceModel} with $S_d = 0$ and $P_d = 1$. The containment volume is spanned by $l = 8$ leaders, which are initially located at the corners of the unit cube, i.e., $L_1(0) = \col{0,0,0}$, $L_2(0) = \col{1,0,0}$, $L_3(0) = \col{1,1,0}$, $L_4(0) = \col{0,1,0}$ and $L_{k+4}(0) = L_k(0) + \col{0,0,1}$, $k = 1,\ldots,4$. Each leader encircles the $x_3$-axis with the angular velocity $\omega = 0.25$, which is described by the leader model \eqref{leaderModelAggregated} with
\begin{equation}\label{exampleLeaderModel}
	S_L = \diag{S_1,\ldots,S_8} \in \rset^{24 \times 24}, \qquad S_k = \begin{bmatrix} 0 & \omega & 0\\ -\omega & 0 & 0\\ 0 & 0 & 0 \end{bmatrix}, \quad k = 1,\ldots,8, \qquad P_L = \begin{bmatrix} 1 & & 0\\ & \ddots & \\ 0 & & 1 \end{bmatrix} \in \rset^{24 \times 24}
\end{equation}
so that the containment volume performs a rotation about the vertical axis, whilst maintaining its shape.

\subsubsection{Feedforward and tracking controller}\label{sec:simTC}
The feedforward controller \eqref{feedforward_controller} realizes the B\'ezier surface \eqref{bezier_surface} of degree $n = m = 2$, which is parameterized by $9$ control points $B_{pq} = \alpha_{pq}\t \otimes I_3$ with
\begin{equation}\label{exampleAlpha}
	\renewcommand{\arraystretch}{1.25}
	\begin{bmatrix}
		\alpha_{00}^\top \\ \alpha_{01}^\top \\ \alpha_{02}^\top \\ \alpha_{10}^\top \\ \alpha_{11}^\top \\ \alpha_{12}^\top \\ \alpha_{20}^\top \\ \alpha_{21}^\top \\ \alpha_{22}^\top
	\end{bmatrix} = 
	{\setlength{\arraycolsep}{8pt}\begin{bmatrix}
			0 & 0 & 0.15 & 0 & 0.85 & 0 & 0 & 0\\
			0.02 & 0.08 & 0.08 & 0.02 & 0.08 & 0.32 & 0.32 & 0.08\\
			0 & 0.15 & 0 & 0 & 0 & 0 & 0 & 0.85\\
			0.08 & 0.32 & 0.08 & 0.02 & 0.08 & 0.32 & 0.08 & 0.02\\
			0.05 & 0.2 & 0.2 & 0.05 & 0.05 & 0.2 & 0.2 & 0.05\\
			0.02 & 0.08 & 0.32 & 0.08 & 0.02 & 0.08 & 0.32 & 0.08\\
			0.85 & 0 & 0 & 0 & 0 & 0 & 0.15 & 0\\
			0.08 & 0.32 & 0.32 & 0.08 & 0.02 & 0.08 & 0.08 & 0.02\\
			0 & 0 & 0 & 0.85 & 0 & 0.15 & 0 & 0
	\end{bmatrix}}
\end{equation}
satisfying $\alpha_{pq,k} \geq 0$ and $\sum_{k=1}^8\alpha_{pq,k} = 1$ (see \eqref{bezier_weights}). This results in a B\'ezier surface strictly inside the containment volume (see Lemma \ref{lem:containment}). Application of the feedforward \eqref{feedforward_controller} leads to the tracking error system \eqref{error_system}, which has to be stabilized. Since the parameters in \eqref{exampleHeterogeneity} coincide for all three components, a single scalar design suffices for $k = 1,2,3$ (see Section \ref{sec:tc_normalform}). The semidiscretization of the tracking error system \eqref{scalar_error} in $\theta_2$ with $M = 4$ leads to the coupled $5 \times 5$ 1D-wave equation \eqref{coupled1D}, so that the resulting kernels $H, K, S$, required to realize the backstepping-based feedback law \eqref{feedback}, are $5 \times 5$-matrices. The design parameters of the target system \eqref{targetSystem} are set to $\lambda = 4$, $a_1 = 9$, $b_1 = 20.25$ and $\beta = 18$, which satisfies the bound \eqref{C_beta}, since $\lambda_{\max}(F_{\sup}^{\mathrm{sym}}) = 2.95$ and $\kappa = 8.14$ result in $C_\beta = 17.37$. Therein, $\kappa$ is dominated by the semidiscretization, which contributes the off-diagonal entries $h = M^2$ in \eqref{F_explicit} and thus $\kappa \approx M^2/2$, so that the resolution in $\theta_2$ determines the admissible $\beta$. The boundary dynamics at $\theta_1 = 0$ are stabilized by the state feedback \eqref{Uzero}, in which $K_z$ places the $10$ eigenvalues of $\OL{A}_z$ uniformly distributed in the interval $[-8,-7]$. The kernel equations \eqref{kernelEqns} are solved by the method of successive approximations applied to the resulting Volterra integral equations \eqref{volterra} on a grid with $400$ points per direction, which converges after $25$ iterations using a tolerance of $10^{-6}$.

\begin{figure}[p]
	\centering
	\begin{tabular}{ccc}
		\includegraphics[width=0.31\textwidth]{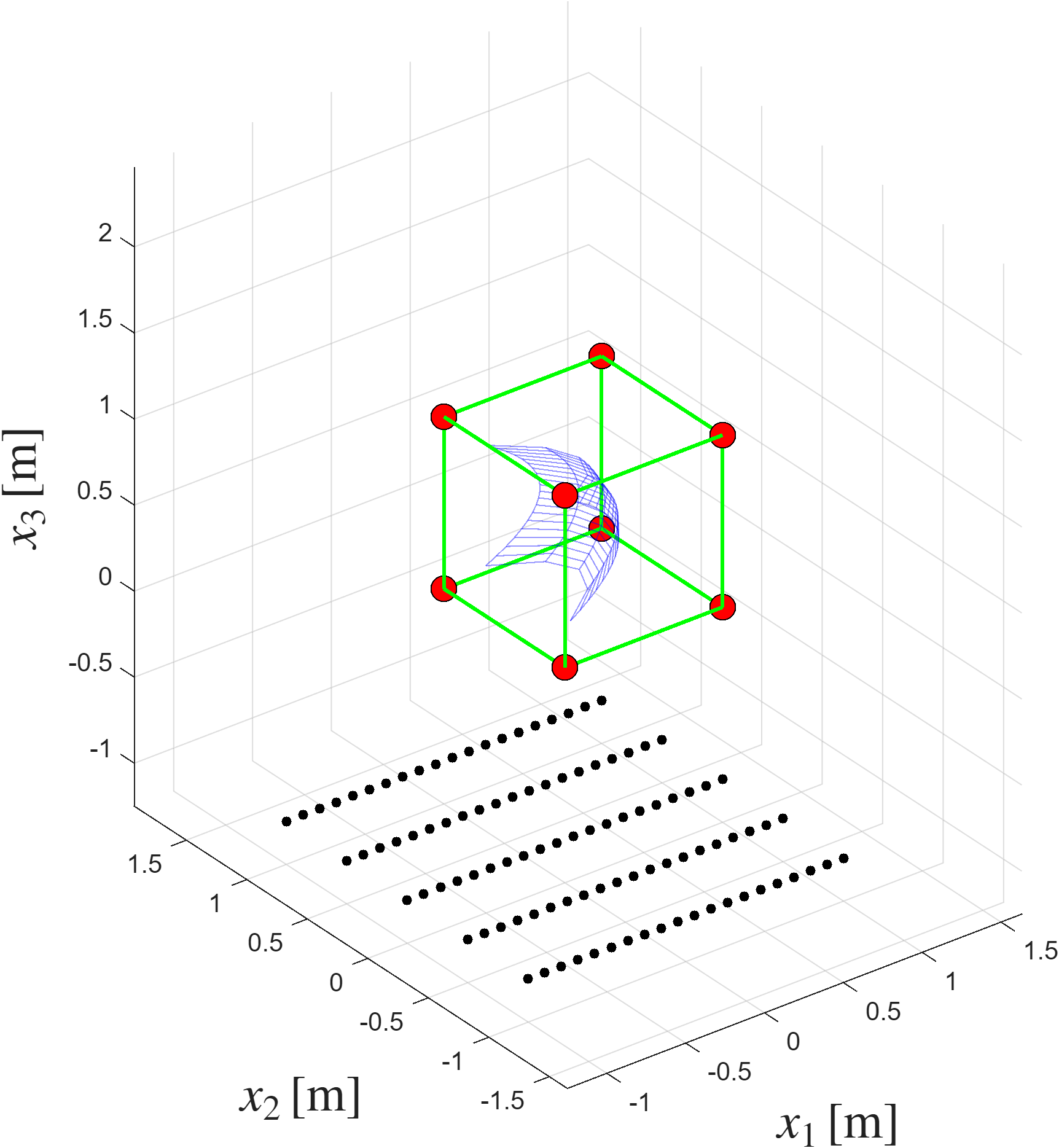} &
		\includegraphics[width=0.31\textwidth]{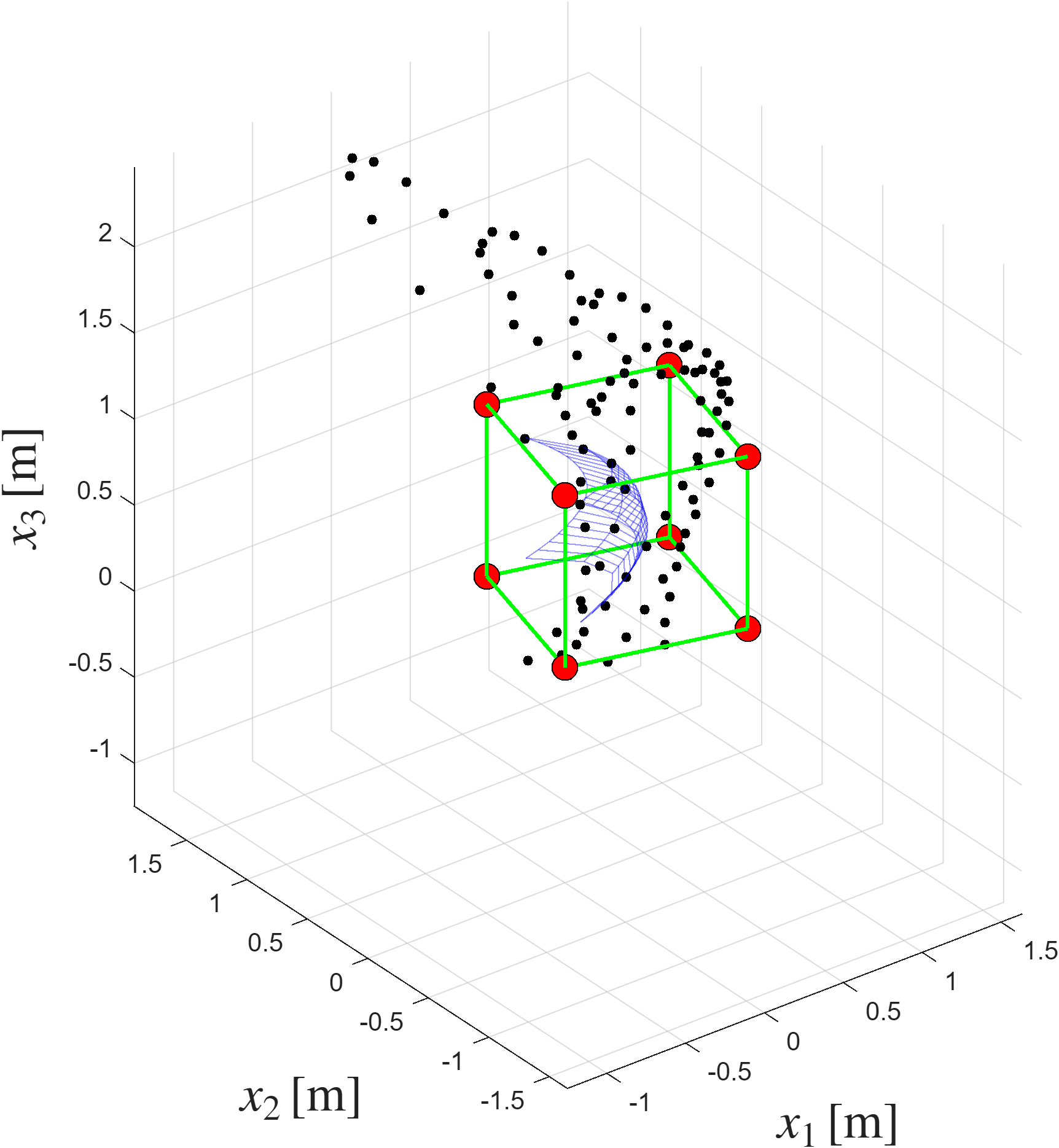} &
		\includegraphics[width=0.31\textwidth]{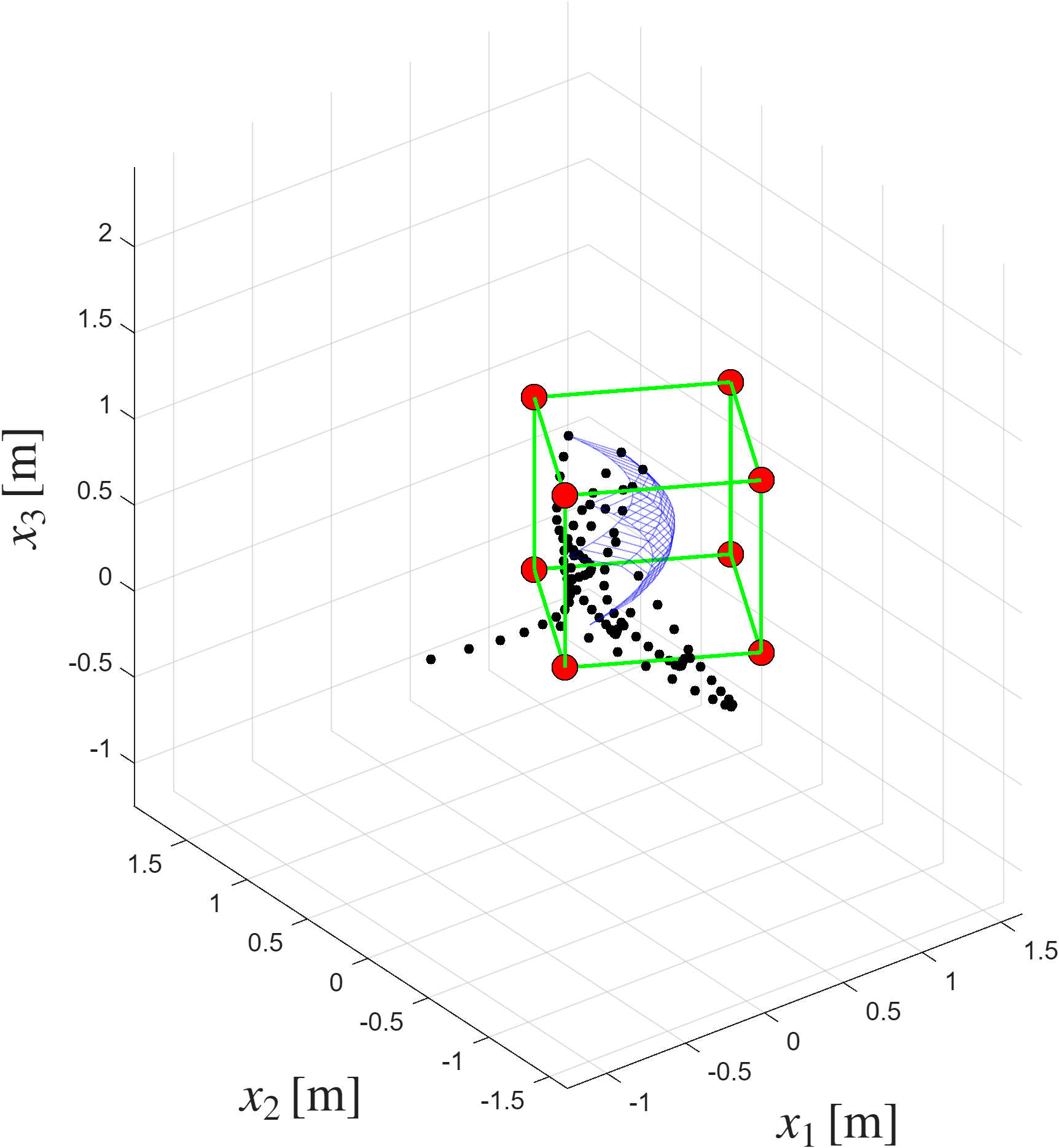}\\
		$t = 0\,$s & $t = 1\,$s & $t = 2\,$s\\
		\includegraphics[width=0.31\textwidth]{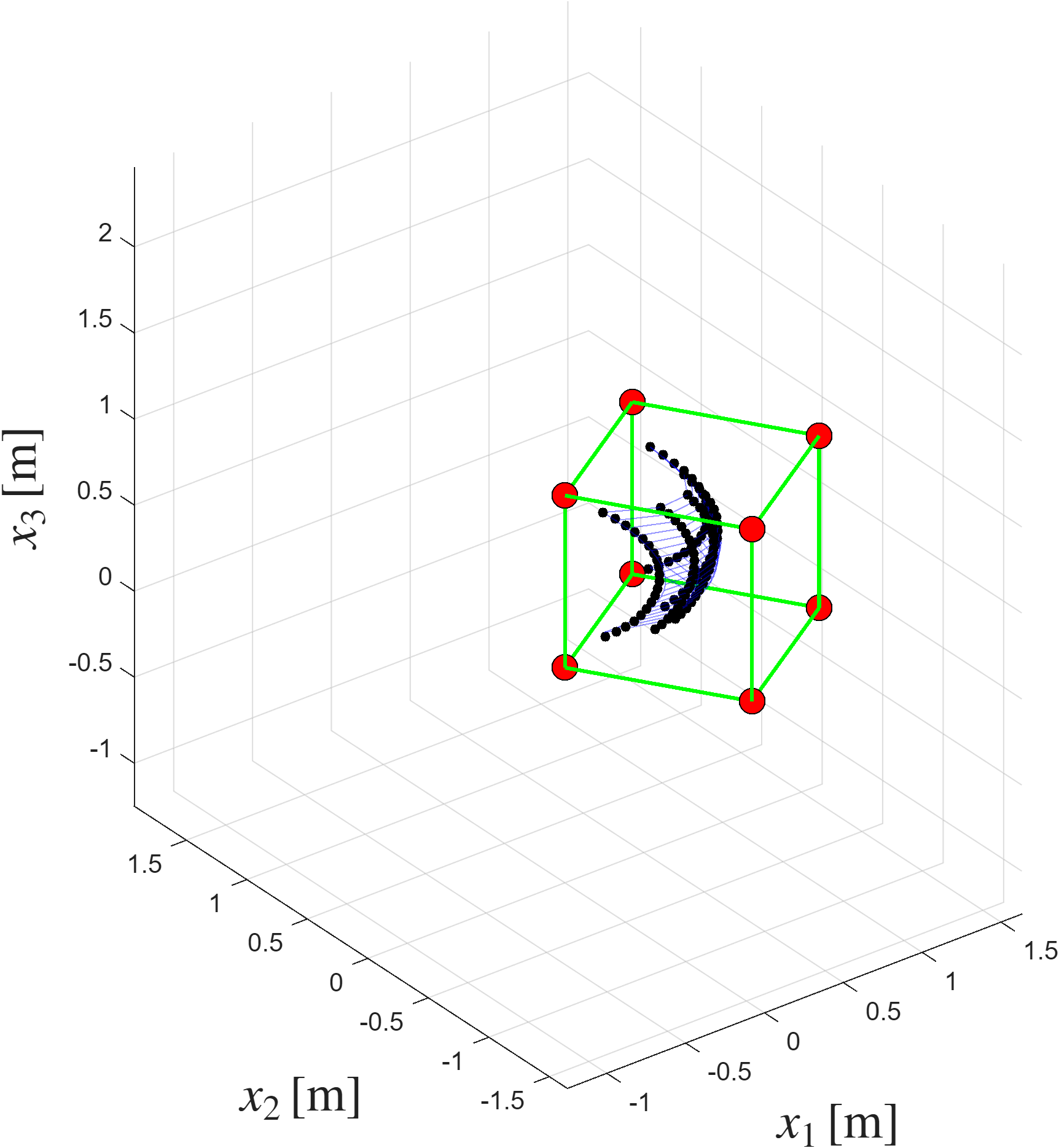} &
		\includegraphics[width=0.31\textwidth]{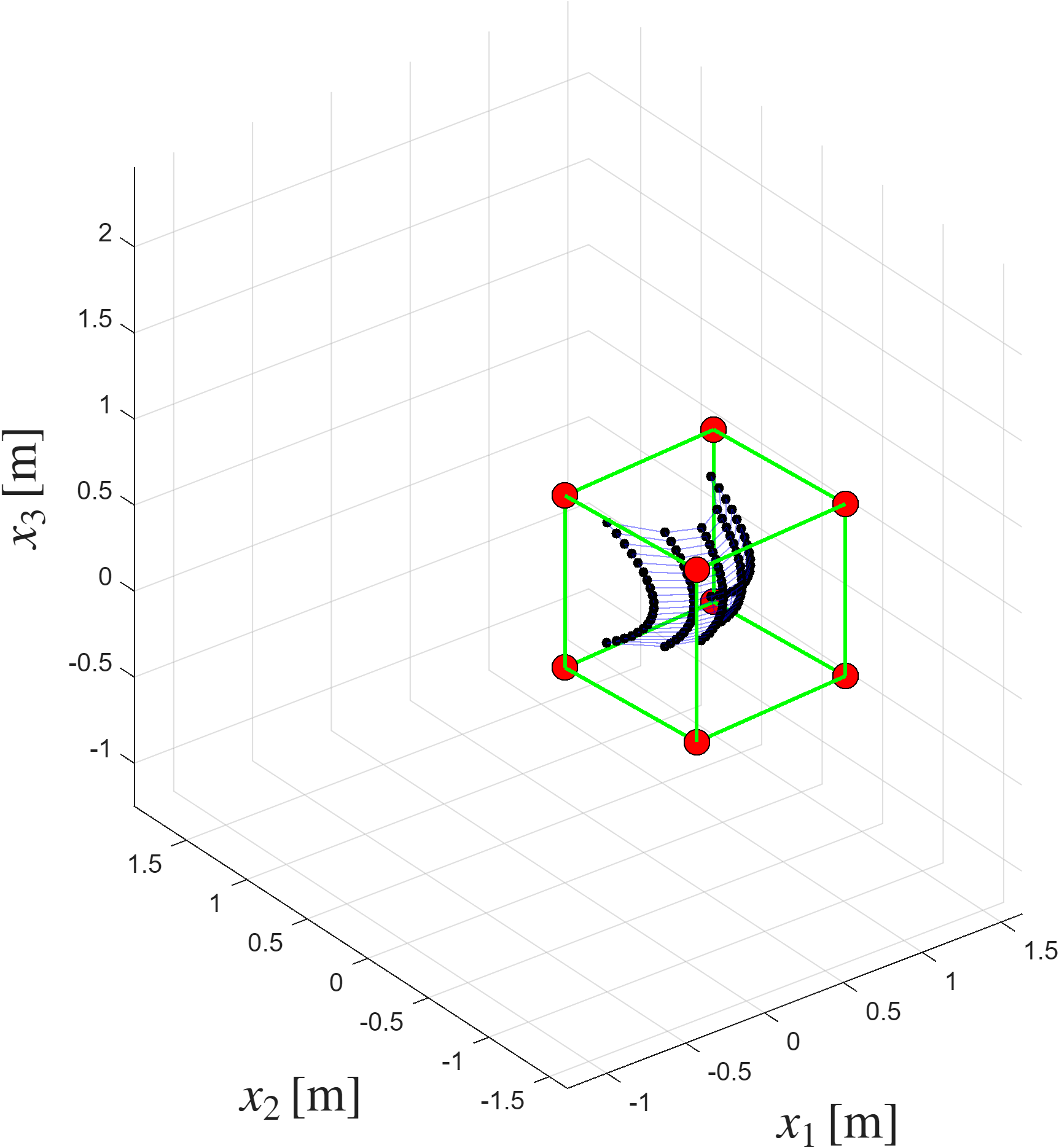} &
		\includegraphics[width=0.31\textwidth]{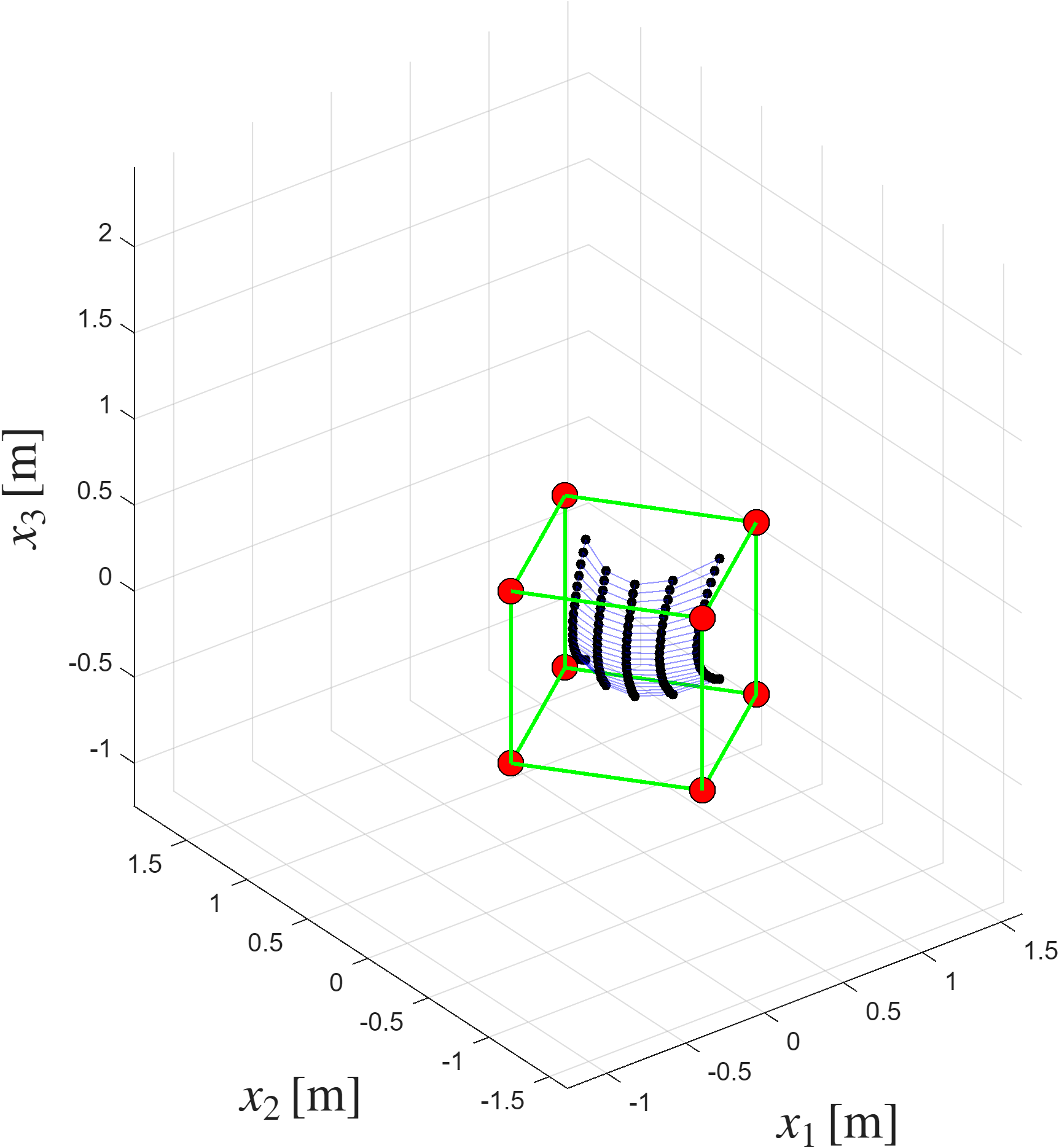}\\
		$t = 4\,$s & $t = 6\,$s & $t = 10\,$s
	\end{tabular}
	\caption{Simulation of the heterogeneous MAS with $100$ agents (\legenddot{black}) in six snapshots. The dynamic leaders (\legenddot{snapLeader}) span the containment volume (\legendline{snapVolume}), in which the B\'ezier surface \eqref{bezier_surface} (\legendmesh) specifies the desired formation. Starting outside of the containment volume, the agents converge onto the rotating formation despite the constant disturbance and the partly unstable agent dynamics \eqref{exampleHeterogeneity}.}
	\label{fig:snapshots}
	\vspace{6mm}
	
	\begin{minipage}[t]{0.31\textwidth}
		\centering
		\includegraphics[width=\linewidth]{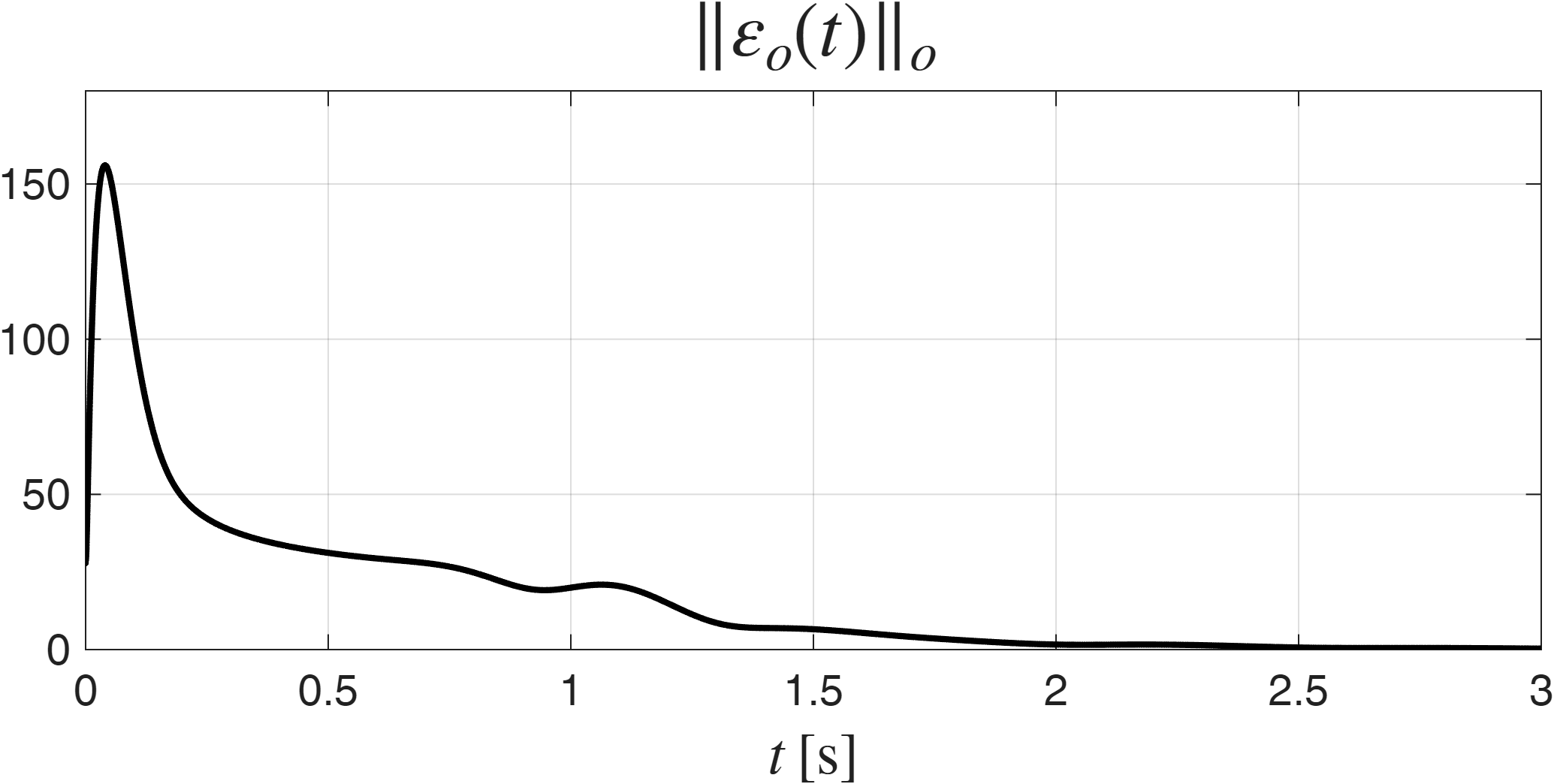}
		\caption{Norm \eqref{obsv_norm} of the error of the disturbance observer \eqref{obsv} for the simulation in Fig.~\ref{fig:snapshots}.}
		\label{fig:observerError}
	\end{minipage}\hfill
	\begin{minipage}[t]{0.31\textwidth}
		\centering
		\includegraphics[width=\linewidth]{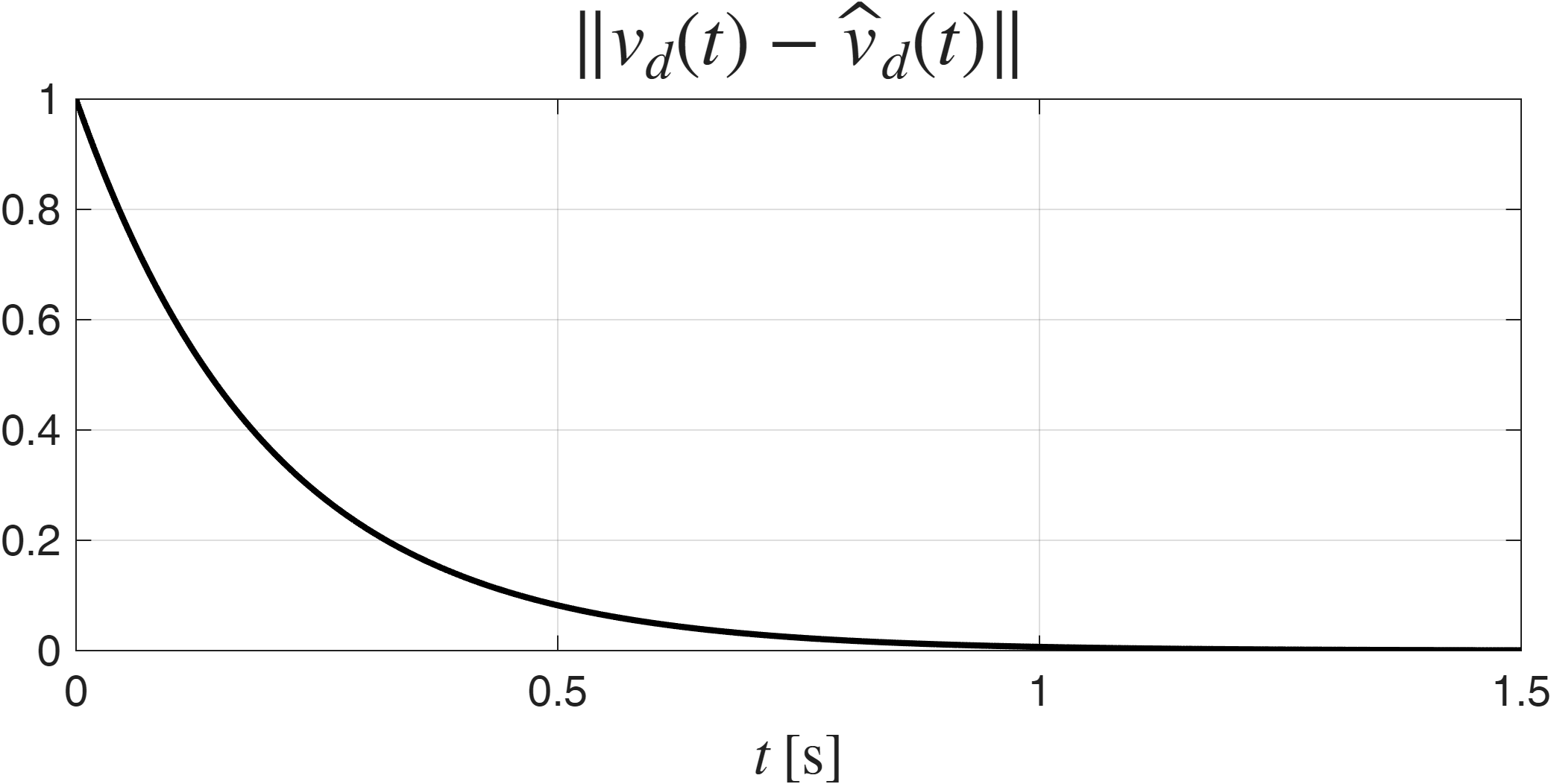}
		\caption{Euclidean norm of the estimation error $v_d - \hat{v}_d$ of the disturbance model state.}
		\label{fig:disturbanceError}
	\end{minipage}\hfill
	\begin{minipage}[t]{0.31\textwidth}
		\centering
		\includegraphics[width=\linewidth]{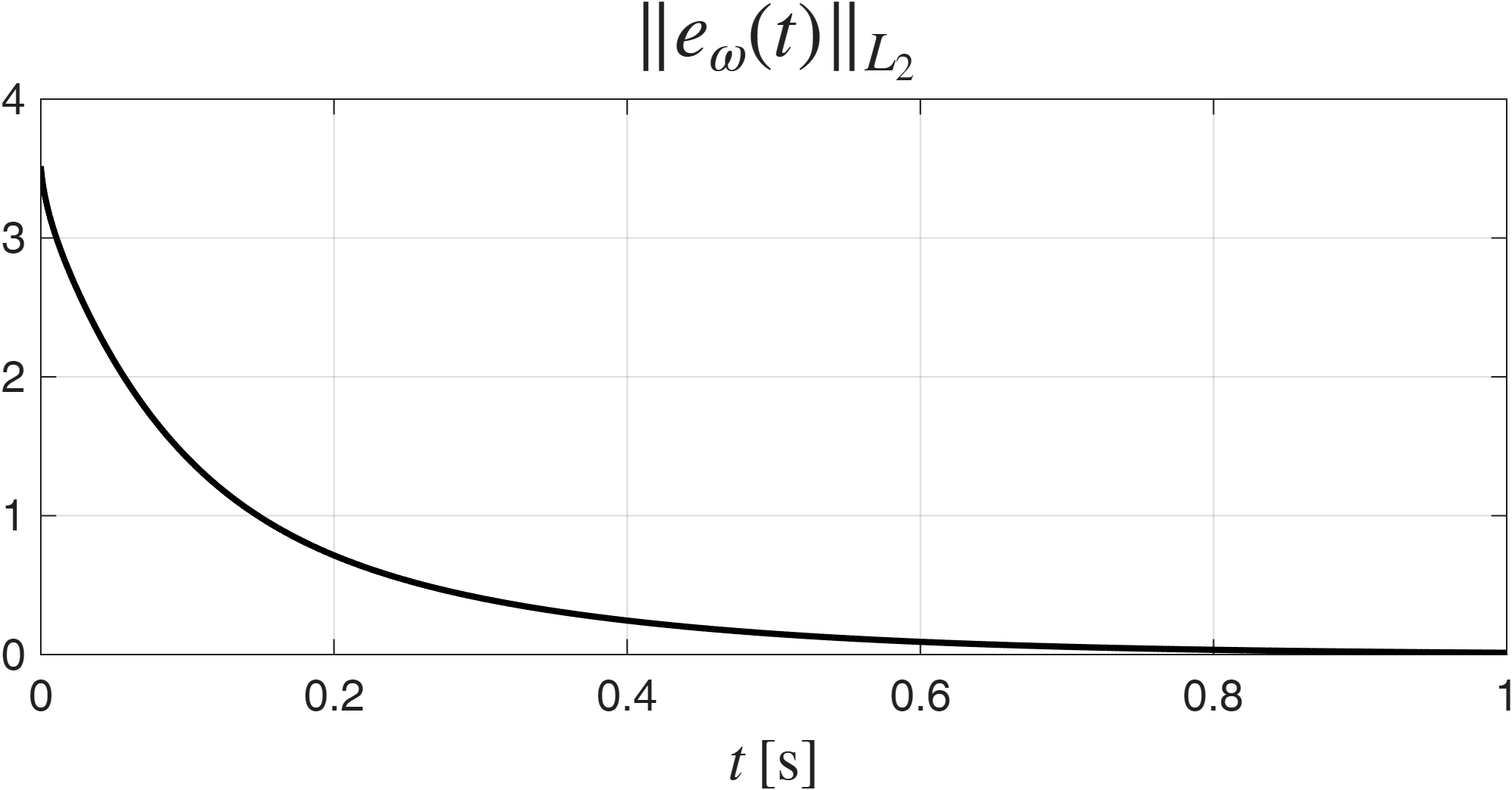}
		\caption{Norm $\|e_{\omega}(t)\|_{L_2}$ from \eqref{coopDecay} of the estimation error of the cooperative signal observer \eqref{coopSigObs}.}
		\label{fig:coopError}
	\end{minipage}
\end{figure}

\subsubsection{Observer design}\label{sec:simObsv}
The disturbance observer \eqref{obsv} is designed with the target system parameters $\lambda_o = 6$ and $\beta_o = 20$, which satisfy the bound \eqref{C_beta_o} in view of $C_{\beta,o} = 13.31$. The observer kernel equations \eqref{kernelObsv} are solved by the same successive approximation as in the state feedback design, which converges after $35$ iterations. The gain $L_\chi$ is determined such that $\TL{A}_\chi$ is Hurwitz, in which the eigenvalue $-5$ is assigned to the estimation error dynamics of the disturbance model state $v_d$. The observer is initialized with vanishing ICs, i.e., $\hat{\varphi}(\cdot,0) = 0$ and $\hat{\chi}(0) = 0$.

The cooperative signal observer \eqref{coopSigObs} is constructed using the diffusion coefficient $a_s = 1$, which by Theorem \ref{thm:coopConv} ensures the stability margin $\alpha_s = a_s\pi^2 \approx 9.9$. Its spatial discretization with the centred three-point stencil yields the local signal observers implemented on the in-domain agents, which exchange their estimates $\hat{\omega}_{ij}(t)$ with their four nearest neighbours in the grid-like topology $\mathcal{G}$. At the informed boundaries $\theta_1 \in \{0,1\}$ the Dirichlet conditions \eqref{coopSigObs_bc1} are realized with the exactly known leader state $v_L(t)$ and the disturbance estimate $\hat{v}_d(t)$ provided by the disturbance observer. The feedforward controller \eqref{feedforward_controller} of the in-domain agents is evaluated with the local estimates $\hat{\omega}_{ij}(t)$, so that the resulting networked controller is fully distributed. All local signal observers are initialized with $\hat{\omega}_{ij}(0) = 0$, $i \in \{0,\ldots,19\}$, $j \in \{0,\ldots,4\}$.

\subsubsection{Networked controller}\label{sec:simNetworked}
The finite-dimensional networked controller results from approximating the spatial derivatives in the continuum controller by a central FDM. In contrast to the three-point stencil shown in Fig.~\ref{fig:continuum_transition}, a five-point stencil is utilized, which increases the consistency order of the approximation at the expense of a slightly larger communication radius, i.e., each in-domain agent exchanges relative information with its two nearest neighbours per grid direction. The resulting closed loop, consisting of the $100$ agents, the signal model, the disturbance observer and the $90$ local signal observers of the in-domain agents, comprises $3476$ states.

\subsubsection{Simulation results}\label{sec:simResults}
For the simulation, the agents start at rest on a grid in the plane $\{(x_1,x_2,-1) \,|\, x_1,x_2 \in [-1,1]\}$ below the containment volume, i.e., all agents are initially located outside of the latter. The disturbance model state is initialized with $v_d(0) = 1$ and the leaders start at the corners of the unit cube (see Section \ref{sec:simSetup}). The stiff solver \texttt{ode15s} with the relative tolerance $10^{-8}$ is used for the time integration. Fig.~\ref{fig:snapshots} depicts the simulation of the MAS in six snapshots. Starting from the grid configuration, the agents approach the containment volume, in which the transient overshoot is visible in the second and third snapshot. Subsequently, the tracking controller and the disturbance observer take effect, so that the agents converge into the containment volume and deploy on the specified B\'ezier surface, which itself rotates with the containment volume. In the fifth snapshot, all agents have reached their prescribed position on the formation and remain there for the rest of the simulation, which solves the containment control problem \eqref{containmentControlProblemODE}.

The convergence is quantified by the norm \eqref{cl_norm} of the closed-loop tracking error state, evaluated for the semidiscretized error $\epsilon(\theta_1,t)$ (see \eqref{coupled1D}) of each component $k = 1,2,3$ and aggregated into $(\sum_{k=1}^{3}\|\epsilon_{\mathrm{cl}}^{k}(t)\|_{\mathrm{cl}}^{2})^{1/2}$. After the transient phase caused by the ICs outside of the containment volume, the norm decays exponentially and reaches $9.1 \cdot 10^{-9}$ at the end of the simulation. Fig.~\ref{fig:observerError} displays the norm \eqref{obsv_norm} of the disturbance observer error converging exponentially to $3.0 \cdot 10^{-9}$. The estimation error of the disturbance model state contained in \eqref{obsv_norm} is depicted separately in Fig.~\ref{fig:disturbanceError}. The estimate $\hat{v}_d(t)$ converges within about $1.5$ seconds, which enables the exact rejection of the disturbance by the feedforward controller \eqref{feedforward_controller}. Likewise, Fig.~\ref{fig:coopError} shows the norm $\|e_{\omega}(t)\|_{L_2}$ of the cooperative signal observer error, which decays exponentially in accordance with \eqref{coopDecay}, so that the local signal-model estimates $\hat{\omega}_{ij}(t)$ converge within about one second, i.e., $\max_{ij}\|\omega(t) - \hat{\omega}_{ij}(t)\| \leq 2 \cdot 10^{-2}$ for $t \geq 1\,$s.

\subsection{Experimental validation using a quadcopter swarm test rig}\label{sec:experiment}
In the following, the applicability of the proposed containment control concept is verified experimentally by applying the networked controller to a MAS of quadcopters to guarantee their containment. 

\subsubsection{Quadcopter model and local nonlinear tracking control}\label{sec:quadTracking}

\begin{figure}[t]
	\centering
	\includegraphics{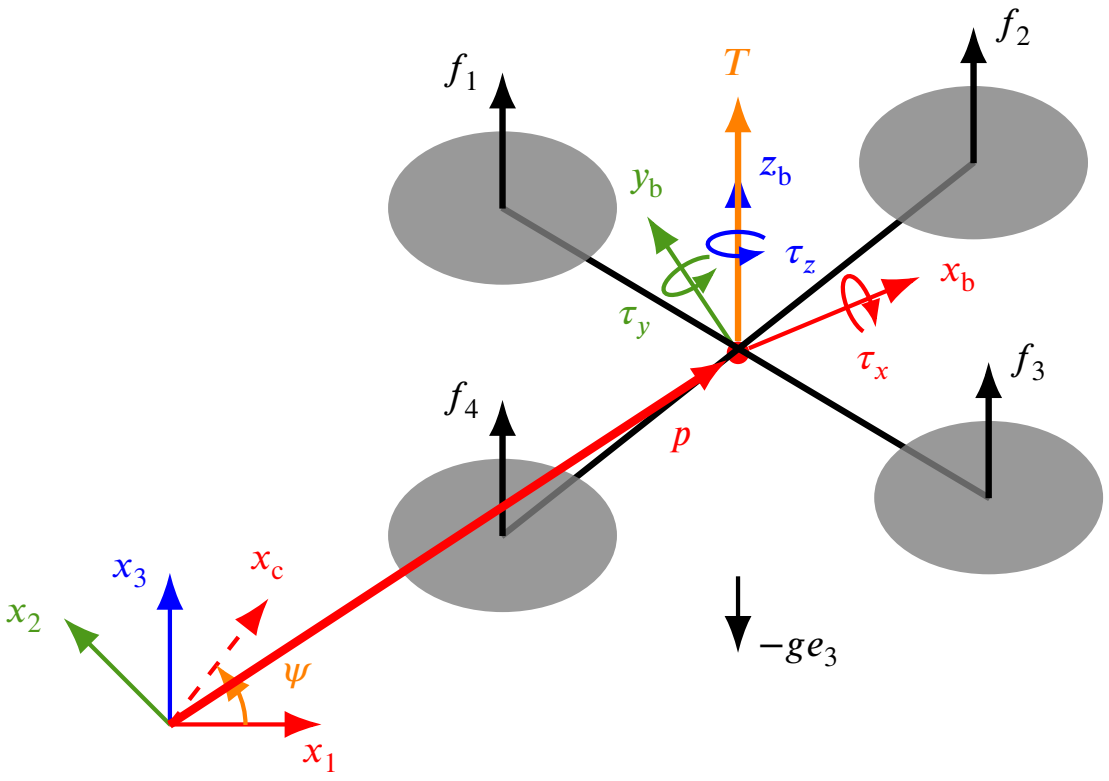}
	\caption{Coordinate frames of the quadcopter. The rotation matrix $R$ rotates the body frame $(x_{\mathrm{b}}, y_{\mathrm{b}}, z_{\mathrm{b}})$ into the inertial frame $(x_1, x_2, x_3)$. The four rotor thrusts $f_i$, $i=1,2,3,4$, generate the collective thrust $T$ along $z_{\mathrm{b}}$ and the body torques $\tau = \col{\tau_x,\tau_y,\tau_z}$ about the respective body axes. The yaw angle $\psi$ describes the heading $x_{\mathrm{c}}$ about the vertical axis $x_3$.}
	\label{fig:quadFrames}
\end{figure}

Omitting the drone index $ij$, the rigid-body dynamics of a quadcopter are described by the nonlinear model
\begin{subequations}\label{quadModel}
	\begin{align}
		\dot{p} ={}& v\\
		m_{\mathrm{q}}\dot{v} ={}& -m_{\mathrm{q}}ge_3 + TRe_3\\
		\dot{R} ={}& R\,\,\text{Skew}(\Omega)\\
		J\dot{\Omega} ={}& -\Omega \times J\Omega + \tau
	\end{align}
\end{subequations}
with the position $p \in \rset^3$ and the velocity $v \in \rset^3$ of the body frame $(x_{\mathrm{b}}, y_{\mathrm{b}}, z_{\mathrm{b}})$ expressed in the inertial frame $(x_1, x_2, x_3)$, the rotation matrix $R \in SO(3)$ rotating the body frame into the inertial frame, the body angular velocity $\Omega = \col{\Omega_x, \Omega_y, \Omega_z} \in \rset^3$ and its associated skew-symmetric matrix 
\begin{equation}
	\text{Skew}(\Omega) = \begin{bmatrix}
		0 & -\Omega_z & \Omega_y \\
		\Omega_z & 0 & -\Omega_x \\
		-\Omega_y & \Omega_x & 0
	\end{bmatrix},
\end{equation}
the mass $m_{\mathrm{q}}$, the inertia tensor $J$, the gravitational acceleration $g$ and the unit vector $e_3 = \col{0,0,1}$ (see Fig.~\ref{fig:quadFrames}). The inputs are the collective thrust $T$ acting along the body axis $z_{\mathrm{b}}$ and the body torques $\tau \in \rset^3$, which are generated by the four rotor thrusts $f_i$, $i=1,2,3,4$, depicted in Fig.~\ref{fig:quadFrames} (see, e.g., \cite{mahony_multirotor_2012} for a detailed derivation of \eqref{quadModel}). 

Since the continuum model requires second-order agent dynamics \eqref{MASODE}, the networked controller design is divided into two steps. In the first step, a networked controller is designed for double integrator dynamics with the corresponding continuum model. Then, an \emph{asymptotic model matching} approach is used to design the networked controller for the swarm of quadcopters.

\begin{figure}[t]
	\centering
	\includegraphics[width=0.55\textwidth]{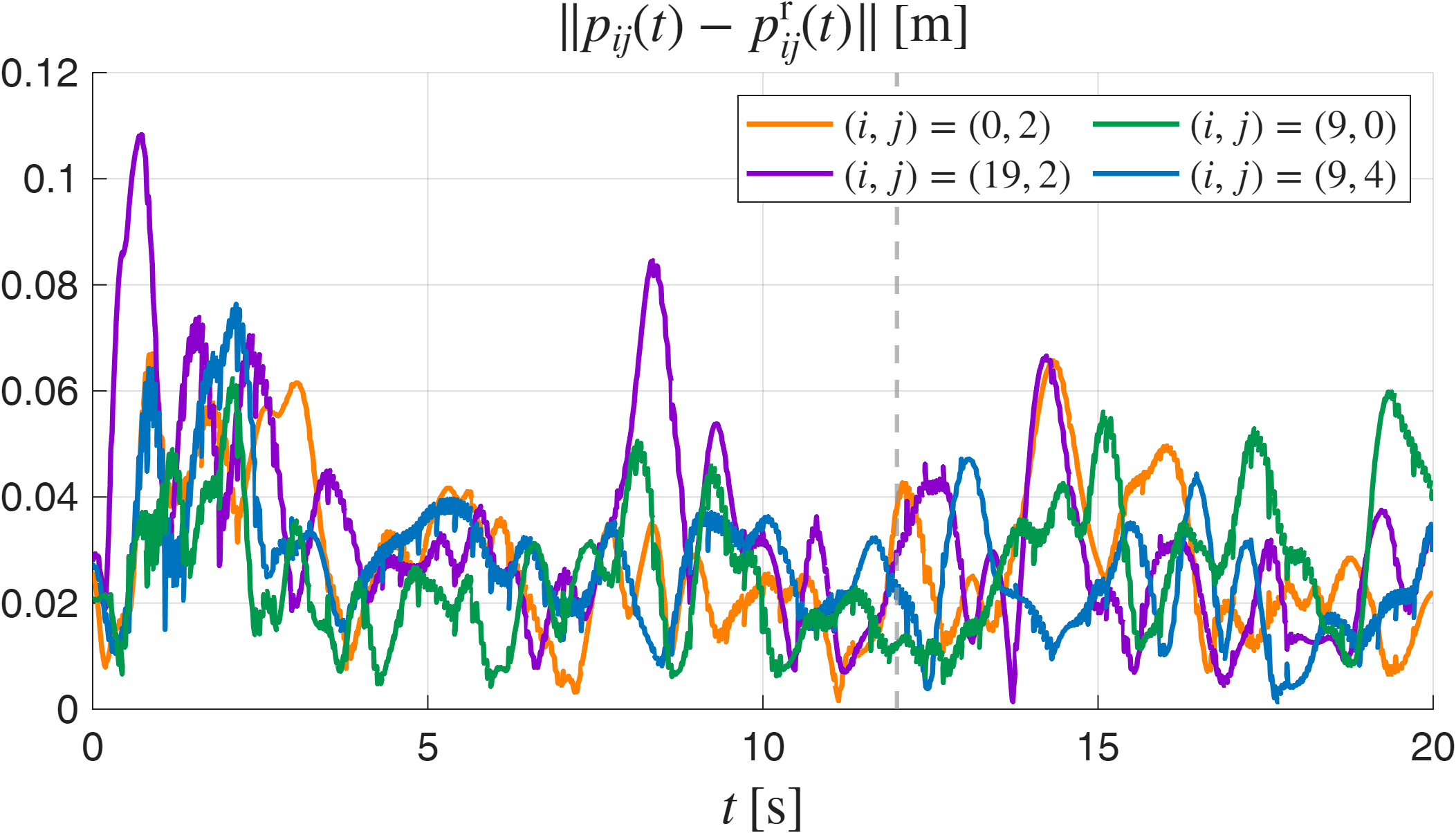}
	\caption{Norm of the tracking error $\|p_{ij}(t) - p_{ij}^{\mathrm{r}}(t)\|$ of the four quadcopters in the swarm experiment. The quadcopters track the controlled agents $(i,j) \in \{(0,2),(19,2)\}$ at the edges $\theta_1 = 0$ (\legendedge{snapEdgeZero}) and $\theta_1 = 1$ (\legendedge{snapEdgeOne}) of the B\'ezier surface as well as the in-domain agents $(i,j) \in \{(9,0),(9,4)\}$. The dashed vertical line marks the leader jump at $t = 12\,$s.}
	\label{fig:expTrackingError}
\end{figure}

\emph{Step 1 (networked controller design).} The networked controller \eqref{endlichDimNWRegler} results from the spatial discretization of the continuum-based design in Section \ref{sec:discretization} and therefore approximates the latter the more accurately, the larger the number of agents is. In order to exploit this property with four quadcopters at hand, the references for the quadcopters are generated by a \emph{virtual MAS} consisting of $20 \cdot 5 = 100$ \emph{virtual agents}, which is simulated on the ground station (see Section \ref{sec:testRig}) and of which four selected virtual agents are tracked by the quadcopters. Thus, the quadcopters inherit the containment of the virtual MAS ensured by the networked controller. The agents of the virtual MAS possess double integrator dynamics, i.e., $A_{ij} = F_{ij} = G_{ij} = 0$ and $B_{ij} = I$, yielding the \emph{virtual agent dynamics}
\begin{equation}\label{virtual_agent}
	\ddot{p}^{\mathrm{r}}_{ij}(t) = u^{\mathrm{r}}_{ij}(t), \quad  t > 0,
\end{equation} 
which in the remainder of this section serves as a reference model for the quadcopters. The diffusive coupling is specified by $C = 2I_3$. The leaders span a containment volume of $1.85\,\mathrm{m} \times 2.76\,\mathrm{m} \times 2.2\,\mathrm{m}$ and rotate with $\omega = 0.5\,\mathrm{rad/s}$, while the B\'ezier surface is again specified by \eqref{exampleAlpha}. The networked tracking controller and the disturbance observer are designed as in Section \ref{sec:simstudy} with the softer target dynamics $\lambda = 4$, $a_1 = 3$, $b_1 = 2$, $\beta = 18$ and $\lambda_o = 6$, where $K_z$ places the boundary eigenvalues in the interval $[-1.6,-1.5]$. The four quadcopters track the midpoints of the four edges of the agent grid, i.e., the controlled agents $(i,j) \in \{(0,2),(19,2)\}$ at the boundaries $\theta_1 = 0$ and $\theta_1 = 1$ of the B\'ezier surface (see Fig.~\ref{fig:continuum_transition}) as well as the in-domain agents $(i,j) \in \{(9,0),(9,4)\}$. All virtual agents start at rest on a rectangular grid in the plane $x_3 = 0\,$m, i.e., on the ground and outside of the containment volume (similar to the first plot of Fig. \ref{fig:snapshots}).
The take-off positions of the quadcopters are chosen such that they roughly align with the ICs of their corresponding virtual agents, which are measured by the motion capture system before the flight. This leads to an initial tracking error of around $2$--$3\,$cm for each quadcopter, which can be seen at $t=0\,$s in Fig. \ref{fig:expTrackingError}. 

\emph{Step 2 (asymptotic model matching).} For the second step, the quadcopter dynamics are exactly feedback linearized, since the system \eqref{quadModel} is dynamically feedback linearizable with respect to the output $y_f = \col{p,\psi}$ consisting of the position and the yaw angle $\psi$ (see \cite{mistler_exact_2001}). Adding two integrators with the states $\zeta = T/m_{\mathrm{q}}$, $\dot{\zeta}$ and the new input $\ddot{\zeta}$, the extended system is exactly linearized by a static state feedback, which maps the translational dynamics of \eqref{quadModel} into the decoupled Brunovsky form
\begin{equation}\label{quadBrunovsky}
	\dot{x}_k = \begin{bmatrix} 0 & 1 & 0 & 0\\ 0 & 0 & 1 & 0\\ 0 & 0 & 0 & 1\\ 0 & 0 & 0 & 0 \end{bmatrix}\! x_k + \begin{bmatrix} 0\\ 0\\ 0\\ 1 \end{bmatrix}\! \nu_{p,k} = A_{\mathrm{B}}x_k + b_{\mathrm{B}}\nu_{p,k}, \qquad p_k = \begin{bmatrix} 1 & 0 & 0 & 0 \end{bmatrix}\! x_k = c_{\mathrm{B}}\t x_k, \quad k = 1,2,3,
\end{equation}
i.e., three integrator chains of length four with the states $x_k = \col{p_k, \dot{p}_k, \ddot{p}_k, p^{(3)}_k}$ for the position components $p_k$, and the yaw dynamics into the double integrator chain $\ddot{\psi} = \nu_\psi$.

In order to design the tracking controller for the quadcopters, the \emph{asymptotic model matching} approach of \cite[Sec.~4.5]{isidori_nonlinear_1995} is applied so that \eqref{quadBrunovsky} tracks the reference model \eqref{virtual_agent}. To this end, introduce the tracking error $e_k = p_k - p^{\mathrm{r}}_{k,ij}$ with the reference position $p^{\mathrm{r}}_{k,ij}$ of the virtual agent \eqref{virtual_agent} and assign the linear tracking dynamics 
\begin{equation}\label{quadErrorInt}
	e_k^{(4)} + k_4 e_k^{(3)} + k_3\ddot{e}_k + k_2\dot{e}_k + k_1 e_k + k_0\!\int_0^t\!\! e_k(\tau)\,\d\tau = 0
\end{equation}
with the design parameters $k_i$, $i=0,\ldots,4$. Therein, the integral action accounts for a robust tracking. Differentiating \eqref{quadErrorInt} w.r.t. time yields
\begin{equation}\label{quadErrorODE}
	e_k^{(5)} + k_4 e_k^{(4)} + k_3 e_k^{(3)} + k_2\ddot{e}_k + k_1\dot{e}_k + k_0 e_k = 0,
\end{equation}
which can be stabilized by eigenvalue assignment. In view of \eqref{virtual_agent} and \eqref{quadBrunovsky} the corresponding tracking controller takes the form
\begin{equation}\label{quadTrackingLaw}
	\nu_{p,k,ij} = - \ddot{u}^{\mathrm{r}}_{k,ij} - k_4 (p^{(3)}_{k,ij} - \dot{u}^{\mathrm{r}}_{k,ij}) - k_3(\ddot{p}_{k,ij} - u^{\mathrm{r}}_{k,ij}) - k_2\dot{e}_k - k_1 e_k - k_0\!\int_0^t\!\! e_k(\tau)\,\d\tau.
\end{equation}
Therein, the reference values $p^{\mathrm{r}}_{k,ij}, \dot{p}^{\mathrm{r}}_{k,ij}$ are obtained from \eqref{virtual_agent}, which also delivers the reference for the quadcopter's acceleration $\ddot{p}^{\mathrm{r}}_{k,ij} = u^{\mathrm{r}}_{k,ij}$ in the $k$-th dimension, $k=1,2,3$. As the latter is assumed to change slowly w.r.t. the tracking dynamics assigned by \eqref{quadErrorODE}, the reference value $u^{\mathrm{r}}_{k,ij}$ can be assumed to be piecewise constant, which leads to $\ddot{u}^{\mathrm{r}}_{k,ij} = \dot{u}^{\mathrm{r}}_{k,ij} = 0$ defined piecewise.

The yaw angle is regulated analogously to its value at take-off, i.e., $\psi^{\mathrm{r}} \equiv \psi(0)$, by a controller of the form \eqref{quadTrackingLaw} for the double integrator chain $\ddot{\psi} = \nu_\psi$. The velocity $v$, the attitude $R$ and the body rates $\Omega$ required for the exact linearization by dynamic feedback and for the derivatives of the tracking error in \eqref{quadTrackingLaw} are provided by a Luenberger observer, a Mahony complementary filter and the gyroscope, respectively (see Section \ref{sec:testRig}).

\begin{figure}[t]
	\centering
	\begin{tabular}{cc}
		\includegraphics[height=0.34\textwidth]{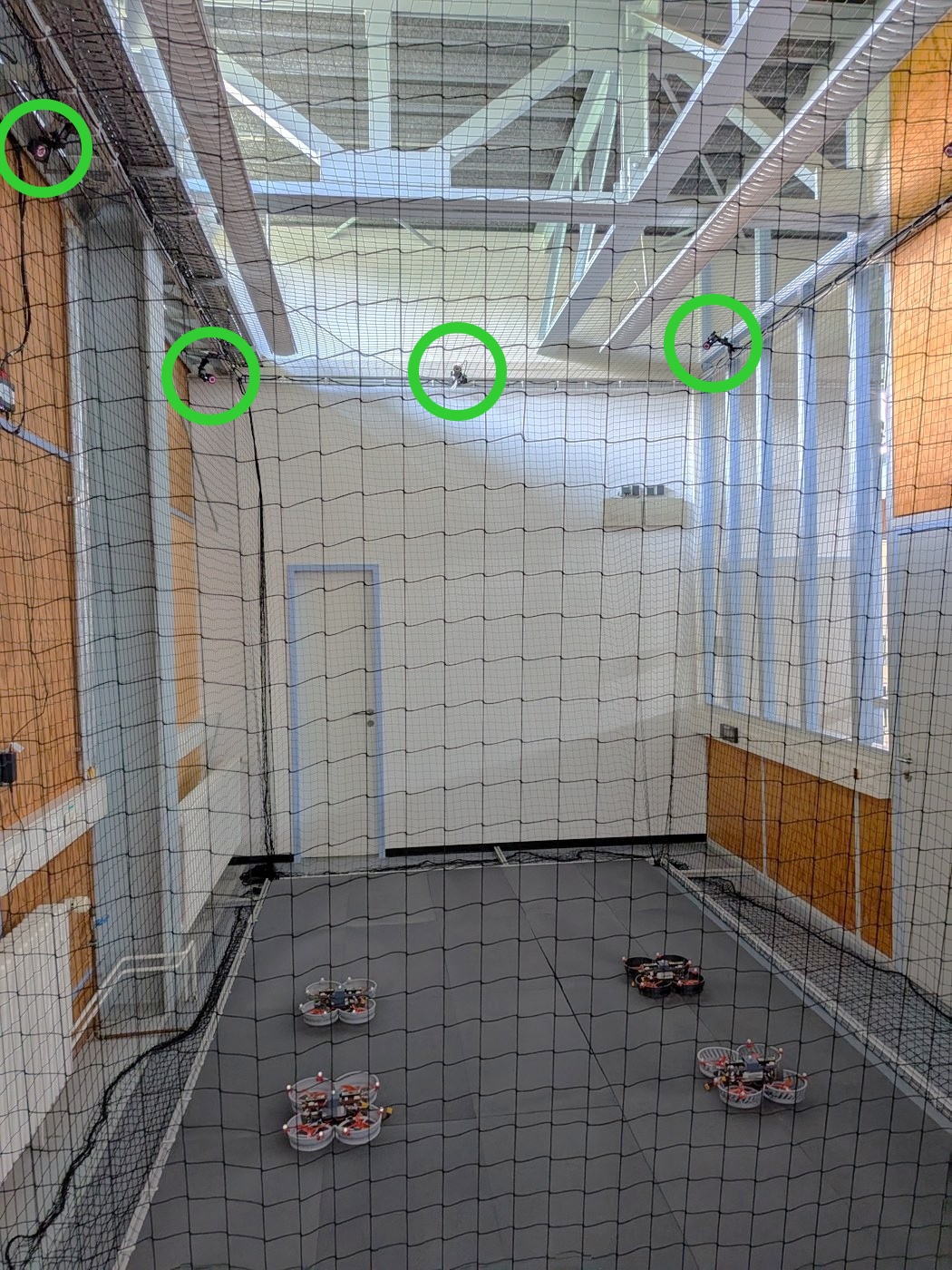} &
		\includegraphics[height=0.34\textwidth]{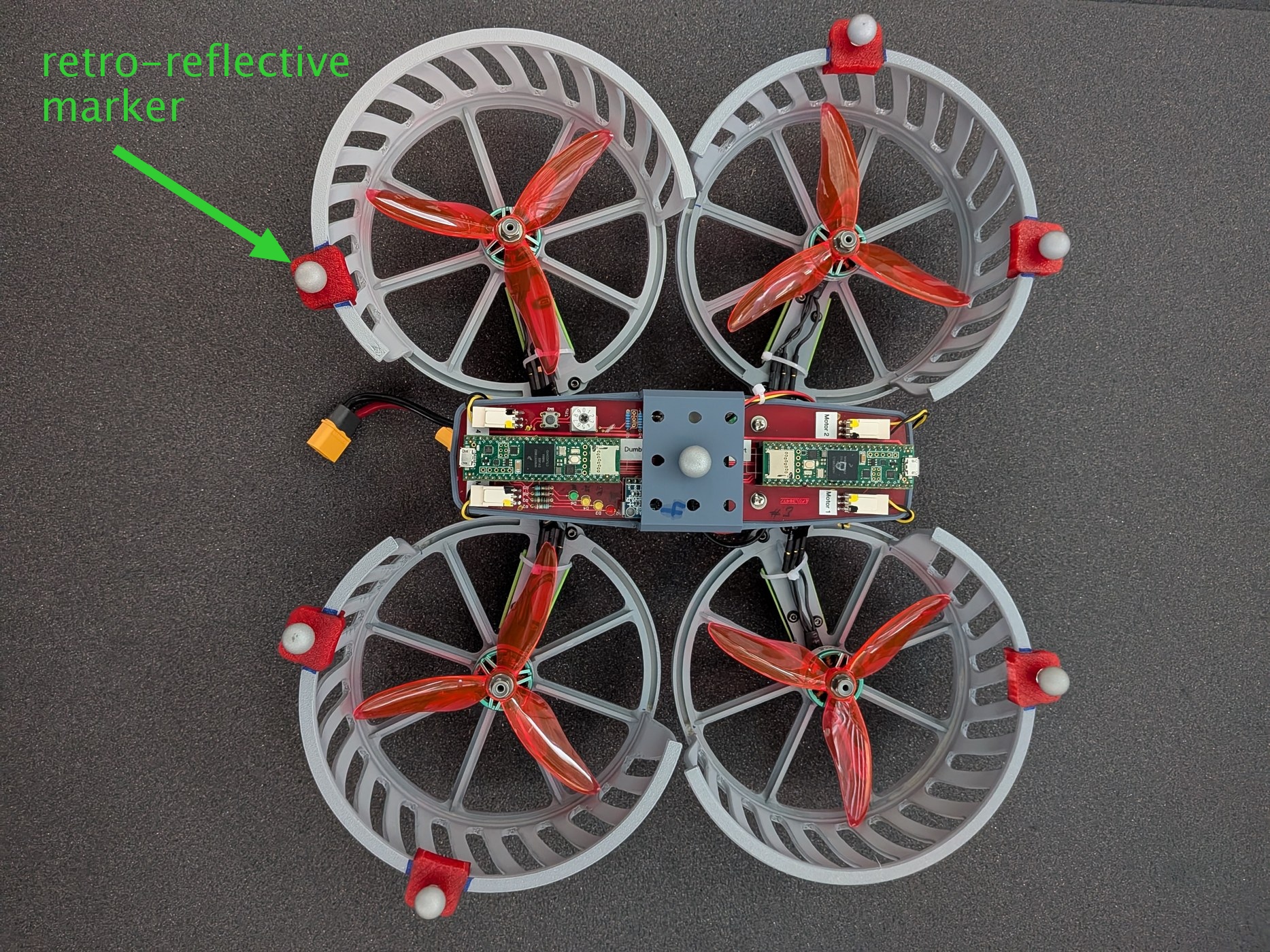}
	\end{tabular}
	\caption{Quadcopter swarm test rig. Left: flight volume with the mounted cameras (green circles) of the motion capture system and the four quadcopters placed at their take-off positions. Right: quadcopter with retro-reflective markers mounted to the propeller cages and the flight electronics consisting of the Teensy 4.1 MCU, the IMU (MPU-6050) and the nRF24L01 antenna in the centre.}
	\label{fig:testRig}
\end{figure}

\begin{figure}[t]
	\centering
	\includegraphics{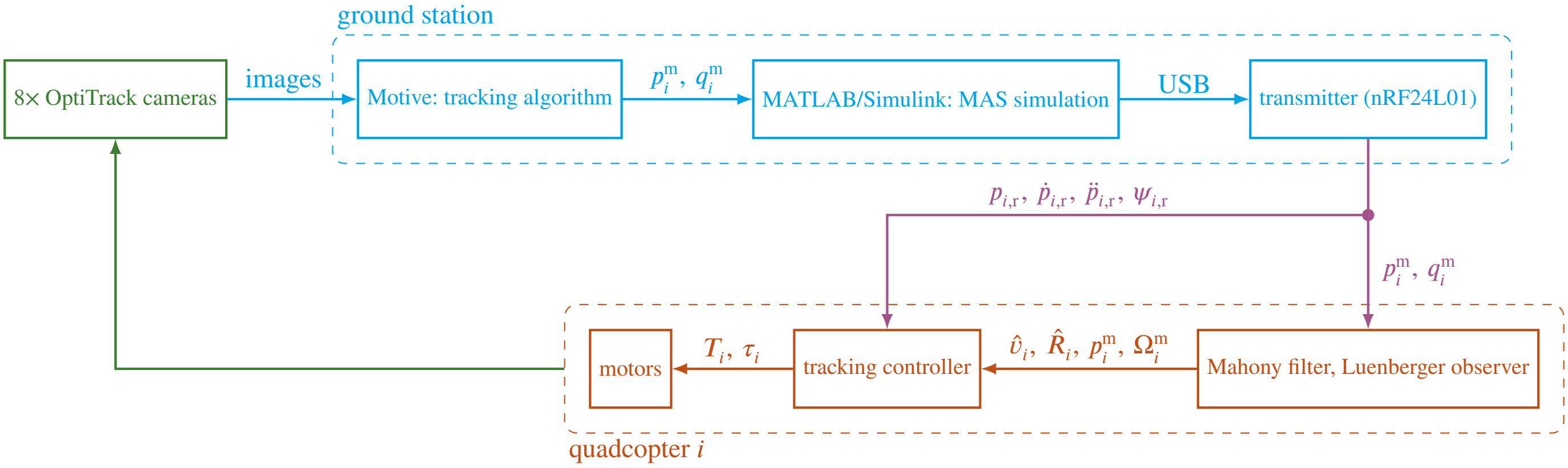}
	\caption{Signal chain of the test rig. The motion capture system (the infrared cameras and the corresponding reflected optical signal from the retro-reflective markers in green and the tracking algorithm running in the software Motive in blue) measures the position $p_i^{\mathrm{m}}$ and the attitude quaternion $q_i^{\mathrm{m}}$ of each quadcopter. The ground station (blue) simulates the virtual MAS in SIMULINK and generates the feedforward references. Both are broadcast in one radio frame per drone (violet). On board each quadcopter (red), the references pass directly to the tracking controller, whereas the measurements are processed by the Mahony filter and the Luenberger observer.}
	\label{fig:testRigArch}
\end{figure}

\begin{figure}[tp]
	\centering
	\begin{tabular}{cc}
		\multicolumn{2}{c}{\textbf{Initial deviation}}\\[0.5mm]
		\includegraphics[width=\snapwidth,height=\snapheight]{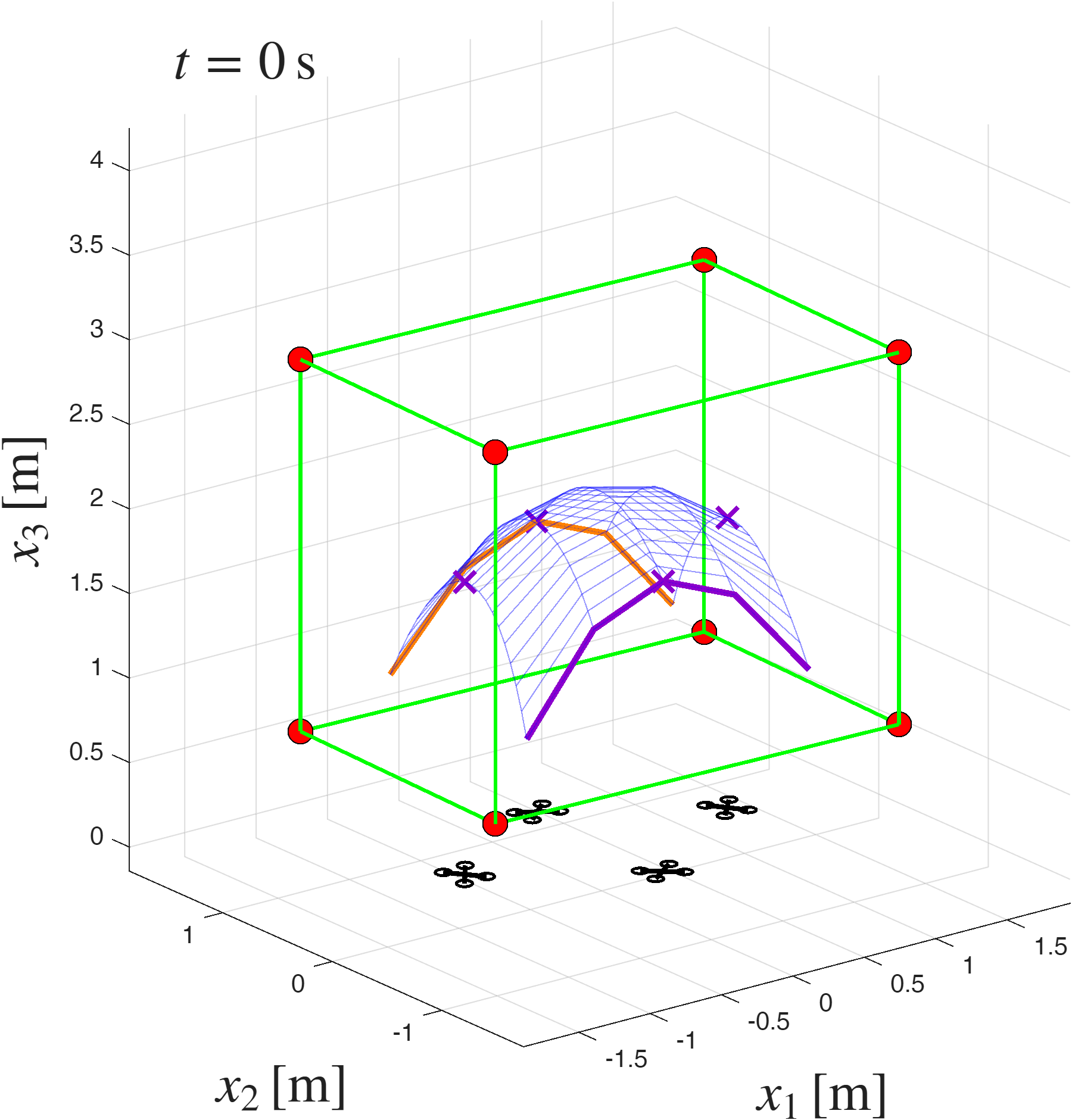} &
		\includegraphics[width=\snapwidth,height=\snapheight]{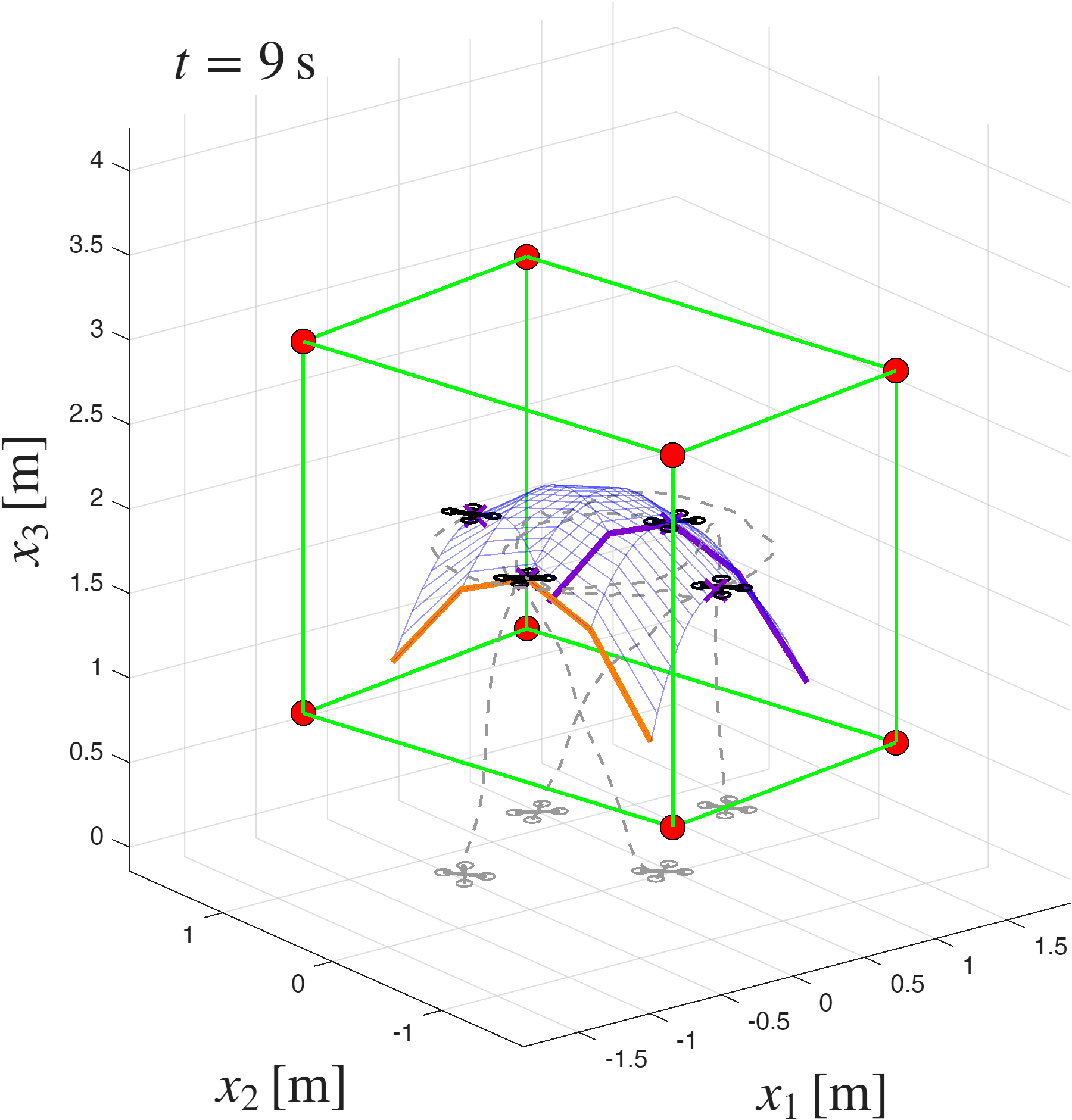}\\[10mm]
		\multicolumn{2}{c}{\textbf{Change of leader positions}}\\[0.5mm]
		\includegraphics[width=\snapwidth,height=\snapheight]{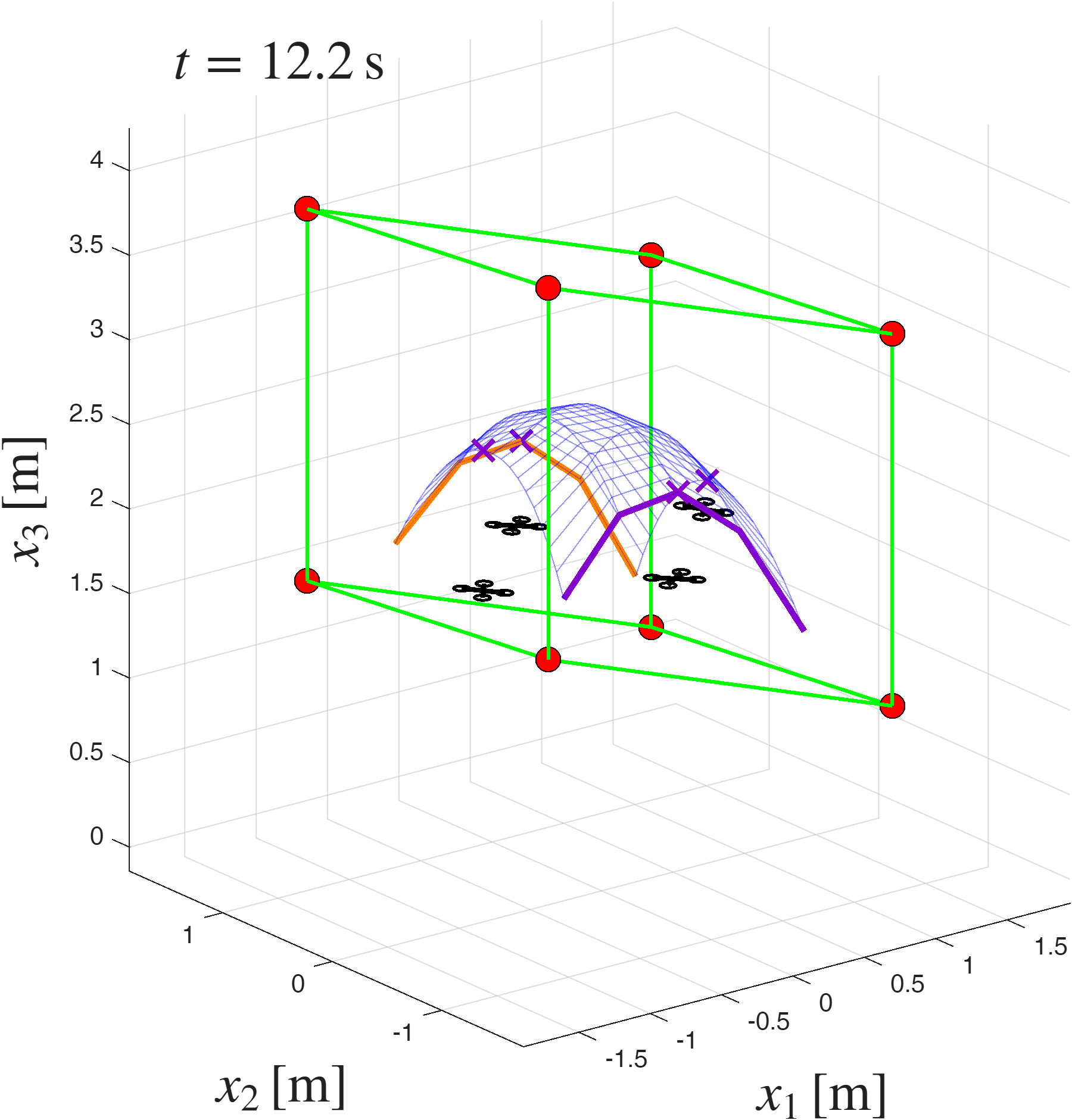} &
		\includegraphics[width=\snapwidth,height=\snapheight]{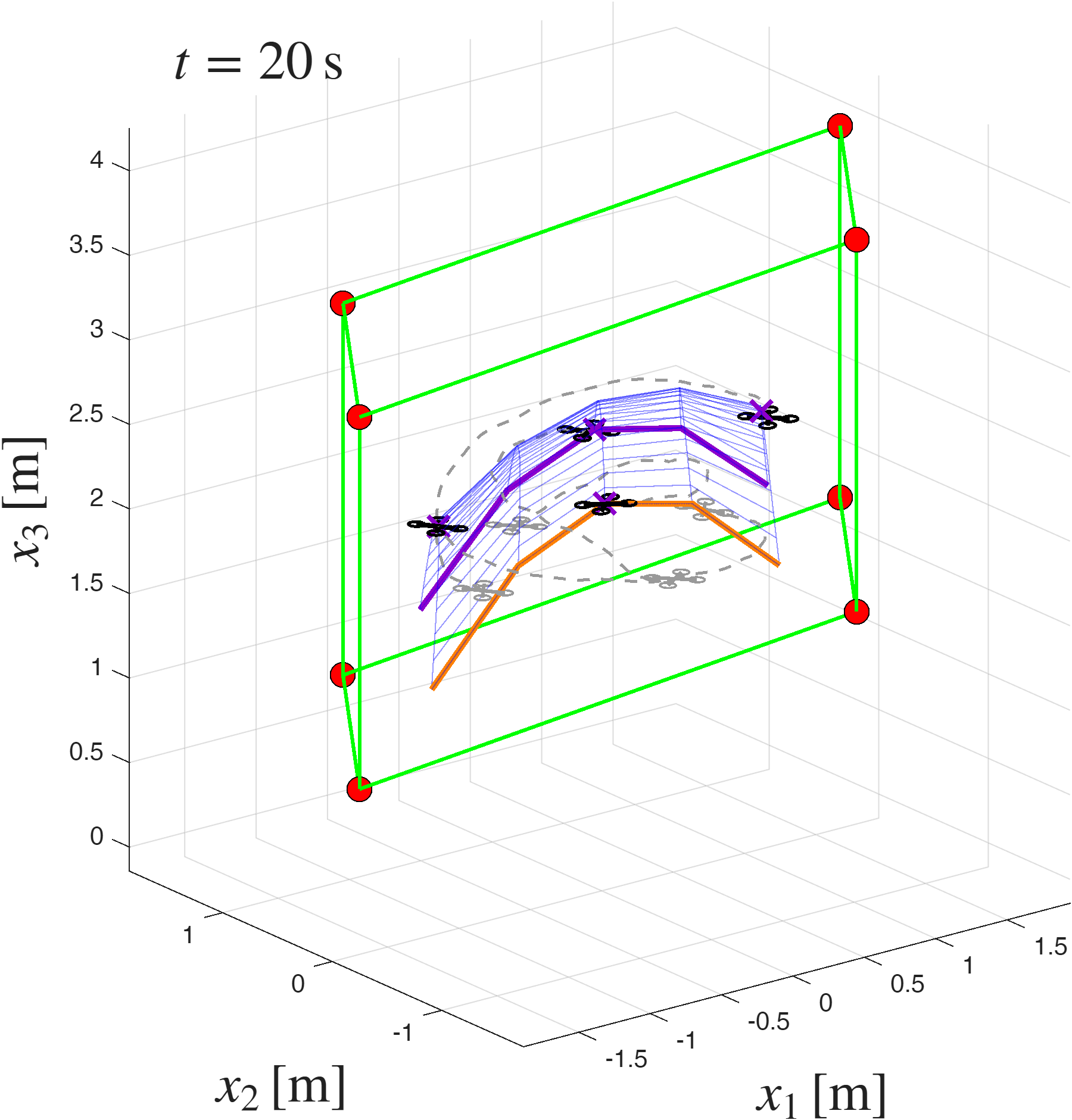}
	\end{tabular}
	\caption{Swarm experiment in four snapshots with the quadcopter poses (\legendquad) reconstructed from the experimental tracking data, the leaders (\legenddot{snapLeader}), the containment volume (\legendline{snapVolume}) and the B\'ezier surface (\legendmesh), whose edges $\theta_1 = 0$ (\legendedge{snapEdgeZero}) and $\theta_1 = 1$ (\legendedge{snapEdgeOne}) consist of \emph{the controlled agents} (see paragraph below \eqref{pdeMAS_BC_theta1} for the introduction of the term). The crosses (\legendcross) mark the reference positions of the quadcopters on the B\'ezier surface. In the right column, the poses of the quadcopters at the time of the left snapshot (\legendquadgray) and the paths flown since then (\legenddashed{snapTrail}) are shown in gray. The leader jump at $t = 12\,$s displaces the containment volume and thus leads to a deformation of the B\'ezier surface.}
	\label{fig:expSnapshots}
\end{figure}

\begin{rem}[Hyperbolic versus parabolic continuum models]
	Note that the second-order dynamics \eqref{virtual_agent} of the virtual agents are a consequence of the wave equation continuum model. By contrast, networked controllers based on parabolic continuum models (see, e.g., \cite{frihauf_leader-enabled_2011,qi_multi-agent_2015,freudenthaler_pde-based_2020,zhang_multi-agent_2024}) impose first-order dynamics on the virtual agents. Consequently, the reference acceleration $u^{\mathrm{r}}_{k,ij}$ entering \eqref{quadTrackingLaw} has to be obtained by numerical differentiation, which may be problematic due to numerical errors.
\end{rem}

\begin{rem}[Scalability]
	Note that the designed networked controller can ensure the formation control of an arbitrary number of quadcopters without requiring a redesign of the controller. To this end, additional virtual agents can be used as corresponding reference models, which highlights the scalability of the design.
\end{rem}

\subsubsection{Test rig}\label{sec:testRig}
The drone swarm test rig depicted in Fig.~\ref{fig:testRig} provides a flight volume of $6\,\mathrm{m} \times 2.2\,\mathrm{m} \times 3.5\,\mathrm{m}$, which is observed by a motion capture system from OptiTrack consisting of eight  Flex 13 cameras. The swarm is composed of four custom quadcopters with a mass of $0.985\,$kg, which are driven by four T-Motor FPV V2207 V2 brushless motors and controlled by a Teensy 4.1 microcontroller. Each quadcopter carries $7$--$8$ retro-reflective markers, which are recognized by the infrared cameras. The markers' purpose is twofold: they are required to measure the pose (position and attitude) of each quadcopter and they serve to assign a unique ID to each quadcopter, matching the ID of the agent the quadcopter is supposed to track. Thus, the tracking algorithm in the software \emph{Motive}, running on a central compute unit, determines the position and attitude of every drone from the camera images. Fig.~\ref{fig:testRigArch} summarizes the resulting signal chain. The measured positions $p_i^{\mathrm{m}} \in \rset^3$ and attitude quaternions $q_i^{\mathrm{m}}$, $i = 1,\ldots,4$, of the four quadcopters are streamed into MATLAB/Simulink, where the MAS is simulated and the feedforward references $w_k$ in \eqref{virtual_agent} for the quadcopters are generated. At a rate of $100\,$Hz, the ground station assembles one frame per drone containing the measurement pair $(p_i^{\mathrm{m}}, q_i^{\mathrm{m}})$, $i = 1,\ldots,4$, as well as the feedforward model state of its virtual agent, i.e., the reference position $p_{i,\mathrm{r}}$, velocity $\dot{p}_{i,\mathrm{r}}$ and acceleration $\ddot{p}_{i,\mathrm{r}}$, together with the reference yaw angle $\psi_{i,\mathrm{r}}$. The frames are passed via USB to a transmitter, which broadcasts them using an nRF24L01 radio module in the $2.4\,$GHz band at $250\,$kbit/s. On board each quadcopter, the attitude is estimated at $1\,$kHz by a Mahony complementary filter on $SO(3)$ (see \cite{mahony_nonlinear_2008}) fusing the IMU measurements with the attitude $q_i^{\mathrm{m}}$ obtained from the tracking system, while a Luenberger observer provides the velocity estimate from the position measurements $p_i^{\mathrm{m}}$. Both estimates are utilized by the tracking controller of Section \ref{sec:quadTracking}, which computes the collective thrust $T_i$ and the body torques $\tau_i$ realized by the four motors.

\subsubsection{Flight results}\label{sec:flightResults}
The experiment considers the initial deflection of the agents and a change of the containment volume. Starting from the take-off positions on the ground, the virtual agents guide the quadcopters onto the rotating B\'ezier surface. At $t = 12\,$s the four leaders spanning one face of the containment volume are raised by $1\,$m, which abruptly changes the containment volume and thus the B\'ezier surface. Fig.~\ref{fig:expSnapshots} shows the flight in four snapshots, in which the two snapshots of each row correspond to one phase of the experiment. In the first phase (top row), the quadcopters deploy from the ground onto the formation, which is reached after about $9\,$s. In the second phase (bottom row), the leader jump instantaneously displaces the containment volume and the B\'ezier surface, so that the quadcopters have to reconverge to the modified formation. The quadcopters settle to their adapted reference after about $7.7\,$s, on which they remain until the end of the flight. Hence, both phases confirm the closed-loop behaviour predicted by the theory in an experiment with real actuator, sensor and radio-link limitations.

The tracking quality of the tracking controller \eqref{quadTrackingLaw} is quantified by the norm of the tracking error $\|p_{ij}(t) - p_{ij}^{\mathrm{r}}(t)\|$ of the four quadcopters, which is depicted in Fig.~\ref{fig:expTrackingError}. This confirms that the trajectories generated by the virtual MAS, including the transients caused by the initial deflection and the leader jump, are accurately trackable by the quadcopters, which validates the applicability of the continuum-based containment control design to a real-world setup.

\section{Concluding remarks}
Several directions for future research arise from the presented results. Firstly, the semidiscretization of the tracking error dynamics yields coupled 1D-wave equations, in which the coupling grows with the resolution in the semidiscretized direction and thus limits the admissible decay rate of the target system in view of the resulting numerical problems (see Remark \ref{rem:kappa}). A backstepping design directly on the two-dimensional spatial domain would remove this limitation, but requires the solution of kernel equations for 2D-wave equations with spatially varying coefficients, for which no results are available so far. Secondly, the extension of the approach to collision avoidance between the agents is of interest for the application to quadcopter swarms.

\begin{appendix}

\proofsection{Theorem}{thm:kernel}{app:kernel}
\setcounter{equation}{0}
\begin{appendixproof}
	The kernel equations are considered in component form with $H = \diag{h_0,\ldots,h_M}$, $K = [K_{ij}]$ and $S = [S_{ij}]$. Evaluating \eqref{kernelEqns} element-wise for the entries $K_{ij}, S_{ij}$ and the diagonal entries $h_i$, $i,j = 0,\ldots,M$, with $a_j(\theta) = a(\theta,\theta_2^j)$, yields the \emph{component form of the kernel equations}
	\begin{subequations}\label{kernelComp}
		\begin{align}
			\partial_{\theta\theta}K_{ij} - \partial_{\zeta\zeta}K_{ij} ={}& \beta K_{ij} - \sum_{k=0}^{M}F_{ik}(\theta)K_{kj} + \sum_{k=0}^{M}K_{ik}F_{kj}(\zeta) + \sum_{k=0}^{M}S_{ik}\big(a_k(\zeta)+\lambda\big)F_{kj}(\zeta) \nonumber\\
			& + \big(a_j(\zeta)+\lambda\big)\partial_{\zeta\zeta}S_{ij} + 2a_j'(\zeta)\partial_\zeta S_{ij} + a_j''(\zeta)S_{ij} \label{kernelCompK}\\
			\partial_{\theta\theta}S_{ij} - \partial_{\zeta\zeta}S_{ij} ={}& \beta S_{ij} - \sum_{k=0}^{M}F_{ik}(\theta)S_{kj} + \sum_{k=0}^{M}S_{ik}F_{kj}(\zeta)  + \big(a_j(\zeta)+\lambda\big)K_{ij} + a_j(\zeta)\big(a_j(\zeta)+\lambda\big)S_{ij} \label{kernelCompS}\\
			2\tfrac{\d}{\d\theta}K_{ij}(\theta,\theta) ={}& F_{ij}(\theta)\big(h_j(\theta)-h_i(\theta)\big) + \big(h_i''(\theta)-\beta h_i(\theta)\big)\delta_{ij}  - \big(a_j(\theta)+\lambda\big)S_{\zeta,ij}(\theta,\theta) - a_j'(\theta)S_{ij}(\theta,\theta) \label{kernelCompKtr}\\
			2\tfrac{\d}{\d\theta}S_{ij}(\theta,\theta) ={}& -\big(a_j(\theta)+\lambda\big)h_i(\theta)\delta_{ij} \label{kernelCompStr}\\
			2h_i'(\theta) ={}& -\big(a_i(\theta)+\lambda\big)S_{ii}(\theta,\theta) \label{kernelCompH}\\
			K_{ij}(\theta,0) ={}& 0, \quad S_{ij}(\theta,0) = 0, \quad h_i(0) = 1 \label{kernelCompBC}
		\end{align}
	\end{subequations}
	on $\Omega = \{(\theta,\zeta)\,|\,0 \leq \zeta \leq \theta \leq 1\}$ for $(i,j) \in \{0,\ldots,M\}^2$, with $\delta_{ij}$ the Kronecker delta, following from \eqref{kernelEqns}. Consider \eqref{kernelCompStr} for $i \neq j$ and the IC $S_{ij}(0,0) = 0$ implied by $S_{ij}(\theta,0) = 0$ in \eqref{kernelCompBC}. Observe that $S_{ij}(\theta,\theta) = S_{ij}(0,0)$ for $i \neq j$, yielding a diagonal $S(\theta,\theta)$. With $h_i(0) = 1$, $S_{ii}(0,0) = 0$ by \eqref{kernelCompBC}, the solution of \eqref{kernelCompStr} and \eqref{kernelCompH} for $i=j$ is obtained as
	\begin{equation}\label{sol_h_s_diag}
		h_i(\theta) = \cosh(\Phi_i(\theta)), \quad S_{ii}(\theta,\theta) = -\sinh(\Phi_i(\theta)),
	\end{equation}
	where $\Phi_i(\theta) = \tfrac{1}{2}\int_0^\theta\big(a_i(\tau) + \lambda\big)\,\d\tau$. With $H$ and $S(\theta,\theta)$ known, the diagonal $K_{ij}(\theta,\theta)$ follows from \eqref{kernelCompKtr} by integration with $K_{ij}(0,0) = 0$ by \eqref{kernelCompBC} yielding
	\begin{equation}\label{K_diag_pre_comp}
		K_{ij}(\theta,\theta) = \tfrac{1}{2}\!\int_0^\theta\!\!F_{ij}(\tau)(h_j(\tau) - h_i(\tau)) - \beta h_i(\tau)\,\delta_{ij} + h_i''(\tau)\,\delta_{ij} + \delta_{ij}\sinh(\Phi_i(\tau))\,a_i'(\tau) - (S_\zeta)_{ij}(\tau,\tau)(a_j(\tau)+\lambda)\,\d\tau. 
	\end{equation}
	Next, the kernel equations \eqref{kernelComp} are transformed to coordinates $\xi = \theta + \zeta$, $\eta = \theta - \zeta$, which map $\Omega$ onto $\TL{\Omega} = \{(\xi,\eta)\,|\,0 \leq \eta \leq \xi \leq 2-\eta\}$. With $\partial_{\theta\theta} - \partial_{\zeta\zeta} = 4\partial_{\xi\eta}$, $\partial_{\zeta\zeta} = \partial_{\xi\xi} - 2\partial_{\xi\eta} + \partial_{\eta\eta}$, $\partial_\zeta = \partial_\xi - \partial_\eta$ and the transformed kernels $\bar{K}_{ij}(\xi,\eta) = K_{ij}\big(\tfrac{\xi+\eta}{2},\tfrac{\xi-\eta}{2}\big)$, $\bar{S}_{ij}(\xi,\eta) = S_{ij}\big(\tfrac{\xi+\eta}{2},\tfrac{\xi-\eta}{2}\big)$, they read
	\begin{subequations}\label{kernelTilt}
		\begin{align}
			4\partial_{\xi\eta}\bar{K}_{ij} ={}& \beta\bar{K}_{ij} - \sum_{k=0}^{M}F_{ik}\big(\tfrac{\xi+\eta}{2}\big)\bar{K}_{kj} + \sum_{k=0}^{M}\bar{K}_{ik}F_{kj}\big(\tfrac{\xi-\eta}{2}\big) + \sum_{k=0}^{M}\bar{S}_{ik}\big(a_k(\tfrac{\xi-\eta}{2})+\lambda\big)F_{kj}\big(\tfrac{\xi-\eta}{2}\big) \nonumber\\
			& + \big(a_j(\tfrac{\xi-\eta}{2})+\lambda\big)\big(\bar{S}_{ij,\xi\xi} - 2\bar{S}_{ij,\xi\eta} + \bar{S}_{ij,\eta\eta}\big) + 2a_j'\big(\tfrac{\xi-\eta}{2}\big)\big(\bar{S}_{ij,\xi} - \bar{S}_{ij,\eta}\big) + a_j''\big(\tfrac{\xi-\eta}{2}\big)\bar{S}_{ij} \label{kernelTiltK}\\
			4\partial_{\xi\eta}\bar{S}_{ij} ={}& \beta\bar{S}_{ij} - \sum_{k=0}^{M}F_{ik}\big(\tfrac{\xi+\eta}{2}\big)\bar{S}_{kj} + \sum_{k=0}^{M}\bar{S}_{ik}F_{kj}\big(\tfrac{\xi-\eta}{2}\big) + \big(a_j(\tfrac{\xi-\eta}{2})+\lambda\big)\bar{K}_{ij} + a_j\big(\tfrac{\xi-\eta}{2}\big)\big(a_j(\tfrac{\xi-\eta}{2})+\lambda\big)\bar{S}_{ij} \label{kernelTiltS}
		\end{align}
		with the boundary conditions 
		\begin{equation}\label{kernelTiltS_bc1}
			\bar{K}_{ij}(\xi,\xi) = \bar{S}_{ij}(\xi,\xi) = 0
		\end{equation}
		following from \eqref{kernelCompBC} and
		\begin{equation}\label{kernelTiltS_bc2}
			\bar{K}_{ij}(\xi,0) = K_{ij}(\tfrac{\xi}{2},\tfrac{\xi}{2}), \quad \bar{S}_{ij}(\xi,0) = -\delta_{ij}\sinh(\Phi_i(\tfrac{\xi}{2}))
		\end{equation}
	\end{subequations}
	following from \eqref{sol_h_s_diag} and \eqref{K_diag_pre_comp}. Integrating \eqref{kernelTilt} w.r.t. $\eta$ and $\xi$ and taking the boundary conditions \eqref{kernelTiltS_bc1}, \eqref{kernelTiltS_bc2} into account results in the \emph{Volterra integral equations of the second kind}
	\begin{subequations}\label{volterra}
		\begin{align}
			\bar{K}_{ij}(\xi,\eta) ={}& \bar{K}_{ij}(\xi,0) - \bar{K}_{ij}(\eta,0) + \frac{1}{4}\int_\eta^\xi\!\!\int_0^\eta \bar{R}_{K,ij}(\tau,s)\,\d s\,\d\tau \label{volterraK}\\
			\bar{S}_{ij}(\xi,\eta) ={}& \bar{S}_{ij}(\xi,0) - \bar{S}_{ij}(\eta,0) + \frac{1}{4}\int_\eta^\xi\!\!\int_0^\eta \bar{R}_{S,ij}(\tau,s)\,\d s\,\d\tau \label{volterraS}
		\end{align}
	\end{subequations}
	with $\bar{R}_{K,ij}$, $\bar{R}_{S,ij}$ denoting the right-hand sides of \eqref{kernelTiltK} and \eqref{kernelTiltS} evaluated at $(\xi,\eta) = (\tau,s)$. Their solution follows from the method of successive approximations (see \cite{smyshlyaev_boundary_2010} for the scalar case and \cite[Ch.~4]{krstic_boundary_2008}).
	Using the same reasoning as in \cite{smyshlyaev_boundary_2010}, it can easily be shown that \eqref{volterra} possesses a unique $C^2$-solution. Inverting the transformation by $K_{ij}(\theta,\zeta) = \bar{K}_{ij}(\theta+\zeta,\theta-\zeta)$,  $S_{ij}(\theta,\zeta) = \bar{S}_{ij}(\theta+\zeta,\theta-\zeta)$ and collecting the entries into $K, S$ completes the proof.
\end{appendixproof}

\proofsection{Lemma}{lem:targetstability}{app:targetstability}
\setcounter{equation}{0}
\begin{appendixproof}
	The proof proceeds in five steps. First, the boundary ODEs are shown to be exponentially stable. Then, the target system \eqref{targetSystem} is reformulated as an abstract Cauchy problem on a Hilbert space, which allows one to verify its exponential stability by making use of its block-triangular form. Finally, the resulting decay is transferred to the state $\TL{x}$.

	\emph{Step 1 (boundary ODEs).} Since $\OL{A}_z$ is Hurwitz, the ODE \eqref{targetODE} is exponentially stable. Furthermore, it is straightforward to show that the ODE \eqref{targetBC1} is also exponentially stable for $a_1,b_1 > 0$. Aggregating the states into
	\begin{equation}\label{eta_def}
		\eta(t) = \col{\eta^1(t), \, \eta^2(t), \, \eta^3(t)} = \col{z(t),\TL{\epsilon}(1,t),\TL{\epsilon}_t(1,t)} \in \rset^{4(M+1)},
	\end{equation}
	the corresponding dynamics $\dot{\eta} = A_\eta\eta$ are exponentially stable with the decay rate
	\begin{equation}\label{alpha_eta}
		\alpha_\eta = -\max_{\lambda \in \sigma(A_\eta)}\operatorname{Re}\lambda,
	\end{equation}
	since $A_\eta$ is Hurwitz.

	\emph{Step 2 (homogenization and abstract Cauchy formulation).} Applying the transformation $\mathcal{T}_v$ defined by 
	\begin{equation}\label{def_Tv}
		v(\theta_1,t) = \TL{\epsilon}(\theta_1,t) - \theta_1\TL{\epsilon}(1,t)	
	\end{equation}
	to \eqref{targetSystem} yields the homogeneous BCs $v(0,t) = v(1,t) = 0$. Substituting the inverse $\mathcal{T}^{-1}_v$, i.e., $\TL{\epsilon} = v + \theta_1\TL{\epsilon}(1)$ into \eqref{targetPDE}, considering $\TL{\epsilon}(1) = \eta^2$ and omitting the spatial variable $\theta_1$ for convenience yields
	\begin{subequations}\label{lifted}
		\begin{align}
			v_{tt} ={}& v_{\theta_1\theta_1} - \lambda v_t - Q(\theta_1)v + \mathcal{F}(\theta_1)\eta \label{lifted_pde}\\
			v(0) ={}& 0 \label{lifted_bc0}\\
			v(1) ={}& 0 \label{lifted_bc1}\\
			\dot{\eta} ={}& A_\eta \eta
		\end{align}
	\end{subequations}
	with $\mathcal{F}(\theta_1) = [\,\TL{R}(\theta_1),\;\theta_1(b_1I_{M+1} - Q(\theta_1)),\;\theta_1(a_1-\lambda)I_{M+1}\,]$ and $Q(\theta_1) = \beta I - F(\theta_1)$. Introducing $w = \col{w_1, w_2} = \col{v,v_t}$, the system \eqref{lifted} is considered in the Hilbert space $\mathcal{H} = (H_0^1(0,1))^{M+1} \times (L_2(0,1))^{M+1}$, in which $H_0^1(0,1) = \{ u \in H^1(0,1) \mid u(0) = u(1) = 0 \}$ (see \cite[Ch.~8.3]{brezis_functional_2011}), with the standard inner product
	\begin{equation}\label{inner}
		\LA x,y\RA_{\mathcal{H}} = \int_0^1\!\big(x_{1,\theta_1}\t y_{1,\theta_1} + x_{2}\t y_{2}\big)\,\d\theta_1 .
	\end{equation}
	Defining the extended state 
	\begin{equation}\label{chi_def}
		\chi = \col{w,\eta} \in \mathbb{X} = \mathcal{H} \times \rset^{4(M+1)},
	\end{equation}
	the target dynamics take the abstract form $\dot{\chi} = \mathcal{A}_{\mathrm{ext}}\chi$, $t \geq 0$, $\chi(0) \in \mathcal{D}(\mathcal{A}_\mathrm{ext}) \subset \mathbb{X}$, with the block-triangular operator
	\begin{equation}\label{def_A_ext}
		\mathcal{A}_{\mathrm{ext}} = \begin{bmatrix} \mathcal{A}_0 & \mathcal{B} \\ 0 & A_\eta \end{bmatrix}, \quad \mathcal{A}_{\mathrm{ext}} : \mathcal{D}(\mathcal{A}_\mathrm{ext}) = \big((H^2(0,1))^{M+1} \cap (H_0^1(0,1))^{M+1}\big) \times (H_0^1(0,1))^{M+1} \times \mathbb{R}^{4(M+1)} \to \mathbb{X}.
	\end{equation}
	Therein, $\chi(0) \in \mathcal{D}(\mathcal{A}_{\mathrm{ext}})$ follows from the ICs assumed in Lemma \ref{lem:targetstability}, implying $v(\cdot,0) = \TL{\epsilon}(\cdot,0) - \theta_1\TL{\epsilon}(1,0) \in (H^2(0,1))^{M+1} \cap (H_0^1(0,1))^{M+1}$ and $v_t(\cdot,0) \in (H_0^1(0,1))^{M+1}$ hold (see \eqref{def_Tv}), in which the boundary values vanish by \eqref{targetBC0}, $\TL{\epsilon}_t(0,0) = 0$. In \eqref{def_A_ext} the operators
	\begin{equation}\label{A0op}
		\mathcal{A}_0\begin{bmatrix} w_1 \\ w_2 \end{bmatrix} = \begin{bmatrix} w_2 \\ w_{1,\theta_1\theta_1} - Q(\theta_1)w_1 - \lambda w_2 \end{bmatrix}, \quad \mathcal{D}(\mathcal{A}_0) = \big((H^2(0,1))^{M+1} \cap (H_0^1(0,1))^{M+1}\big) \times (H_0^1(0,1))^{M+1}
	\end{equation}
	and the bounded operator $\mathcal{B} = \col{0,\mathcal{F}(\theta_1)}$ are used. Consider the decomposition $\mathcal{A}_0 = \mathcal{A}_1 + \mathcal{P}$, in which 
	\begin{equation}\label{def_A_1}
		\mathcal{A}_1 = \big[\begin{smallmatrix} 0 & I \\ \text{d}_{\theta_1}^2 & 0 \end{smallmatrix}\big], \quad \mathcal{D}(\mathcal{A}_1) = \mathcal{D}(\mathcal{A}_0) \subset \mathcal{H}
	\end{equation}
	is closed and generates a $C_0$-semigroup on $\mathcal{H}$ (see \cite[Ex.~3.2.16]{curtain_introduction_2020}). The perturbation $\mathcal{P}(\theta_1) = \big[\begin{smallmatrix} 0 & 0 \\ -Q(\theta_1) & -\lambda I \end{smallmatrix}\big]$ is a bounded operator. Thus, by the bounded perturbation theorem in \cite[Sec.~III.1, Thm.~1.3]{engel_one-parameter_2008}, $\mathcal{A}_0$ is also closed on $\mathcal{D}(\mathcal{A}_0)$ and generates a $C_0$-semigroup on $\mathcal{H}$. Moreover, the matrix $A_\eta \in \rset^{4(M+1)\times 4(M+1)}$ in \eqref{def_A_ext} is a bounded operator and hence generates the uniformly continuous $C_0$-semigroup $\e^{A_\eta t}$ on $\rset^{4(M+1)}$. Since $\mathcal{A}_{\mathrm{ext}}$ is the upper block-triangular operator formed by the diagonal generators $\mathcal{A}_0$ and $A_\eta$ coupled through the bounded operator $\mathcal{B}$, the result \cite[Lem.~5.3.2]{curtain_introduction_2020} implies that $\mathcal{A}_{\mathrm{ext}}$ generates a $C_0$-semigroup on $\mathbb{X} = \mathcal{H} \times \rset^{4(M+1)}$. Therefore, the IVP for target system \eqref{targetSystem} is well-posed and the next step is to verify the exponential stability of the $C_0$-semigroup related to $\mathcal{A}_{\mathrm{ext}}$, which in the following is divided into two separate steps.

	\emph{Step 3 (exponential stability of the $C_0$-semigroup w.r.t. $\mathcal{A}_0$).} In order to verify the exponential stability of the $C_0$-semigroup related to $\mathcal{A}_0$, consider the Lyapunov functional
	\begin{equation}\label{lyapunov}
		V(t) = V_E(t) + \rho V_F(t), \quad \rho > 0,
	\end{equation}
	with
	\begin{equation}\label{lyap}
		V_E = \int_0^1\!\big(\|v_t\|^2 + \|v_{\theta_1}\|^2 + v\t Pv\big)\,\d\theta_1, \qquad V_F = \int_0^1\! v\t v_t\,\d\theta_1.
	\end{equation}
	In view of $\beta > C_\beta > \lambda_{\max}(F_{\sup}^{\mathrm{sym}})$ (see \eqref{C_beta}), the matrix
	\begin{equation}\label{def_P}
		P = \beta I - F_{\sup}^{\mathrm{sym}},
	\end{equation}
	in \eqref{lyap} is positive definite, i.e., it has the minimum eigenvalue 
	\begin{equation}\label{lambda_min1}
		\lambda_{\min}(P) = \beta - \lambda_{\max}(F_{\sup}^{\mathrm{sym}}) > 0,	
	\end{equation}
	which is used subsequently.

	To show that the Lyapunov functional \eqref{lyapunov} is positive definite, observe that $V_E \ge 0$ by construction. Thus, $V \ge 0$ is ensured by $\rho |V_F| \le V_E$, which can be demonstrated using the Cauchy--Schwarz and Young inequalities together with $v\t Pv \geq \lambda_{\min}(P)\|v\|^2$, to get
	\begin{align}\label{VFbound}
		V_F \le |V_F| \leq{}& \int_0^1\!\|v\|\,\|v_t\|\,\d\theta_1 \leq \tfrac{1}{2}\!\int_0^1\!\big(\|v\|^2 + \|v_t\|^2\big)\,\d\theta_1 \leq \tfrac{1}{2}\!\int_0^1\!\big((\lambda_{\min}(P))^{-1} v^\top P v + \|v_t\|^2 + \|v_{\theta_1}\|^2\big)\,\d\theta_1 \nonumber\\
		\leq{}& \underbrace{\tfrac{1}{2}\big(1 + (\lambda_{\min}(P))^{-1}\big)}_{\kappa_F}V_E.
	\end{align}
	The free parameter $\rho > 0$ in \eqref{lyapunov} is now fixed to 
	\begin{equation}\label{rho_kappa}
		\rho < 1/\kappa_F	
	\end{equation}
	so that $1 - \rho\kappa_F > 0$. Although $V_F$ may take negative values, a lower bound follows from \eqref{VFbound} since $V_F \geq -|V_F|$ and $|V_F| \leq \kappa_F V_E$ together with $V_E \geq 0$ yields
	\begin{equation}\label{VF_lower}
		V_F \geq -|V_F| \geq -\kappa_F V_E .
	\end{equation}
	Multiplying \eqref{VF_lower} by $\rho > 0$ gives $\rho V_F \geq -\rho\kappa_F V_E$, so that with $V_E = \|w\|_{\mathcal{H}}^2 + \int_0^1 v\t Pv\,\d\theta_1 \geq \|w\|_{\mathcal{H}}^2$ (as $v\t Pv \geq 0$) and $1 - \rho\kappa_F > 0$ the positive definiteness
	\begin{equation}\label{V_pos_def}
		V = V_E + \rho V_F \geq V_E - \rho\kappa_F V_E = (1 - \rho\kappa_F)V_E \geq (1 - \rho\kappa_F)\|w\|_{\mathcal{H}}^2 \geq 0 
	\end{equation}
	is assured. Consequently, $V = 0$ if and only if $w = 0$. 
	
	Next, it will be shown that $V(t)$ decays exponentially. To this end, \eqref{lyap} is differentiated along the solutions of $v_{tt} = v_{\theta_1\theta_1} - \lambda v_t - Q(\theta_1)v$ and \eqref{lifted_bc0}, \eqref{lifted_bc1}. Integrating by parts, whereby the boundary terms vanish since $v(0)=v(1)=0$ imply $v_t(0)=v_t(1)=0$, and cancelling equal terms gives
	\begin{align}
		\dot{V}_E ={}& \!\int_0^1\! \big(-2\lambda\|v_t\|^2 + \, 2v_t\t M(\theta_1)v\big)\,\d\theta_1 \label{VEdot}\\
		\dot{V}_F ={}& \int_0^1\!\big(\|v_t\|^2\, - \,\|v_{\theta_1}\|^2\, - \, \lambda v\t v_t\, - \, v\t Q^{\mathrm{sym}}(\theta_1)v\big)\,\d\theta_1 \label{VFdot}
	\end{align}
	with the symmetric part $Q^{\mathrm{sym}}(\theta_1) = \tfrac{1}{2}(Q(\theta_1)+Q\t(\theta_1)) = \beta I - F^{\mathrm{sym}}(\theta_1)$ of $Q$, where $F^{\mathrm{sym}}(\theta_1) = \tfrac{1}{2}(F(\theta_1)+F\t(\theta_1))$, and $M(\theta_1) = P - Q(\theta_1) = F(\theta_1) - F_{\sup}^{\mathrm{sym}}$ (where \eqref{def_P} is used), which satisfies $\|M(\theta_1)\|_2 \leq \kappa$ by definition of $\kappa$ (see \eqref{def_kappa}). Computing $\dot{V} = \dot{V}_E + \rho\dot{V}_F$ yields
	\begin{equation}\label{Vdot_raw}
		\dot{V} = \!\int_0^1\!\big(-(2\lambda-\rho)\|v_t\|^2 \, - \, \rho\|v_{\theta_1}\|^2 \, - \, \rho v\t Q^{\mathrm{sym}}(\theta_1)v \, + \, 2v_t\t M(\theta_1)v \, - \, \rho\lambda v\t v_t\big) \, \d\theta_1.
	\end{equation}
	The two cross terms are estimated pointwise by Cauchy--Schwarz, $|v_t\t M(\theta_1)v| \leq \kappa\|v_t\|\,\|v\|$ and $|v\t v_t| \leq \|v\|\,\|v_t\|$, and split by the weighted Young inequality to give
	\begin{subequations}\label{young}
		\begin{align}
			2\!\int_0^1\!|v_t\t Mv| \,\d\theta_1 \leq{}& 2\!\int_0^1\!\kappa\|v_t\|\,\|v\| \,\d\theta_1 \leq \!\int_0^1\!\big(\alpha_1\|v_t\|^2 + \frac{\kappa^2}{\alpha_1}\|v\|^2\big) \, \d\theta_1\\ 
			\rho\lambda\!\int_0^1\!|v\t v_t| \, \d\theta_1 \leq{}& \rho\lambda\!\int_0^1\!\|v\|\,\|v_t\| \, \d\theta_1 \leq \!\int_0^1\!\big(\alpha_2\|v_t\|^2 + \frac{(\rho\lambda)^2}{4\alpha_2}\|v\|^2\big) \, \d\theta_1
		\end{align}
	\end{subequations}
	with free parameters $\alpha_1,\alpha_2 > 0$ to be defined subsequently. Consider $v\t Q^{\mathrm{sym}}(\theta_1)v$ with $Q^{\mathrm{sym}}(\theta_1) = \beta I - F^{\mathrm{sym}}(\theta_1)$. Since the off-diagonal entries of $F(\theta_1)$ are independent of $\theta_1$, the difference $F_{\sup}^{\mathrm{sym}} - F^{\mathrm{sym}}(\theta_1)$ is diagonal with nonnegative entries, i.e., $F^{\mathrm{sym}}(\theta_1) \preceq F_{\sup}^{\mathrm{sym}}$ holds. Hence, a lower bound of $v\t Q^{\mathrm{sym}}(\theta_1)v$ follows from \eqref{lambda_min1} as
	\begin{equation}\label{Qs_floor}
		v\t Q^{\mathrm{sym}}(\theta_1)v = \beta\|v\|^2 - v\t F^{\mathrm{sym}}(\theta_1) v \geq \big(\beta - \lambda_{\max}(F_{\sup}^{\mathrm{sym}})\big)\|v\|^2 = \lambda_{\min}(P)\|v\|^2 \geq 0 .
	\end{equation}
	Substituting \eqref{young} and \eqref{Qs_floor} into \eqref{Vdot_raw} yields
	\begin{equation}\label{Vdot}
		\dot{V} \leq -c_1\!\int_0^1\!\|v_t\|^2\,\d\theta_1 - \rho\!\int_0^1\!\|v_{\theta_1}\|^2\,\d\theta_1 - c_2\!\int_0^1\!\|v\|^2\,\d\theta_1
	\end{equation}
	with 
	\begin{subequations}\label{c_1_c_2}
		\begin{align}
			c_1 ={}& 2\lambda - \rho - \alpha_1 - \alpha_2 \label{c_1}\\
			c_2 ={}& \rho\, \lambda_{\min}(P) - \kappa^2/\alpha_1 - (\rho\lambda)^2/(4\alpha_2). \label{c_2}
		\end{align}
	\end{subequations}
	To further estimate \eqref{Vdot}, $c_1, c_2 > 0$ have to hold. Choosing $\alpha_2 = \rho\lambda/2$ in \eqref{c_2} and solving for $\alpha_1$ gives
	\begin{equation}\label{alpha_1}
		\alpha_1 > \kappa^2/[\rho(\lambda_{\min}(P) - \lambda/2)],
	\end{equation}
	provided 
	\begin{equation}\label{lambda_min2}
		\lambda_{\min}(P) > \lambda/2	
	\end{equation}
	holds. Inserting \eqref{alpha_1} and $\alpha_2$ into the constraint $c_1 > 0$ (see \eqref{c_1}) yields after a short rearrangement
	\begin{equation}\label{f_rho}
		\kappa^2 < \underbrace{(\lambda_{\min}(P) - \tfrac{\lambda}{2})(2\lambda\rho - \rho^2\big(1 + \tfrac{\lambda}{2}\big))}_{f(\rho)}.
	\end{equation}
	In view of \eqref{f_rho}, the parameter $\rho$ in \eqref{lyapunov} should be chosen so as to maximize $f(\rho)$, which yields the maximizer  
	\begin{equation}\label{rho_star}
		\rho^\star = \lambda/(1+\lambda/2).	
	\end{equation}
	Then, the coefficients \eqref{c_1_c_2} are strictly positive whenever \eqref{alpha_1} and
	\begin{equation}\label{Kcondition}
		\kappa^2 < \frac{\lambda^2(\lambda_{\min}(P) - \lambda/2)}{1 + \lambda/2}
	\end{equation}
	hold, obtained by inserting $\rho^\star$ from \eqref{rho_star} into \eqref{f_rho}.

	In the following it is shown that \eqref{Kcondition} can always be fulfilled by choosing $\lambda$ and $\beta$ of the target system \eqref{targetSystem} accordingly. To this end, \eqref{Kcondition} is first solved for $\lambda_{\min}(P)$, which yields the equivalent condition
	\begin{equation}\label{lmin_condition}
		\lambda_{\min}(P) > \frac{\lambda}{2} + \frac{\kappa^2(1+\lambda/2)}{\lambda^2} .
	\end{equation}
	Inserting $\lambda_{\min}(P) = \beta - \lambda_{\max}(F_{\sup}^{\mathrm{sym}})$ from \eqref{def_P} into \eqref{lmin_condition} turns the latter into an explicit lower bound on $\beta$,
	\begin{equation}\label{beta_condition}
		\beta > \lambda_{\max}(F_{\sup}^{\mathrm{sym}}) + \frac{\lambda}{2} + \frac{\kappa^2(1+\lambda/2)}{\lambda^2} = C_\beta ,
	\end{equation}
	which is precisely the assumption $\beta > C_\beta$ of Theorem~\ref{thm:stability} with $C_\beta$ from \eqref{C_beta}. Since $\kappa < \infty$ by \eqref{def_kappa}, the bound $C_\beta$ is finite for every fixed $\lambda > 0$, so \eqref{beta_condition}, and thus \eqref{Kcondition}, is met by any sufficiently large $\beta$. 

	It remains to verify the two auxiliary conditions used above, namely $\lambda_{\min}(P) > \lambda/2$ (see \eqref{lambda_min2}) and $\rho^\star < 1/\kappa_F$ (see \eqref{rho_kappa}). The first condition is guaranteed to hold by inserting $\beta > C_\beta$ and $C_\beta > \lambda_{\max}(F_{\sup}^{\mathrm{sym}}) + \frac{\lambda}{2}$, both from \eqref{beta_condition}, into \eqref{lambda_min1} yielding
	\begin{equation}\label{lambda_min3}
		\lambda_{\min}(P) = \beta - \lambda_{\max}(F_{\sup}^{\mathrm{sym}}) > C_\beta - \lambda_{\max}(F_{\sup}^{\mathrm{sym}}) > \lambda_{\max}(F_{\sup}^{\mathrm{sym}}) + \lambda/2 -\lambda_{\max}(F_{\sup}^{\mathrm{sym}}) = \lambda/2.	
	\end{equation}
	The second condition $\rho^\star < 1/\kappa_F$ is verified by inserting $\rho^\star = 2\lambda/(2+\lambda)$ (see \eqref{rho_star}) and $\kappa_F = \tfrac{1}{2}(1 + (\lambda_{\min}(P))^{-1})$ from \eqref{VFbound}, which gives
	\begin{equation}\label{rho_admissible}
		 \frac{2\lambda}{2+\lambda} < \frac{2\lambda_{\min}(P)}{\lambda_{\min}(P)+1} 
	\end{equation}
	and after a rearrangement
	\begin{equation}
		\lambda < 2\lambda_{\min}(P),
	\end{equation}
	which is satisfied by \eqref{lambda_min3}.
	
	The exponential decay of $V$ now follows in two steps.

	\emph{(i): } With $V_o = \int_0^1\big(\|v_t\|^2 + \|v_{\theta_1}\|^2 + \|v\|^2\big)\,\d\theta_1$, one obtains for \eqref{Vdot}
	\begin{equation}\label{Vdot_diss}
		\dot{V} \leq -\!\int_0^1\!\big(c_1\|v_t\|^2 + \rho\|v_{\theta_1}\|^2 + c_2\|v\|^2\big)\,\d\theta_1 \leq -c_{\min}\,V_o,
	\end{equation}
	with $c_{\min} = \min(c_1,c_2,\rho) > 0$. Consider \eqref{lyap} and $v\t Pv \leq \lambda_{\max}(P)\|v\|^2$ yielding 
	\begin{equation}\label{VE_upper}
		V_E = \int_0^1\!\big(\|v_t\|^2 + \|v_{\theta_1}\|^2 + v\t Pv\big)\,\d\theta_1 \leq \max\big(1,\lambda_{\max}(P)\big)\!\int_0^1\!\big(\|v_t\|^2 + \|v_{\theta_1}\|^2 + \|v\|^2\big)\,\d\theta_1 = \max\big(1,\lambda_{\max}(P)\big)\,V_o.
	\end{equation}
	Together with $V \leq (1+\rho\kappa_F)V_E$, which follows from $\rho V_F \leq \rho|V_F| \leq \rho\kappa_F V_E$ by \eqref{VFbound}, this yields
	\begin{equation}\label{V_upper}
		V \leq c_V\,V_o, \qquad c_V = (1+\rho\kappa_F)\max\big(1,\lambda_{\max}(P)\big).
	\end{equation}

	\emph{(ii): } Substituting $V_o \geq V/c_V$ (see \eqref{V_upper}) into \eqref{Vdot_diss} leads to
	\begin{equation}\label{diffineq}
		\dot{V} \leq -c_{\min}\,V_o \leq -\frac{c_{\min}}{c_V}\,V = -2\alpha_0\,V, \qquad \alpha_0 = \frac{c_{\min}}{2c_V} > 0.
	\end{equation}
	Integrating \eqref{diffineq} gives
	\begin{equation}\label{V_gronwall}
		V(t) \leq V(0)\,\e^{-2\alpha_0 t}, \qquad t \geq 0.
	\end{equation}
	To transfer this decay to the state norm $\|w\|_{\mathcal{H}}$, the norm equivalence of $V$ and $\|w\|_{\mathcal{H}}$ is used. Its lower bound $(1-\rho\kappa_F)\|w\|_{\mathcal{H}}^2 \leq V$ is provided by \eqref{V_pos_def}, while the upper bound follows from $V \leq (1+\rho\kappa_F)V_E$ (by \eqref{VFbound}). Using the estimate $v\t Pv \leq \lambda_{\max}(P)\|v\|^2$ and the Poincaré inequality $\int_0^1\|v\|^2\,\mathrm{d}\theta_1 \leq 4\!\int_0^1\|v_{\theta_1}\|^2\,\mathrm{d}\theta_1$ (see \cite[Lem.~2.1]{krstic_boundary_2008}) gives
	\begin{align}\label{Vequiv}
		V(t) \leq{}& (1+\rho\kappa_F)V_E \leq (1+\rho\kappa_F)\int_0^1\!\big(\|v_t\|^2 + \|v_{\theta_1}\|^2 + \lambda_{\max}(P) \|v\|^2\big)\,\d\theta_1 \nonumber\\
		\leq{}& (1+\rho\kappa_F)\int_0^1\!\big(\|v_t\|^2 + (1 + 4\lambda_{\max}(P)) \|v_{\theta_1}\|^2\big)\,\d\theta_1 \leq (1+\rho\kappa_F)(1 + 4\lambda_{\max}(P))\|w\|_{\mathcal{H}}^2.
	\end{align}
	Inserting \eqref{V_pos_def} for $V(t)$ and \eqref{Vequiv} for $V(0)$ in \eqref{V_gronwall} yields
	\begin{equation}\label{decay_squared}
		(1-\rho\kappa_F)\|w(t)\|_{\mathcal{H}}^2 \leq V(t) \leq V(0)\,\e^{-2\alpha_0 t} \leq (1+\rho\kappa_F)(1 + 4\lambda_{\max}(P))\|w(0)\|_{\mathcal{H}}^2\,\e^{-2\alpha_0 t}.
	\end{equation}
	Taking square roots gives
	\begin{equation}\label{A0decay}
		\|w(t)\|_{\mathcal{H}} \leq \sqrt{\frac{(1+\rho\kappa_F)(1 + 4\lambda_{\max}(P))}{1-\rho\kappa_F}}\;\e^{-\alpha_0 t}\|w(0)\|_{\mathcal{H}}, \quad t \geq 0,
	\end{equation}
	so that $\mathcal{A}_0$ generates an exponentially stable $C_0$-semigroup with growth bound $\omega_0(\mathcal{A}_0) \leq -\alpha_0 < 0$.

	\emph{Step 4 (exponential stability of the $C_0$-semigroup related to $\mathcal{A}_{\mathrm{ext}}$).} The generator $\mathcal{A}_{\mathrm{ext}} = \big[\begin{smallmatrix} \mathcal{A}_0 & \mathcal{B} \\ 0 & A_\eta \end{smallmatrix}\big]$ is block-triangular with $\mathcal{A}_0$ exponentially stable (Step 3), $A_\eta$ Hurwitz (Step 1) and $\mathcal{B}$ bounded. Thus, \cite[Lem.~A.3-3]{harkort_early-lumping_2014} applies and yields
	\begin{equation}\label{chi_decay}
		\underbrace{\sqrt{\|w(t)\|_{\mathcal{H}}^2 + \|\eta(t)\|^2}}_{\|\chi(t)\|} \leq \OL{c}_0\,\e^{-\alpha_{\text{cl}} t}\underbrace{\sqrt{\|w(0)\|_{\mathcal{H}}^2 + \|\eta(0)\|^2}}_{\|\chi(0)\|}, \qquad \alpha_{\text{cl}} = \min(\alpha_0,\alpha_\eta),
	\end{equation}
	with a constant $\OL{c}_0 \geq 1$ and $\alpha_\eta$ from \eqref{alpha_eta}.

	\emph{Step 5 (bounded invertibility of $\mathcal{T}_v$).} In Step 2 the transformation $\mathcal{T}_v : \TL{x} \mapsto \chi = \col{w,\eta}$ (see \eqref{def_Tv}) with $w = \col{v,v_t}$ and $\eta$ from \eqref{eta_def} is used. In the following, its boundedness and bounded invertibility are shown. Differentiating \eqref{def_Tv} w.r.t.\ time and $\theta$ (the subscript of $\theta_1$ is dropped) yields 
	\begin{equation}\label{v_theta_n_v_dot}
		v_t = \TL{\epsilon}_t - \theta\TL{\epsilon}_t(1) \quad \text{and} \quad  v_\theta = \TL{\epsilon}_\theta - \TL{\epsilon}(1).
	\end{equation}
	Thereby, $v(0) = v(1) = 0$ holds, i.e.\ $w \in \mathcal{H}$. Hence, inserting \eqref{v_theta_n_v_dot} as well as applying \eqref{inner}, \eqref{eta_def} and $\|\theta\|_{L_2} = \Big(\int_0^1\!\!\theta^2\d\theta\Big)^{1/2} = 3^{-1/2}$ gives
	\begin{align}\label{Tl_bound}
		\|\chi\|^2 ={}& \|w\|_{\mathcal{H}}^2 + \|\eta\|^2 = \|v_\theta\|_{L_2}^2 + \|v_t\|_{L_2}^2 + \|z\|^2 + \|\TL{\epsilon}(1)\|^2 + \|\TL{\epsilon}_t(1)\|^2 \nonumber\\
		\leq{}& 2\|\TL{\epsilon}_\theta\|_{L_2}^2 + 2\|\TL{\epsilon}(1)\|^2 + 2\|\TL{\epsilon}_t\|_{L_2}^2 + \tfrac{2}{3}\|\TL{\epsilon}_t(1)\|^2 + \|z\|^2 + \|\TL{\epsilon}(1)\|^2 + \|\TL{\epsilon}_t(1)\|^2 \nonumber\\
		={}& 2\|\TL{\epsilon}_\theta\|_{L_2}^2 + 2\|\TL{\epsilon}_t\|_{L_2}^2 + 3\|\TL{\epsilon}(1)\|^2 + \tfrac{5}{3}\|\TL{\epsilon}_t(1)\|^2 + \|z\|^2 \leq 3\|\TL{x}\|^2
	\end{align}
	with $\|\TL{x}\|$ from \eqref{target_norm}, in which the inequality $(a+b)^2 \leq 2a^2 + 2b^2$, $a, b \in \rset$, following from $0 \leq (a-b)^2 = a^2 + b^2 - 2ab = 2a^2 + 2b^2 - (a+b)^2$, has been used. Conversely, solving $v = \TL{\epsilon} - \theta\TL{\epsilon}(1)$ for $\TL{\epsilon}$ yields the inverse $\mathcal{T}_v^{-1} : \chi \mapsto \TL{x}$ defined by $\TL{\epsilon} = v + \theta\eta^2$ with $\eta^2 = \TL{\epsilon}(1)$ from \eqref{eta_def}, implying $\TL{\epsilon}_\theta = v_\theta + \eta^2$ and $\TL{\epsilon}_t = v_t + \theta\eta^3$. Repeating the estimates of \eqref{Tl_bound} with the roles of $\TL{x}$ and $\chi$ interchanged yields 
	\begin{equation}\label{Tl_other_bound}
		\|\TL{x}\|^2 \leq 3\|\chi\|^2 .	
	\end{equation}
	Consequently, applying the estimates \eqref{Tl_bound}, \eqref{Tl_other_bound} to $\chi(t) = \mathcal{T}_v\TL{x}(t)$ and to $\chi(0) = \mathcal{T}_v\TL{x}(0)$ in \eqref{chi_decay} results in
	\begin{equation}\label{target_decay_transfer}
		\|\TL{x}(t)\| \leq \sqrt{3}\,\|\chi(t)\| \leq \sqrt{3}\,\OL{c}_0\,\e^{-\alpha_{\text{cl}} t}\|\chi(0)\| \leq \underbrace{3\OL{c}_0}_{\TL{M}}\,\e^{-\alpha_{\text{cl}} t}\,\|\TL{x}(0)\|, \qquad t \geq 0,
	\end{equation}
	i.e., the assertion \eqref{target_bound} with the decay rate $\alpha_{\text{cl}} = \min(\alpha_0,\alpha_\eta)$ and $\TL{M} = 3\OL{c}_0 \geq 1$. In particular, $\mathcal{T}_v$ is a boundedly invertible transformation, so that the target system \eqref{targetSystem} inherits the well-posedness of the abstract Cauchy problem established in Step 2.
\end{appendixproof}

\proofsection{Theorem}{thm:obsvConv}{app:obsvConv}
\setcounter{equation}{0}
\begin{appendixproof}
	The proof proceeds along the lines of the proof of Lemma \ref{lem:targetstability}, applied to the observer error target system \eqref{targetObsv}, which is mapped into the observer error dynamics \eqref{obsError} by the boundedly invertible backstepping transformation \eqref{backsteppingObsv}. In contrast to \eqref{targetSystem}, both boundaries of \eqref{targetObsv} are homogeneous, so that no homogenization is required.

	\emph{Step 1 (autonomous exosystem error).} Since $\TL{A}_\chi = A_\chi - L_\chi C_\chi$ is Hurwitz by assumption, the exosystem error dynamics \eqref{targetObsvODE} are exponentially stable with the decay rate
	\begin{equation}\label{alpha_chi}
		\alpha_\chi = -\max_{\lambda \in \sigma(\TL{A}_\chi)}\operatorname{Re}\lambda > 0.
	\end{equation}

	\emph{Step 2 (abstract Cauchy formulation).} Introducing $w = \col{w_1,w_2} = \col{\TL{\en},\TL{\en}_t}$, the target system \eqref{targetObsv} is considered in the Hilbert space $\mathcal{H} = (H_0^1(0,1))^{M+1} \times (L_2(0,1))^{M+1}$ with the inner product \eqref{inner}. Then, with the extended state 
	\begin{equation}\label{chi_o_def}
		\chi_o = \col{w,e_\chi} \in \mathbb{X}_{o,2} = \mathcal{H} \times \rset^{4(M+1)+n_d},
	\end{equation}
	it takes the form of the abstract Cauchy problem $\dot{\chi}_o = \mathcal{A}_{\mathrm{ext}}^o\chi_o$, $t \geq 0$, $\chi_o(0) \in \mathcal{D}(\mathcal{A}_{\mathrm{ext}}^o)$, with the block-triangular operator
	\begin{equation}\label{Aexto}
		\mathcal{A}_{\mathrm{ext}}^o = \begin{bmatrix} \mathcal{A}_0^o & \mathcal{B}_o \\ 0 & \TL{A}_\chi \end{bmatrix}, \qquad \mathcal{A}_0^o\begin{bmatrix} w_1 \\ w_2 \end{bmatrix} = \begin{bmatrix} w_2 \\ w_{1,\theta_1\theta_1} - Q_o(\theta_1)w_1 - \lambda_o w_2 \end{bmatrix}.
	\end{equation}
	Therein $\mathcal{B}_o = \col{0,\Psi(\theta_1)}$ and $Q_o(\theta_1) = \beta_o I - F(\theta_1)$ are bounded operators and $\mathcal{A}_0^o$ is defined on $\mathcal{D}(\mathcal{A}_0^o) = \big((H^2(0,1))^{M+1} \cap (H_0^1(0,1))^{M+1}\big) \times (H_0^1(0,1))^{M+1}$. As in Step 2 of the proof of Lemma \ref{lem:targetstability}, the operator $\mathcal{A}_0^o$ generates a $C_0$-semigroup on $\mathcal{H}$, since it results from the closed operator $\mathcal{A}_1$ (see \eqref{def_A_1}) by a bounded perturbation, whereas the matrix $\TL{A}_\chi$ generates a semigroup $\e^{\TL{A}_\chi t}$ on $\rset^{4(M+1)+n_d}$. Since the operator $\mathcal{B}_o$ is bounded, \cite[Lem.~5.3.2]{curtain_introduction_2020} implies that $\mathcal{A}_{\mathrm{ext}}^o$ also generates a $C_0$-semigroup on $\mathbb{X}_{o,2}$. Hence, the target system \eqref{targetObsv} is well-posed, whereas the exponential stability of the resulting $C_0$-semigroup is verified in the next two steps.

	\emph{Step 3 (exponential stability of the $C_0$-semigroup w.r.t. $\mathcal{A}_0^o$).} Consider the Lyapunov functional
	\begin{equation}\label{lyapunovObsv}
		V_o = \int_0^1\!\big(\|w_{1,t}\|^2 + \|w_{1,\theta_1}\|^2 + w_1\t P_o w_1\big)\,\d\theta_1 + \rho\!\int_0^1\! w_1\t w_{1,t}\,\d\theta_1, \qquad \rho > 0,
	\end{equation}
	with $P_o = \beta_o I - F_{\sup}^{\mathrm{sym}}$. Since \eqref{targetObsvPDE} coincides with \eqref{targetPDE} up to the substitution $\lambda,\beta \to \lambda_o,\beta_o$, the assumption $\beta_o > C_{\beta,o}$ in \eqref{C_beta_o} renders $P_o$ positive definite and $F(\theta_1) - \beta_o I$ uniformly negative definite. Therefore, repeating the estimates of Step 3 in the proof of Lemma \ref{lem:targetstability} shows that $V_o$ is positive definite and decays exponentially, so that $\mathcal{A}_0^o$ generates an exponentially stable $C_0$-semigroup with the growth bound $\omega_0(\mathcal{A}_0^o) \leq -\alpha_0^o < 0$. Since these estimates differ from those in Step 3 only by the substitution $\lambda,\beta \to \lambda_o,\beta_o$, they are omitted.

	\emph{Step 4 (exponential stability of the $C_0$-semigroup w.r.t.\ $\mathcal{A}_{\mathrm{ext}}^o$).} The generator $\mathcal{A}_{\mathrm{ext}}^o$ in \eqref{Aexto} is block-triangular with the exponentially stable $C_0$-semigroup generated by $\mathcal{A}_0^o$ (see Step 3). Furthermore,  $\TL{A}_\chi$ was shown to be Hurwitz in Step 1 and $\mathcal{B}_o$ is a bounded operator. Thus, \cite[Lem.~A.3-3]{harkort_early-lumping_2014} applies and yields
	\begin{equation}\label{chi_decay_o}
		\sqrt{\|w(t)\|_{\mathcal{H}}^2 + \|e_\chi(t)\|^2} \leq \OL{c}_o\,\e^{-\alpha_o t}\sqrt{\|w(0)\|_{\mathcal{H}}^2 + \|e_\chi(0)\|^2}, \qquad \alpha_o = \min(\alpha_0^o,\alpha_\chi),
	\end{equation}
	with a constant $\OL{c}_o \geq 1$ and $\alpha_\chi$ from \eqref{alpha_chi}.

	\emph{Step 5 (norm equivalence).} In view of $w = \col{\TL{\en},\TL{\en}_t}$ and the inner product \eqref{inner}, the norm in \eqref{chi_decay_o} reads $\sqrt{\|w\|_{\mathcal{H}}^2 + \|e_\chi\|^2} = \big(\|\TL{\en}_{\theta_1}\|_{L_2}^2 + \|\TL{\en}_t\|_{L_2}^2 + \|e_\chi\|^2\big)^{1/2} = \|\TL{\en}_o\|_o$, i.e., it coincides with the norm \eqref{obsv_norm} evaluated for the target system state $\TL{\en}_o = \col{\TL{\en},\TL{\en}_t,e_\chi}$ instead of $\en_o$. Since \eqref{backsteppingObsv} exhibits the same structure as the inverse backstepping transformation \eqref{inv_backstepping}, the usual estimates for Volterra integral transformations with $C^2$-kernels (see \cite[Sec.~3.3]{smyshlyaev_boundary_2010} and \cite{krstic_boundary_2008}) result in $\|\en_o\|_o \leq c_o\,\|\TL{\en}_o\|_o$ with a constant $c_o > 0$. Therein, no boundary values have to be estimated, since $\|\en_o\|_o$ contains none and the inequality $\|u\|_{L_2} \leq \|u_{\theta_1}\|_{L_2}$, which holds for $u \in (H^1(0,1))^{M+1}$ with $u(0) = 0$ by the Cauchy--Schwarz inequality, applies to $\en$ as well as $\TL{\en}$ in view of \eqref{obsError_bc} and \eqref{targetObsvBC}. The reverse estimate $\|\TL{\en}_o\|_o \leq c_o'\,\|\en_o\|_o$ with a constant $c_o' > 0$ follows in the same way from the inverse of \eqref{backsteppingObsv}, which is obtained by interchanging the roles of \eqref{obsError} and \eqref{targetObsv} as for \eqref{inv_backstepping}. Consequently, applying both estimates to \eqref{chi_decay_o} verifies \eqref{obsv_bound} with the decay rate $\alpha_o$ and $M_o = c_oc_o'\OL{c}_o \geq 1$. In particular, $\en$ and $e_\chi$ decay exponentially, which establishes the exponential convergence of the estimates $\hat{\varphi}$ and $\hat{v}_d$ to $\varphi$ and $v_d$.
\end{appendixproof}

\proofsection{Theorem}{thm:coopConv}{app:coopConv}
\setcounter{equation}{0}
\begin{appendixproof}
	The proof proceeds in three steps. First, the error system \eqref{coopSigErr} is decomposed into decoupled modal ODEs by expanding the error $e_{\omega}$ w.r.t.\ the orthonormal basis provided by Lemma \ref{lem:coopSpectrum}. Then, the solutions of the latter are estimated. Finally, the modal estimates are combined into an $L_2$-estimate for $e_{\omega}$, which verifies the well-posedness of \eqref{coopSigErr} and the decay \eqref{coopDecay}.

	\emph{Step 1 (modal decomposition).} By Lemma \ref{lem:coopSpectrum} the eigenfunctions $\phi_{mn}$ form an orthonormal basis of $L_2((0,1)^2)$. Hence, the error possesses the unique expansion $e_{\omega}(\theta,t) = \sum_{m=1}^{\infty}\sum_{n=0}^{\infty}\phi_{mn}(\theta)\eta_{mn}(t)$ with the coefficients $\eta_{mn}(t) \in \rset^{n_{\omega}}$, in which each $\phi_{mn}$ satisfies the homogeneous BCs \eqref{coopSigErr_bc1}, \eqref{coopSigErr_bc2} in view of \eqref{opDomain}. Inserting the expansion into \eqref{coopSigErr_pde} and making use of $\mathcal{A}_s\phi_{mn} = \lambda_{mn}\phi_{mn}$ yields $\sum_{m=1}^{\infty}\sum_{n=0}^{\infty}\phi_{mn}\dot{\eta}_{mn} = \sum_{m=1}^{\infty}\sum_{n=0}^{\infty}\phi_{mn}(S_{\omega} + \lambda_{mn}I)\eta_{mn}$. Consequently, comparing the coefficients w.r.t.\ the basis $\phi_{mn}$ results in the decoupled ODEs
	\begin{equation}\label{coopModalODE}
		\dot{\eta}_{mn}(t) = (S_{\omega} + \lambda_{mn}I)\eta_{mn}(t), \qquad \eta_{mn}(t) = \e^{\lambda_{mn}t}\e^{S_{\omega}t}\eta_{mn}(0), \quad m\geq 1, \,\, n \geq 0,
	\end{equation}
	where the commutativity of $\lambda_{mn}I$ with $S_{\omega}$ has been used.

	\emph{Step 2 (estimate of the modal coefficients).} In view of $S_{\omega} = \diag{S_L,S_d}$ with $\sigma(S_L),\sigma(S_d) \subset \text{j}\mathbb{R}$ (see \eqref{disturbanceModel}, \eqref{leaderModelAggregated}), all eigenvalues of $S_{\omega}$ lie on the imaginary axis. In order to bound $\|\e^{S_{\omega}t}\|$, consider the Jordan normal form
	\begin{equation}\label{jordanSw}
		S_{\omega} = T_{\omega}JT_{\omega}^{-1}, \qquad J = \diag{J_1,\ldots,J_r}, \qquad J_i = \nu_iI + N_i
	\end{equation}
	with the eigenvalues $\nu_i \in \sigma(S_{\omega})$ and the nilpotent matrices $N_i$ satisfying $N_i^{d_i} = 0$, in which $d_i$ is the size of the Jordan block $J_i$, $i = 1,\ldots,r$ (see \cite[Thm.~3.2]{teschl_ordinary_2012}). Since $\nu_iI$ commutes with $N_i$, the exponential series of each block in \eqref{jordanSw} terminates after $d_i$ terms, i.e.,
	\begin{equation}\label{expJordanBlock}
		\e^{J_it} = \e^{\nu_it}\sum_{k=0}^{d_i-1}\frac{t^k}{k!}N_i^k
	\end{equation}
	(see \cite[Sec.~3.1]{teschl_ordinary_2012}), in which $|\e^{\nu_it}| = 1$, $t \geq 0$, holds, because $\nu_i$ is imaginary. Hence, taking the norm of \eqref{expJordanBlock} and utilizing $t^k \leq 1 + t^d$, $k = 0,\ldots,d$, $t \geq 0$, with $d = \max_id_i - 1$, i.e., $d + 1$ is the size of the largest Jordan block of $S_{\omega}$, results in
	\begin{equation}\label{boundJordanBlock}
		\|\e^{J_it}\| \leq \sum_{k=0}^{d}\frac{t^k}{k!}\|N_i\|^k \leq (1 + t^d)\sum_{k=0}^{d}\frac{\|N_i\|^k}{k!}, \quad t \geq 0.
	\end{equation}
	In view of $\e^{S_{\omega}t} = T_{\omega}\e^{Jt}T_{\omega}^{-1}$ following from \eqref{jordanSw} and $\|\e^{Jt}\| = \max_i\|\e^{J_it}\|$, the estimate \eqref{boundJordanBlock} yields
	\begin{equation}\label{boundExpSw}
		\|\e^{S_{\omega}t}\| \leq M_0(1 + t^d), \quad t \geq 0, \qquad M_0 = \|T_{\omega}\|\|T_{\omega}^{-1}\|\max_i\sum_{k=0}^{d}\frac{\|N_i\|^k}{k!} \geq 1.
	\end{equation}
	Together with $\lambda_{mn} \leq \lambda_s < 0$ from \eqref{coopLargestEigen}, applying \eqref{boundExpSw} to the solution in \eqref{coopModalODE} gives
	\begin{equation}\label{coopModalBound}
		\|\eta_{mn}(t)\| \leq M_0(1 + t^d)\e^{\lambda_st}\|\eta_{mn}(0)\|, \quad t \geq 0.
	\end{equation}

	\emph{Step 3 (exponential stability).} In view of the orthonormality of the basis $\phi_{mn}$, Parseval's identity $\|e_{\omega}\|_{L_2}^2 = \sum_{m=1}^{\infty}\sum_{n=0}^{\infty}\|\eta_{mn}\|^2$ holds (see \cite[Def.~A.2.35]{curtain_introduction_2020}). Applying the latter to $e_{\omega}(t)$ and inserting \eqref{coopModalBound} yields
	\begin{equation}\label{coopParseval}
		\|e_{\omega}(t)\|_{L_2}^2 = \sum_{m=1}^{\infty}\sum_{n=0}^{\infty}\|\eta_{mn}(t)\|^2 \leq M_0^2(1 + t^d)^2\e^{2\lambda_st}\underbrace{\sum_{m=1}^{\infty}\sum_{n=0}^{\infty}\|\eta_{mn}(0)\|^2}_{=\, \|e_{\omega}(0)\|_{L_2}^2}, \quad t \geq 0,
	\end{equation}
	in which the remaining sum coincides with $\|e_{\omega}(0)\|_{L_2}^2$ by applying Parseval's identity to $e_{\omega}(0)$. Hence, taking the square root of \eqref{coopParseval} leads to
	\begin{equation}\label{coopL2Bound}
		\|e_{\omega}(t)\|_{L_2} \leq M_0(1 + t^d)\e^{-\alpha_st}\|e_{\omega}(0)\|_{L_2}, \quad t \geq 0,
	\end{equation}
	with $\alpha_s = -\lambda_s$. Finally, $(1 + t^d)\e^{-\alpha_st} \leq M'\e^{-\alpha_{\omega} t}$, $t \geq 0$, holds for every $\alpha_{\omega} < \alpha_s$ and an $M' \geq 1$, so that \eqref{coopDecay} follows from \eqref{coopL2Bound} with $M_{\omega} = M_0M'$.
\end{appendixproof}

\proofsection{Theorem}{thm:ofb_stability}{app:ofb_stability}
\setcounter{equation}{0}
\begin{appendixproof}
	The proof proceeds in three steps. First, the closed-loop system is represented as a cascade of the observer error dynamics perturbing the target system of Lemma \ref{lem:targetstability}. Then, the perturbations caused by the estimation errors are shown to be continuous and exponentially decaying inputs of the latter. Finally, the exponential decay of the closed-loop state follows from the variation of constants formula.

	\emph{Step 1 (cascade representation of the closed-loop system).} Applying the observer-based feedforward \eqref{ofb_dom}--\eqref{ofb_ode} to the continuum MAS \eqref{pdeMAS} followed by the Hopf--Cole-type transformation \eqref{hopfcole} and the semidiscretization of Section \ref{sec:tc_normalform} yields the \emph{perturbed tracking error system}
	\begin{subequations}\label{cl_pert}
		\begin{align}
			\epsilon_{tt}(\theta_1,t) ={}& \epsilon_{\theta_1\theta_1}(\theta_1,t) + A(\theta_1)\epsilon_t(\theta_1,t) + F(\theta_1)\epsilon(\theta_1,t) + d_\omega(\theta_1,t), && \theta_1 \in (0,1) \label{cl_pert_pde}\\
			\epsilon_{tt}(0,t) ={}& A_0\epsilon_t(0,t) + F_0\epsilon(0,t) + \bar{\bar{u}}(0,t) + \OL{G}_0P_dC_de_\chi(t) \label{cl_pert_bc0}\\
			\epsilon_{tt}(1,t) ={}& A_1\epsilon_t(1,t) + F_1\epsilon(1,t) + \bar{\bar{u}}(1,t) + \OL{G}_1P_dC_de_\chi(t). \label{cl_pert_bc1}
		\end{align}
	\end{subequations}
	Therein, $d_\omega(\theta_1,t) = \mathcal{M}[e_\omega(\cdot,t)](\theta_1)$, in which the linear operator $\mathcal{M}$ evaluates the Hopf-Cole transformed signal observer error on the grid lines $\theta_2 = \theta_2^k$, $k = 0,\ldots,M$, due to the semidiscretization.

	Therein, $\bar{\bar{u}}(0,t)$ and $\bar{\bar{u}}(1,t)$ are given by \eqref{ofb_u0} and \eqref{ofb_u1}, in which the estimates are expressed as $\hat{\epsilon} = \epsilon - \en$, $\hat{\epsilon}_t = \epsilon_t - \en_t$ and $\hat{z} = z - \TL{E}_0e_\chi$ with $\TL{E}_0 = \col{0,C_{v0}}$, $C_{v0} = [\,0\;\,I\;\,0\;\,0\;\,0\,] \in \rset^{(M+1)\times(4(M+1)+n_d)}$. Note that the position part of $\hat{z}$ contains no error, i.e., $P_1\hat{z} = P_1z$, due to the measurement $y_{m,1}(t) = \varphi(0,t)$ (see \eqref{obsvOutput}), whereas its velocity part uses the estimate $C_{v0}\hat{\chi}(t)$ of $\varphi_t(0,t) = C_{v0}\chi(t)$. Thus, simple calculations yield that the observer-based feedback \eqref{ofb_u1} is perturbed relative to the nominal feedback \eqref{feedback}, i.e.,
	\begin{equation}
		\bar{\bar{u}}(1,t) = \mathcal{K}\big[\hat{\OL{\epsilon}}(\cdot,t),\,\hat{\OL{\epsilon}}_t(\cdot,t),\,\hat{\OL{\epsilon}}_{\theta_1}(1,t),\,\hat{\OL{\epsilon}}_{\theta_1 t}(1,t),\,\hat{z}(t)\big] = \mathcal{K}\big[\OL{\epsilon}(\cdot,t),\,\OL{\epsilon}_t(\cdot,t),\,\OL{\epsilon}_{\theta_1}(1,t),\,\OL{\epsilon}_{\theta_1 t}(1,t),\,z(t)\big] - \mathcal{K}\big[\OL{\delta}_1,\,\OL{\delta}_2,\,\OL{\delta}_3,\,\OL{\delta}_4,\,\OL{\delta}_5\big]
	\end{equation}
	with
	\begin{equation}\label{step4_summary}
		\OL{\delta}_1 = \en, \quad \OL{\delta}_2 = \en_t - (1-\theta_1)C_{v0}e_\chi, \quad \OL{\delta}_3 = \en_{\theta_1}(1,t), \quad \OL{\delta}_4 = \en_{\theta_1 t}(1,t) + C_{v0}e_\chi, \quad \OL{\delta}_5 = \TL{E}_0e_\chi.
	\end{equation}
	Applying the homogenization transformation \eqref{homogenization} and the backstepping transformation \eqref{backstepping} leads to the \emph{final target system}
	\begin{subequations}\label{cl_target}
		\begin{align}
			\TL{\epsilon}_{tt}(\theta_1,t) ={}& \TL{\epsilon}_{\theta_1\theta_1}(\theta_1,t) - \lambda\TL{\epsilon}_t(\theta_1,t) + \big(F(\theta_1) - \beta I\big)\TL{\epsilon}(\theta_1,t) + \TL{R}(\theta_1)z(t) + \mathcal{P}[\OL{d},e_\chi](\theta_1,t), \quad \theta_1 \in (0,1) \label{cl_target_pde}\\
			\TL{\epsilon}(0,t) ={}& 0 \label{cl_target_bc0}\\
			\begin{split}
				\TL{\epsilon}_{tt}(1,t) ={}&-a_1\TL{\epsilon}_t(1,t)- b_1\TL{\epsilon}(1,t)
				+ H(1)\big(\OL{G}_1P_dC_de_\chi(t)- \mathcal{K}\big[\OL{\delta}_1,\OL{\delta}_2,\OL{\delta}_3,\OL{\delta}_4,\OL{\delta}_5\big]\big)\\
				&{}- \tint_0^1\big[K(1,\zeta_1) + S(1,\zeta_1)\big(A(\zeta_1) + a_1I\big)\big]
				\OL{d}(\zeta_1,t)\d\zeta_1- \tint_0^1 S(1,\zeta_1)\OL{d}_t(\zeta_1,t)\d\zeta_1\\
				&{}- \tint_0^1 S(1,\zeta_1)R(\zeta_1)\d\zeta_1\, B_zD_0e_\chi(t)
			\end{split}\label{cl_target_bc1}\\
			\dot{z}(t) ={}& \OL{A}_zz(t) + B_zD_0e_\chi(t) \label{cl_target_z}
		\end{align}
	\end{subequations}
	with $\TL{R}$ from \eqref{Rtilde}, $e_\chi$ being the estimation error of the lumped state defined above \eqref{obsError} and the operator
	\begin{align}\label{P_domain}
		\mathcal{P}[\OL{d},e_\chi](\theta_1,t) ={}& H(\theta_1)\OL{d}(\theta_1,t) - \int_0^{\theta_1}\!\big[K(\theta_1,\zeta_1) + S(\theta_1,\zeta_1)\big(A(\zeta_1) + \lambda I\big)\big]\OL{d}(\zeta_1,t)\,\d\zeta_1 \nonumber\\
		&- \int_0^{\theta_1}\! S(\theta_1,\zeta_1)\OL{d}_t(\zeta_1,t)\,\d\zeta_1 - \int_0^{\theta_1}\! S(\theta_1,\zeta_1)R(\zeta_1)\,\d\zeta_1\, B_zD_0e_\chi(t).
	\end{align}
	Therein, $\OL{d}(\theta_1,t) = d_\omega(\theta_1,t) - (1-\theta_1)D_0e_\chi(t)$ with $D_0 = K_z\TL{E}_0 + \OL{G}_0P_dC_d$ holds.

	The perturbation $\OL{d}$ and thus the target system \eqref{cl_target} depend on the signal observer error $e_\omega$, whose closed-loop dynamics \eqref{coopSigErr_pert} are driven by the disturbance observer error through the BCs \eqref{coopSigErr_pert_bc1}. In order to obtain homogeneous BCs, introduce $\TL{e}_\omega(\theta,t) = e_\omega(\theta,t) - E_dC_de_\chi(t)$ leading to the error dynamics
	\begin{subequations}\label{coopSigErr_pert2}
		\begin{align}
			\TL{e}_{\omega,t}(\theta,t) &= (S_\omega + \mathcal{A}_s)\TL{e}_\omega(\theta,t) + B_{\omega\chi}e_\chi(t), &&\hspace{-2cm} (\theta,t) \in (0,1)^2 \times \rset^+ \label{coopSigErr_pert2_pde}\\
			\TL{e}_{\omega}(0,\theta_2,t) &= \TL{e}_{\omega}(1,\theta_2,t) = 0 && \label{coopSigErr_pert2_bc1}\\
			(\TL{e}_{\omega})_{\theta_2}(\theta_1,0,t) &= (\TL{e}_{\omega})_{\theta_2}(\theta_1,1,t) = 0, && \label{coopSigErr_pert2_bc2}
		\end{align}
	\end{subequations}
	with $B_{\omega\chi} = E_dC_dL_\chi C_\chi$. Consequently, the closed-loop system is a \emph{cascade}, in which the exponentially stable disturbance observer error dynamics \eqref{targetObsv} drive the signal observer error \eqref{coopSigErr_pert} and the target system \eqref{cl_target}, whereas the signal observer error drives the target system \eqref{cl_target} only. 
	
	In order to represent \eqref{cl_target} as an abstract IVP, apply the transformation $\mathcal{T}_v: v_{tt} = \TL{\epsilon}_{tt} - \theta_1\TL{\epsilon}_{tt}(1)$ from \eqref{def_Tv} to \eqref{cl_target}, resulting in the abstract IVP
	\begin{equation}\label{chi_forced}
		\dot{\chi}(t) = \mathcal{A}_{\mathrm{ext}}\chi(t) + f(t), \quad t > 0,
	\end{equation}
	for the state $\chi = \col{w_1,w_2,\eta^1,\eta^2,\eta^3}$ from \eqref{chi_def}, \eqref{eta_def} with $w_1 = v$ and $w_2 = v_t$ as in Step 2 of the proof of Lemma \ref{lem:targetstability}, in which $\mathcal{A}_{\mathrm{ext}}$ from \eqref{def_A_ext} generates the exponentially stable $C_0$-semigroup (see Lemma \ref{lem:targetstability}) and the input
	\begin{equation}\label{chi_forced_input}
		f(t) = \col{0,\; \mathcal{P}[\OL{d},e_\chi](\cdot,t) - \theta_1p_1(t),\; B_zD_0e_\chi(t),\; 0,\; p_1(t)}
	\end{equation}
	collects the perturbations in \eqref{cl_target}. Therein,
	\begin{align}\label{chi_forced_p1}
		p_1(t) ={}& H(1)\big(\OL{G}_1P_dC_de_\chi(t) - \mathcal{K}[\OL{\delta}_1,\OL{\delta}_2,\OL{\delta}_3,\OL{\delta}_4,\OL{\delta}_5](t)\big) - \tint_0^1\big[K(1,\zeta_1) + S(1,\zeta_1)\big(A(\zeta_1) + a_1I\big)\big]\OL{d}(\zeta_1,t)\,\d\zeta_1 \nonumber\\
		&{}- \tint_0^1 S(1,\zeta_1)\OL{d}_t(\zeta_1,t)\,\d\zeta_1 - \tint_0^1 S(1,\zeta_1)R(\zeta_1)\,\d\zeta_1\, B_zD_0e_\chi(t)
	\end{align}
	denotes the perturbation of the boundary dynamics \eqref{cl_target_bc1}. In order to show the exponential convergence of \eqref{chi_forced}, the input $f(t)$ has to be an element of the state space $\mathbb{X} = \mathcal{H} \times \rset^{4(M+1)}$ (see \eqref{chi_def}),
	which is fulfilled as soon as $\OL{d}(\cdot,t), \OL{d}_t(\cdot,t) \in (L_2(0,1))^{M+1}$ and the boundary values $\en_{\theta_1}(1,t)$, $\en_{\theta_1 t}(1,t)$ in $\mathcal{K}[\OL{\delta}_1,\OL{\delta}_2,\OL{\delta}_3,\OL{\delta}_4,\OL{\delta}_5]$ exist. The existence and the exponential decay of these quantities are verified in the next step.

	\emph{Step 2 (decay of the perturbations).} Since $	\mathcal{A}_{\mathrm{ext}}^o$ from \eqref{Aexto} was shown to generate a $C_0$-semigroup in Theorem \ref{thm:obsvConv} and the perturbed operator $(S_\omega + \mathcal{A}_s)$ from \eqref{coopSigErr_pert2} can also be shown to generate a $C_0$-semigroup, a classical solution for the error systems \eqref{targetObsv} and \eqref{coopSigErr_pert2} exists if their ICs are chosen according to Theorem \ref{thm:ofb_stability}. Therefore, the derivatives $\en_{tt}(\theta_1,t)$ and $\TL{e}_{\omega,t}$ exist and are continuous and hence, the boundary evaluations $\en_{\theta_1}(1,t)$, $\en_{\theta_1 t}(1,t)$ in $\mathcal{K}$ and the semidiscretizations of $\TL{e}_\omega$, $\TL{e}_{\omega,t}$ in $\OL{d}$, $\OL{d}_t$ exist. Furthermore, according to Theorem \ref{thm:obsvConv} the input $e_\chi$ of \eqref{coopSigErr_pert2} decays with the rate $\alpha_o$ and the unperturbed signal observer error $e_\omega$ decays with $\alpha_s$ (see Theorem \ref{thm:coopConv}). Thus, the perturbed system \eqref{coopSigErr_pert2} decays with the rate $\alpha_{\mathrm{oc}} < \min(\alpha_o,\alpha_s)$. Altogether, this leads to the conclusion that the input $f$ is continuous and satisfies $\|f(t)\| \leq c_f\e^{-\alpha_{\mathrm{oc}}t}$, $t \geq 0$, with $c_f$ depending on the observer ICs and $\alpha_{oc}$ as defined in \eqref{alpha_cl}.

	\emph{Step 3 (decay of the closed-loop state).} Solving \eqref{chi_forced} and inserting \eqref{chi_decay} as well as the estimate for $f$ results in
	\begin{align}
		\|\chi(t)\| &\leq \OL{c}_0\e^{-\alpha_{\text{cl}}t}\|\chi(0)\| + \OL{c}_0c_f\!\int_0^t\!\e^{-\alpha_{\text{cl}}(t-s)}\e^{-\alpha_{\mathrm{oc}}s}\,\d s = \OL{c}_0\e^{-\alpha_{\text{cl}}t}\|\chi(0)\| + \OL{c}_0c_f\,\frac{\e^{-\alpha_{\mathrm{oc}}t} - \e^{-\alpha_{\text{cl}}t}}{\alpha_{\text{cl}} - \alpha_{\mathrm{oc}}} \nonumber\\
		&\leq \Big(\OL{c}_0\|\chi(0)\| + \frac{\OL{c}_0c_f}{\alpha_{\text{cl}} - \alpha_{\mathrm{oc}}}\Big)\e^{-\alpha_{\mathrm{oc}}t} = \OL{M}\,\e^{-\alpha_{\mathrm{oc}}t}, \quad t \geq 0, \label{chi_ofb_decay}
	\end{align}
	in which $\alpha_{\mathrm{oc}} < \alpha_{\text{cl}}$ from \eqref{alpha_cl} was used to evaluate the integral and to estimate $\e^{-\alpha_{\text{cl}}t} \leq \e^{-\alpha_{\mathrm{oc}}t}$. Therein, $\OL{c}_0$ is the constant in \eqref{chi_decay}, so that $\OL{M}$ depends on the ICs through $\|\chi(0)\|$ and $c_f$.
	
	Finally, the transformations $\mathcal{T}_v$ and $\mathcal{T} = \mathcal{T}_b\mathcal{T}_h$ (see the proof of Theorem \ref{thm:stability}) relate $\epsilon_{\text{cl}}$ to $\chi$, whereas $\|\en_o(t)\|_o \leq M_o\e^{-\alpha_ot}\|\en_o(0)\|_o$ by \eqref{obsv_bound} and $\|e_\omega(t)\|_{L_2} \leq \|\TL{e}_\omega(t)\|_{L_2} + \|E_dC_d\|\,\|e_\chi(t)\|$ decays by Step 2, which together with \eqref{chi_ofb_decay} verifies \eqref{ofb_bound}.
\end{appendixproof}

\end{appendix}

\bibliography{literatur}

\end{document}